\documentclass[11pt]{article}
\usepackage[margin=1in]{geometry}
\usepackage{amsmath,amssymb,amsthm,mathtools,etoolbox}
\usepackage{algorithm,algpseudocode}
\usepackage{hyperref,microtype}
\usepackage{tikz}
\usetikzlibrary{arrows.meta}
\definecolor{walkblue}{RGB}{35,78,112}
\tikzset{
 manuscript diagram/.style={font=\small,>=Latex,line width=.7pt},
 diagram arrow/.style={->,draw=walkblue,line width=.9pt},
 literal node/.style={circle,draw=walkblue,fill=white,
   minimum size=7mm,inner sep=1pt}
}
\hypersetup{colorlinks=true,linkcolor=blue,citecolor=blue,urlcolor=blue,pdftitle={Bounded-Width CSPs Are Testable with Sublinear Queries in the Bounded-Degree Model},pdfauthor={Yuichi Yoshida}}
\newtheorem{theorem}{Theorem}[section]
\newtheorem{lemma}[theorem]{Lemma}
\newtheorem{proposition}[theorem]{Proposition}
\newtheorem{corollary}[theorem]{Corollary}
\theoremstyle{definition}
\newtheorem{example}{Example}
\newcommand{\E}{\mathbb E}
\DeclareMathOperator{\Imp}{Imp}
\newcommand{\KL}{\operatorname{D}}
\title{Bounded-Width CSPs Are Testable with Sublinear Queries in the Bounded-Degree Model}
\author{Yuichi Yoshida\thanks{Supported by JSPS KAKENHI Grant Numbers 22H05001 and 25K24465.}\\
National Institute of Informatics\\
\texttt{yyoshida@nii.ac.jp}
}
\RequirePackage[normalem]{ulem} 
\RequirePackage{color}\definecolor{RED}{rgb}{1,0,0}\definecolor{BLUE}{rgb}{0,0,1} 
\makeatletter 
\let\sout@orig\sout 
\renewcommand{\sout}[1]{\ifmmode\text{\sout@orig{\ensuremath{#1}}}\else\sout@orig{#1}\fi} 
\makeatother 
\RequirePackage{listings} 
\RequirePackage{color} 
\lstdefinelanguage{DIFcode}{ 
  moredelim=[il][\color{red}\sout]{\%DIF\ <\ }, 
  moredelim=[il][\color{blue}\uwave]{\%DIF\ >\ } 
} 
\lstdefinestyle{DIFverbatimstyle}{ 
	language=DIFcode, 
	basicstyle=\ttfamily, 
	columns=fullflexible, 
	keepspaces=true 
} 
\lstnewenvironment{DIFverbatim}{\lstset{style=DIFverbatimstyle}}{} 
\lstnewenvironment{DIFverbatim*}{\lstset{style=DIFverbatimstyle,showspaces=true}}{} 
\begin{document}
\pagenumbering{roman}
\maketitle
\begin{abstract}
We show that every bounded-width constraint satisfaction problem (CSP) admits a sublinear-query tester for satisfiability in the bounded-degree model, answering a question of Fei (RANDOM 2026).
For each finite bounded-width template, our tester has one-sided error and uses $\widetilde O(n^{1-c})$ queries on $n$ variables, where $c>0$ depends only on the template, the degree bound, and the distance parameter.
Together with Fei's linear lower bound, our result shows that for a finite template with one sort, satisfiability can be tested with a sublinear number of queries in the bounded-degree model if and only if the template has bounded width.
\end{abstract}
\thispagestyle{empty}
\newpage
\begingroup
\small\makeatletter
\patchcmd{\l@section}{1.0em}{.45em}{}{}
\makeatother
\tableofcontents\par
\endgroup
\thispagestyle{empty}
\newpage
\pagenumbering{arabic}

\section{Introduction}\label{sec:introduction}
Which constraint satisfaction problems (CSPs) admit sublinear-query tests for satisfiability when each variable occurs in a bounded number of constraints? A tester must distinguish satisfiable instances from those on which every assignment violates a linear number of constraints. In bounded-degree graphs, Goldreich and Ron~\cite{GR99} gave a sublinear-query tester for 2-colorability, while 3-colorability requires a linear number of queries~\cite{BOT02}. The same distinction arises for Boolean formulas when the maximum clause size increases from two to three. With a bounded number of occurrences per variable, 2SAT admits a sublinear-query tester~\cite{Yos26TwoSAT}, and 3SAT requires a linear number of queries~\cite{BOT02}.

Both 2-colorability and 2SAT can be decided by local consistency checks. On a two-edge path $u,v,w$, a 2-coloring must give $u$ and $w$ the same color, since both take the color opposite to that of $v$. Extending the path one edge at a time determines whether its endpoints must have equal or different colors. An odd cycle would therefore require opposite colors at the two visits to its starting vertex. In 2SAT, the clauses $(x\vee y)$ and $(\bar y\vee z)$ together rule out assigning $0$ to both $x$ and $z$, since the first clause would force $y=1$ and the second would force $y=0$.

In both examples, we can rule out an assignment to two variables by considering the possible values of a third. More generally, \emph{local consistency} maintains candidate assignments to small sets of variables. It repeatedly discards a candidate if it violates a constraint or if, on some other set, no remaining candidate agrees with it on all shared variables.

When do these checks suffice to decide satisfiability on every instance of a given problem? For 2-colorability, for example, the graph varies from instance to instance, while the two colors and the disequality relation are fixed. In the standard formulation, a \emph{CSP template} $\Gamma$ specifies a finite set $\Sigma$ of values shared by all variables, called the \emph{alphabet}, and the allowed constraint relations on that set. A template has \emph{bounded width} if there is a constant $k$ such that local consistency on sets of at most $k$ variables decides satisfiability for every instance over the template~\cite{BKW17}.

Fei~\cite[Definition~5, Theorem~6, and Question~12]{Fei26} proved that for every template of unbounded width, including 3-colorability and 3SAT, testing satisfiability on $n$ variables requires $\Omega(n)$ queries for some fixed degree bound and distance parameter. For bounded-width templates, he asked whether satisfiability can be tested with a sublinear number of queries for every degree bound and distance parameter. We answer his question by constructing a tester that always accepts satisfiable instances and uses $\widetilde O(n^{1-c})$ queries, where $c>0$ depends only on the template, the degree bound, and the distance parameter. The notation $\widetilde O$ suppresses factors polynomial in $\log n$.

For a fixed template $\Gamma$ with one sort, an instance $I=([n],\mathcal C_I)$ consists of the variables $[n]=\{1,\ldots,n\}$ and a set $\mathcal C_I$ of constraints. Each constraint $R(v_1,\ldots,v_k)$ requires the values at its listed variables, in that order, to form a tuple allowed by $R$. Section~\ref{sec:preliminaries} gives the definition for several variable sorts. The tester knows $n$ and a bound $\Delta$ on the number of constraints containing any one variable.
An \emph{incidence query} $(v,i)\in[n]\times[\Delta]$ selects slot $i$ at variable $v$ and returns the name of the constraint relation and the ordered list of variables, or a null symbol for an empty slot. Let $\tau(I)$ be the minimum number of constraints violated by any assignment. We call $I$ \emph{$\varepsilon$-far} if $\tau(I)\ge\varepsilon\Delta n$. A \emph{one-sided $\varepsilon$-tester} always accepts satisfiable instances and rejects every $\varepsilon$-far instance with probability at least $2/3$.

Our main result is the following theorem.

\begin{theorem}[Bounded-width CSPs]\label{thm:all-bounded-width-tester}
For every finite bounded-width template $\Gamma$, integer degree bound $\Delta\ge1$, and $\varepsilon>0$, there are a constant $c=c(\Gamma,\Delta,\varepsilon)>0$ and a one-sided $\varepsilon$-tester for satisfiability of $n$-variable instances over $\Gamma$ using
\[
                    \widetilde O_{\Gamma,\Delta,\varepsilon}(n^{1-c})
\]
incidence queries.
\end{theorem}

Together with Fei's lower bound, Theorem~\ref{thm:all-bounded-width-tester} shows that a finite template with one sort admits a sublinear-query tester for every degree bound and distance parameter if and only if it has bounded width.

\subsection{Technical overview}\label{sec:csp-overview}

\paragraph{Domain reduction with the full instance.}
Suppose first that we can inspect every constraint of the input instance $I$. At each variable $v\in[n]$ we keep a set $A_v\subseteq\Sigma$ of candidate values, initially the full alphabet $\Sigma$. A value $a\in A_v$ has \emph{support} in a constraint containing $v$ if some allowed tuple assigns $a$ to $v$ and values from the current domains to the other variables in that constraint. We can discard $a$ if it lacks support in any incident constraint. What can we discard when every value passes this check?

In a CSP, a \emph{walk} alternates between variables and constraints. A \emph{step} from $u$ to $v$ through a constraint allows the pair $(a,b)\in A_u\times A_v$ if some tuple of the constraint in the current domains has value $a$ at $u$ and $b$ at $v$. A \emph{traversal} of a fixed walk assigns a value to each visit so that successive values form an allowed pair at each step. A walk is \emph{closed} if it ends at its starting variable. A traversal may return with a different value, but a solution uses the same value at both visits.

\begin{figure}[!htb]
 \centering
 \begin{tikzpicture}[manuscript diagram,
  tile/.style={draw=black!60,rounded corners=2pt,inner xsep=5pt,inner ysep=2pt},
  allowed step/.style={->,draw=black!65},
  returning/.style={->,draw=walkblue,line width=1.3pt}]
 \node at (0,.65) {start at $u$};
 \node at (3.5,.65) {visit $v$};
 \node at (7,.65) {return to $u$};
 \node[font=\footnotesize] at (1.75,.3) {$R(u,v)$};
 \node[font=\footnotesize] at (5.25,.3) {equality};
 \foreach \word/\height in {01/0,10/-.55,40/-1.1,04/-1.65,22/-2.3,23/-2.85,33/-3.4}{
   \node[tile] (start\word) at (0,\height) {$\mathtt{\word}$};
   \node[tile] (via\word) at (3.5,\height) {$\mathtt{\word}$};
   \node[tile] (end\word) at (7,\height) {$\mathtt{\word}$};
 }
 \foreach \first/\last in {01/10,04/40,10/01,10/04,40/01,40/04,22/23,23/33}
   \draw[allowed step] (start\first) -- (via\last);
 \foreach \word in {22,33}{
   \draw[returning] (start\word) -- (via\word);
   \draw[returning] (via\word) -- (end\word);
 }
 \foreach \word in {01,04,10,40,23}
   \draw[allowed step] (via\word) -- (end\word);
\end{tikzpicture}

 \caption{Possible traversals of the closed walk. Each column lists the values at one visit. The two bold paths show traversals that return to their starting values.}
 \label{fig:domino-walk}
\end{figure}
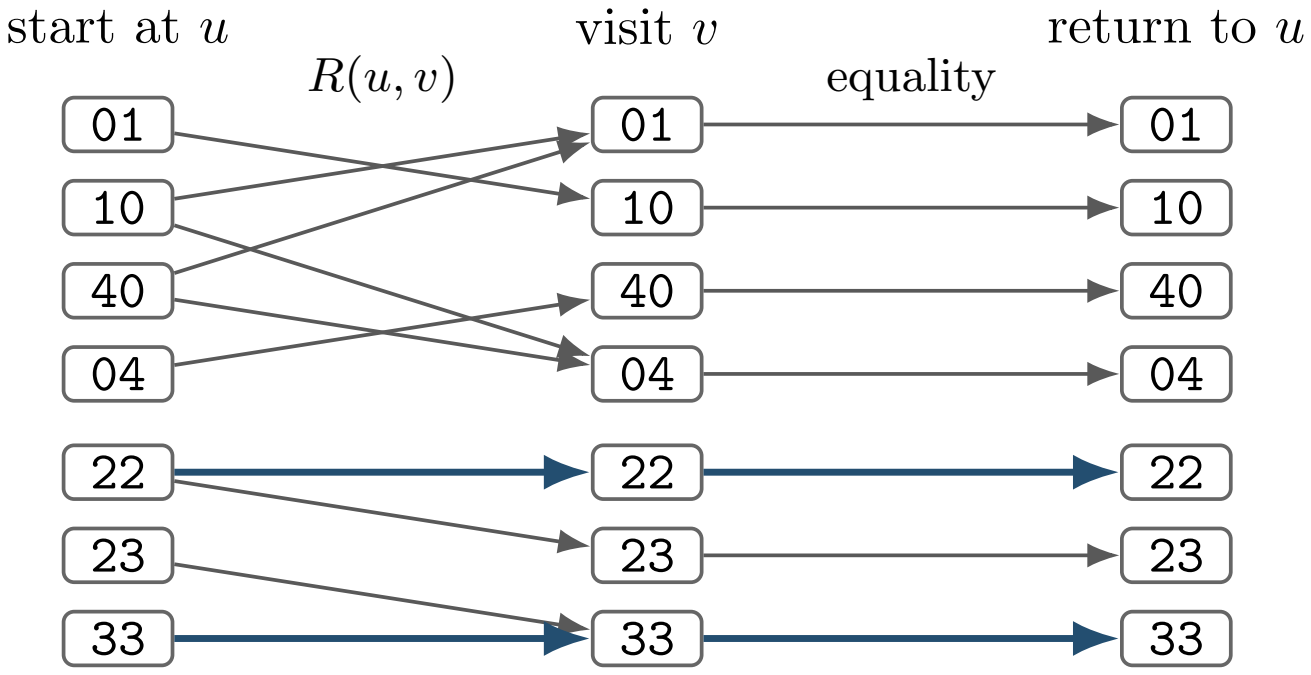

\begin{example}[A closed walk on dominoes]\label{ex:domino}
In the instance $I_{\mathrm{dom}}$, two variables $u,v$ take values in the alphabet $D=\{\mathtt{01},\mathtt{04},\mathtt{10},\mathtt{40},\mathtt{22},\mathtt{23},\mathtt{33}\}$ of oriented dominoes, written with the left digit first. The constraint $R(u,v)$ requires the right digit of $u$ to equal the left digit of $v$. The other constraint is equality $u=v$. For example, when $u=\mathtt{01}$, choosing $v=\mathtt{10}$ satisfies $R$, and choosing $v=\mathtt{01}$ satisfies equality. Every domino at either variable has support in each constraint considered separately. Follow $R$ from $u$ to $v$ and equality back to $u$ (Figure~\ref{fig:domino-walk}). A traversal starting at $\mathtt{01}$ returns at $\mathtt{10}$, while one starting at $\mathtt{10}$ can return at either $\mathtt{01}$ or $\mathtt{04}$. The domino $\mathtt{23}$ can follow $\mathtt{22}$ and precede $\mathtt{33}$, but it cannot follow itself. Only $\mathtt{22}$ and $\mathtt{33}$ return to themselves, and each gives a solution with $u=v$.
\end{example}

For a closed walk $p$ at $u$, let $R_p\subseteq A_u\times A_u$ be the set of endpoint pairs of its traversals. Its \emph{diagonal support} is the set of values $a\in A_u$ with $(a,a)\in R_p$. We can restrict $A_u$ to this set while preserving every solution. In the domino example the diagonal support is $\{\mathtt{22},\mathtt{33}\}$.

\paragraph{Searching for a closed walk that rules out a value.}
In Example~\ref{ex:domino} we were given the walk. To find such a walk when all domains are nonempty and every value has local support, we search two graphs built from the current domains. The \emph{directed path search} looks for a closed walk at a variable $u$ on which every traversal starting in a set $S\subseteq A_u$ of candidate values ends in a disjoint set $T\subseteq A_u$. Such a walk rules out every value in $S$ at $u$.

In the domino example, take $S=\{\mathtt{01},\mathtt{04}\}$, the dominoes beginning with $0$, and $T=\{\mathtt{10},\mathtt{40}\}$, those ending in $0$. From either domino in $S$, a step through $R$ leads to a domino in $T$. Likewise, from either domino in $T$ the step leads to a domino in $S$. Equality preserves the domino on the return step. Thus a traversal starting in $S$ returns in $T$, and one starting in $T$ returns in $S$. This rules out all four dominoes at $u$. The two solutions use $\mathtt{22}$ or $\mathtt{33}$, both outside $S\cup T$.

To search for these implications, let $J$ be the restriction of $I$ to the current domains. At each variable $u$, a \emph{guard} is an ordered pair $(S,T)$ of disjoint nonempty subsets of $A_u$. We introduce a Boolean \emph{guard variable} for each unordered pair $\{S,T\}$ at $u$. Its two literals are $g=(u,S,T)$, which tracks membership in $S$, and $\bar g=(u,T,S)$, which tracks membership in $T$. Complementing the literal exchanges the two sets. A value outside $S\cup T$ belongs to neither.

\begin{figure}[!htb]
 \centering
 \begin{tikzpicture}[manuscript diagram,
  vertex/.style={draw=black!65,rounded corners=2pt,inner xsep=4pt,inner ysep=3pt},
  constraint/.style={font=\footnotesize,inner sep=2pt},
  subset edge/.style={draw=walkblue,line width=.9pt}]
 \node at (0,1.72) {Guard implications in $\Imp(F(J))$};
 \node[vertex] (g)  at (-2.15,0) {$(u,S,T)$};
 \node[vertex] (ng) at ( 2.15,0) {$(u,T,S)$};
 \node[vertex] (h)  at (0, 1.05) {$(v,T,S)$};
 \node[vertex] (nh) at (0,-1.05) {$(v,S,T)$};
 \draw[diagram arrow] (g)  -- node[constraint,above] {$R$} (h);
 \draw[diagram arrow] (h)  -- node[constraint,above] {$=$} (ng);
 \draw[diagram arrow] (ng) -- node[constraint,below] {$R$} (nh);
 \draw[diagram arrow] (nh) -- node[constraint,below] {$=$} (g);
 \node[font=\footnotesize] at (0,-1.70)
   {$S=\{\mathtt{01},\mathtt{04}\},\quad T=\{\mathtt{10},\mathtt{40}\}$};

 \begin{scope}[xshift=7cm]
  \node at (0,1.72) {Membership equivalences in $H(J)$};
  \node[vertex] (ue) at (-1.9,0) {$(u,E_2)$};
  \node[vertex] (vb) at (0,1.05) {$(v,B_2)$};
  \node[vertex] (ub) at (1.9,0) {$(u,B_2)$};
  \draw[subset edge] (ue) -- node[constraint,above] {$R$} (vb);
  \draw[subset edge] (vb) -- node[constraint,above] {$=$} (ub);
  \node[font=\footnotesize] at (0,-1.70)
    {$E_2=\{\mathtt{22}\},\quad B_2=\{\mathtt{22},\mathtt{23}\}$};
 \end{scope}
\end{tikzpicture}

 \caption{Paths found by the two searches in the domino example. Each path follows $R$ from $u$ to $v$ and equality back to $u$. On the left, the paths rule out $S$ and $T$, respectively. On the right, the path rules out $E_2\mathbin{\triangle}B_2=\{\mathtt{23}\}$.}
 \label{fig:domino-searches}
\end{figure}
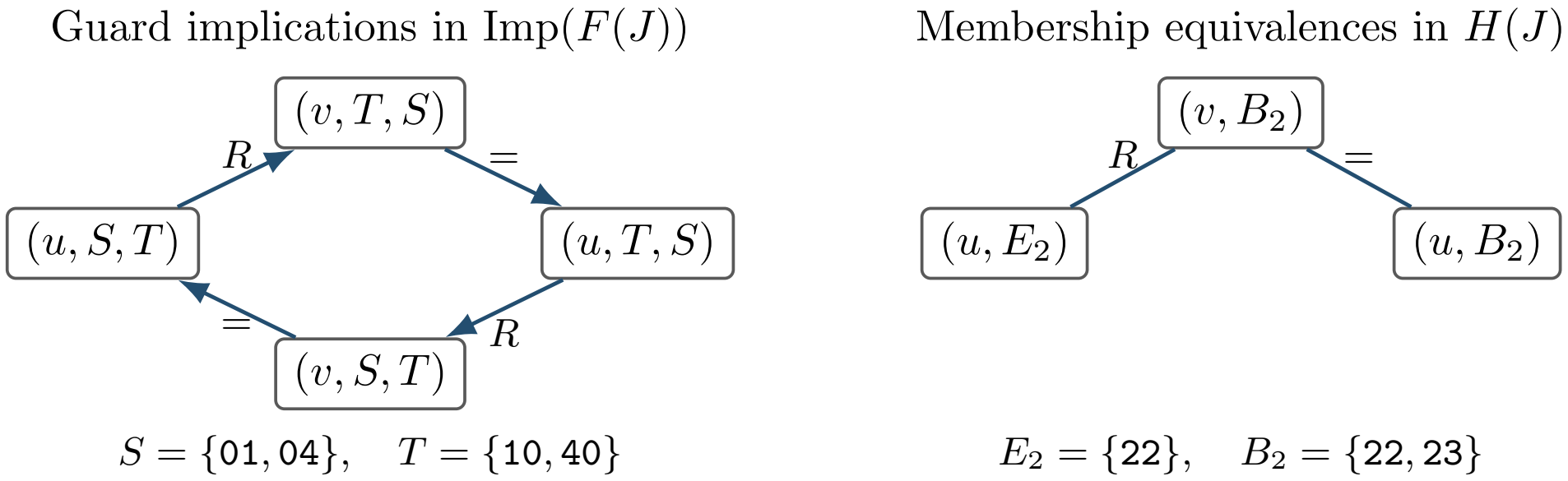

For guards with literals $g=(u,S,T)$ and $h=(v,S',T')$, a constraint supplies the implication $g\to h$ if every allowed pair $(a,b)$ satisfies both $a\in S\Rightarrow b\in S'$ and $b\in T'\Rightarrow a\in T$. The first condition justifies the step from $g$ to $h$, and the second justifies the reverse step from $\bar h$ to $\bar g$. The Boolean clause $(\bar g\vee h)$ records both steps. At a single variable $u$, we also include the implication from $(u,S,T)$ to any other literal $(u,S',T')$ with $S\subseteq S'$ and $T'\subseteq T$. These clauses together form the \emph{guard formula} $F(J)$, a 2CNF. Its \emph{implication graph} $\Imp(F(J))$ has the guard literals as vertices and the two directed arcs for each clause. The directed path search looks for paths in both directions between a guard literal and its complement. In Figure~\ref{fig:domino-searches}, the upper directed path takes $(u,S,T)$ to its complement and the lower one takes the complement back. Reading the constraint on each arc recovers the closed walk in Figure~\ref{fig:domino-walk}.

The \emph{undirected path search} looks for two different subsets of the same domain whose membership tests must agree in every solution. For each variable $u\in[n]$ and each nonempty $S\subsetneq A_u$, the undirected graph $H(J)$ has a vertex $(u,S)$ representing the assertion that the value at $u$ lies in $S$. For a variable $v\in[n]$ and a nonempty $T\subsetneq A_v$, a constraint containing both variables joins $(u,S)$ and $(v,T)$ if the two assertions have the same truth value on every pair $(a,b)$ it allows at $u$ and $v$, that is, if $a\in S\Leftrightarrow b\in T$ for every such pair.

In Example~\ref{ex:domino}, let $E_2=\{\mathtt{22}\}$ be the dominoes ending in $2$ and $B_2=\{\mathtt{22},\mathtt{23}\}$ those beginning with $2$. On the right of Figure~\ref{fig:domino-searches}, the matching digits give an edge from $(u,E_2)$ to $(v,B_2)$ through $R$, and equality joins $(v,B_2)$ to $(u,B_2)$. Thus any assignment satisfying both constraints must give $u$ a domino that ends in $2$ if and only if it begins with $2$. The candidate $\mathtt{23}$ begins with $2$ and ends in $3$, so we can remove it from $A_u$. In general, a path from $(u,S)$ to $(u,T)$ rules out every value in $S\mathbin{\triangle}T$ at $u$.

When either search finds a witness, we restrict the domain at its starting variable to the diagonal support of the recovered walk. In the example both searches recover the same walk, so either one makes the same reduction at $u$.

\paragraph{When can an exhaustive search certify satisfiability?}
To conclude that a solution exists when neither search finds a witness, we use functions that combine values while preserving the constraint relations. An operation of arity $k$ on an alphabet $D$ is a function $f:D^k\to D$ that takes $k$ values and returns one value in the same alphabet. For example, $f$ preserves a binary relation $R$ if, whenever $(a_1,b_1),\ldots,(a_k,b_k)$ are pairs in $R$, the pair $(f(a_1,\ldots,a_k),f(b_1,\ldots,b_k))$ also lies in $R$. An operation that preserves every constraint relation of the template in this coordinatewise sense is called a \emph{polymorphism}.

To obtain the polymorphisms that witness bounded width, we first pass to a \emph{core} of the template. To do so, we map the alphabet onto a smallest possible subset while preserving every constraint relation and fixing each value in the subset. Restricting the template to this subset preserves both bounded width and the minimum number of violated constraints (Lemma~\ref{lem:core-retraction}). On the core, bounded width is witnessed by two such functions, one taking three inputs and the other four.

Consider a single round in which every domain is nonempty and every remaining value has local support. Our structural theorem (Theorem~\ref{thm:csp-round-structure}) shows that if $J$ has no solution in these domains, then either $F(J)$ is unsatisfiable or a component of $H(J)$ contains two distinct subsets of the same variable. In the first case, the implication graph criterion for 2SAT gives paths in both directions between opposite guard literals. In the second, a path in $H(J)$ joins the two subsets. If both searches exhaust their graphs without finding a witness, $J$ therefore has a solution in the current domains.

Why does the theorem apply to the current domains? Initially each domain is the full core alphabet. It suffices to show that if both polymorphisms preserve the domains before a reduction, they also preserve them afterward. Let $f$ be either operation, of arity $k$, and suppose $a_1,\ldots,a_k$ survive a support check at $v$. In each incident constraint, applying $f$ to their supporting tuples gives a tuple supporting $f(a_1,\ldots,a_k)$, so this value survives as well. If instead $a_1,\ldots,a_k$ survive the reduction from a closed walk at $v$, choose for each $a_i$ a traversal of that walk that starts and ends at $a_i$. Applying $f$ to the $k$ values at each visit gives a traversal that starts and ends at $f(a_1,\ldots,a_k)$. Thus both polymorphisms preserve each surviving domain $A_v$, so they still witness bounded width when we add these domains to the core template as unary relations.

With the whole instance available, we repeat the support checks and searches after each reduction. Every reduction preserves all solutions and decreases the total number of candidates. If a domain becomes empty, we declare the instance unsatisfiable. Otherwise, after finitely many reductions, every remaining value has local support and neither search finds a witness, so we declare the instance satisfiable.

\paragraph{Domain reduction with sublinear queries.}
Finding even one domain reduction by exhaustive search can require scanning the whole instance. The tester instead computes a new domain only when a variable is requested. Initially $A_v^{(0)}=\Sigma$, the core alphabet. Round $j$ uses the preceding domains $A_v^{(j-1)}$ as input. It first samples variables and checks their input domains for emptiness. If they are nonempty, it preprocesses $\Imp(F(J))$ and $H(J)$ with fresh randomness. Here $J$ retains the constraints whose variables all have nonempty input domains and pass the support check. Each graph incidence can be read using a bounded number of queries to the instance and the preceding oracle.

The round stores this preprocessing in a \emph{domain oracle}. On a request at $v$, the oracle first checks local support. If the input domain is empty or the check removes a candidate, it returns the set of supported values. Otherwise it searches for closed walks at $v$ and intersects $A_v^{(j-1)}$ with the diagonal support of each walk found. The result is $A_v^{(j)}$. If no walk is found, the input domain carries over to the next round. The tester rejects whenever it encounters an empty domain.

For example, extend the domino instance $I_{\mathrm{dom}}$ by a variable $w$ with the sole constraint $u=w$. The initial domain at each of the three variables is the set $D$ of all seven dominoes (Section~\ref{sec:core-template}). When round 2 checks support at $w$, it requests $A_w^{(1)}$ and $A_u^{(1)}$. Answering the request at $u$ may itself involve finding the domino walk using the initial domains. If so, $A_u^{(1)}=\{\mathtt{22},\mathtt{33}\}$, and the equality leaves just these two candidates at $w$ in round 2 (Example~\ref{ex:recursive-request}). The same dependence holds during a search. To take a step through a binary constraint with scope $(x,y)$ and allowed relation $R$ in round 2, the search reads the pairs in $R\cap(A_x^{(1)}\times A_y^{(1)})$. Each round reuses its stored preprocessing and caches its domain answers, so the domains used throughout a later walk are fixed by the preceding rounds.

\paragraph{Finding the paths at a requested variable.}

For the directed path search, consider a guard literal $s$ of $F(J)$ at $v$ and its complement $\bar s$. The \emph{implication path oracle} searches from each literal to its complement. Either path rules out the set tracked by its starting literal, as for the dominoes beginning or ending in $0$ in Figure~\ref{fig:domino-walk}.

To find the path from $s$ to $\bar s$, it suffices to reach both literals of some guard variable $y$, which we call the \emph{target variable}. Write $y$ and $\bar y$ for its positive and negative literals. Given paths $s\leadsto y$ and $s\leadsto\bar y$, reverse the second path and complement each literal. This gives $y\leadsto\bar s$ by contraposition. Appending it to the first path gives $s\leadsto\bar s$. A separate search starting at $\bar s$ can find $\bar s\leadsto s$, possibly using a different target variable.

The 2SAT tester of Yoshida~\cite{Yos26TwoSAT} runs forward walks from a random literal and looks for two that end at complementary literals. The query bound for this search is sublinear but contains a square-root factor in the number of Boolean variables. In our tester, a walk step can trigger a domain request in the preceding round. A square-root factor per request would therefore already give a linear factor in the query bound after two rounds.

To reduce the cost at a requested literal, we search backwards from target literals during preprocessing and store directed paths leading to them. All requests share these paths, even when the choice of which guard variable to request depends on earlier answers. When a guard variable is requested, we start forward walks at both of its literals. If a walk ends where a stored path begins, we follow that path to its target.

A forward walk stops independently before each step with probability $\eta$. At a literal with outgoing implications, a step stays put with probability $1/2$ and otherwise follows an implication chosen in proportion to the weight of its clause. The clause weights are positive and locally computable. At a literal with no outgoing implications, the walk stays put until it stops. Write $p_s(t)$ for the probability that the walk from $s$ ends at literal $t$.

In each preprocessing trial we draw an independent uniform threshold $\theta_y\in(0,1)$ for each target variable $y$ and use it for both signs of $y$ and for all starting literals. Smaller thresholds allow deeper reverse searches. From $s$, both signs of $y$ qualify for path recovery when $\theta_y\le\min\{p_s(y),p_s(\bar y)\}$. Thus the \emph{endpoint overlap} $\omega(s)=\sum_y\min\{p_s(y),p_s(\bar y)\}$ is the expected number of targets for which both signs qualify in one trial.

Let $n_F$ be the number of Boolean variables in the guard formula and fix $0<b<1/2$. With high constant probability, the same oracle works simultaneously for \emph{every} starting literal $s$ with $\omega(s)\ge n_F^{-b}$. When the guard variable of such a literal $s$ is requested, the search from $s$ recovers paths to both literals of some target variable. This takes $\widetilde O(n_F^{1-b})$ preprocessing queries in total and $\widetilde O(n_F^{2b})$ queries per request (Lemma~\ref{lem:share}). If every Boolean assignment violates $\Omega(n_F)$ clause occurrences and $n_F$ is sufficiently large, we can choose the clause weights and stopping probability so that a constant fraction of the variables have overlap at least $n_F^{-b}$ at both literals (Lemma~\ref{lem:spread}). At each such variable $x$, a request therefore yields both $x\leadsto\bar x$ and $\bar x\leadsto x$ on the same event (Theorem~\ref{thm:rooted-variable}).

For the undirected path search, we need a path in $H(J)$ between two vertices $(v,S)$ and $(v,T)$ with $S\ne T$. The \emph{partition oracle} assigns labels to subset vertices so that it can recover a path in $H(J)$ between any two vertices with the same label. We choose its parameters so that, with high constant probability, at most $\varepsilon\Delta n/8$ edges join vertices with different labels (Lemma~\ref{lem:partition}).

The walk on $H(J)$ also stops independently before each step with a fixed probability. If it continues, it chooses an incidence slot uniformly and traverses the edge in that slot, staying put if the slot is empty. In each trial, every vertex $z$ of $H(J)$ is a candidate target. We draw an independent uniform threshold for each $z$ and use it for all starting vertices. At a requested vertex $(v,S)$, a target qualifies if the estimated probability that a walk from $(v,S)$ ends there is at least its threshold. In the first trial $k$ with at least one qualifying target, the oracle chooses the qualifying vertex $z$ with the smallest vertex index. It assigns $(v,S)$ the label $(k,z)$ and returns a path to $z$. If no target qualifies in any trial, the oracle assigns $(v,S)$ a label unique to that vertex. With shared thresholds, two starting vertices with similar endpoint probabilities are likely to receive the same label. When $(v,S)$ and $(v,T)$ receive the same label, their two paths to $z$ give the desired path between them.

\paragraph{Where do these searches succeed?}
Suppose $J$ is $\varepsilon$-far, every domain is nonempty, and every remaining value has support in each incident constraint. Set aside the constraints that generate edges of $H(J)$ between different labels. This costs at most $\varepsilon\Delta n/8$ deletions on the event above. Along every remaining path, all subset vertices now have the same label. If some Boolean assignment violated few clauses of $F(J)$ and few CSP variables had two distinct subsets with the same label, we could repair the violated clauses and isolate those variables by deleting few more constraints. The stopping criterion would then give a solution, contradicting the distance of $J$ from satisfiability (Lemma~\ref{lem:static-repair}).

Thus either every Boolean assignment violates $\Omega(n_F)$ clauses of $F(J)$ or a constant fraction of the CSP variables have two distinct subsets with the same label. In the first case the implication path oracle succeeds at a constant fraction of the guard variables, and only a bounded number of guards belong to each CSP variable. In the second case the partition oracle can join the two subset vertices at each such variable. Hence, with high constant probability, a constant fraction of the CSP variables admit a closed walk that the tester can recover on request and use to rule out a value.

This also explains progress when some domains are empty or contain unsupported values. If many are empty, the round's initial sample is likely to detect one. If many contain unsupported values, the local check already shrinks them. If both sets of variables are small, omitting their incident constraints leaves an instance that is still far, so the two graph searches can find closed walks that rule out values at a constant fraction of the variables.

Why does a constant number of rounds suffice? On an $\varepsilon$-far instance, a round either detects an empty domain or defines strictly smaller domains for at least $\gamma n$ variables with high constant probability, for a constant $\gamma>0$ (Theorem~\ref{thm:csp-round}). In the latter case the total number of candidates drops by at least $\gamma n$, even if only a few of the new domains are requested. There are initially $|\Sigma|n$ candidates. The tester therefore runs $\lfloor|\Sigma|/\gamma\rfloor+1$ rounds and accepts if it finishes without seeing an empty domain. We choose the per-round failure probability so that, with probability at least $2/3$, the guarantee holds in every round reached. On this event the tester must reject a far input, since shrinking $\gamma n$ domains in every round would remove more than $|\Sigma|n$ candidates. On a satisfiable input, every domain update preserves the values of every solution on the core, so the tester always accepts.

\paragraph{Counting recursive queries.}
For any fixed $0<b_j<1/2$, round $j$ uses $\widetilde O(n^{1-b_j})$ queries in preprocessing and $\widetilde O(n^{2b_j})$ per domain request, counting each call to the preceding oracle as one query. Multiplying the per-request bounds for rounds $1$ through $j-1$ bounds the cost of one such call in original incidence queries. Round $j$ therefore uses $\widetilde O(n^{1-b_j+2\sum_{i<j}b_i})$ original queries during preprocessing, including its recursive calls. Since $\gamma$ is independent of $b_j$, we may take $b_1=c$ and $b_{j+1}=3b_j$, choosing $c>0$ small enough that every $b_j<1/2$. The exponent is then $1-c$ in every round. All domain requests originate in one of these preprocessing calls, so summing over the constant number of rounds gives $\widetilde O(n^{1-c})$ original queries.

\subsection{Related work}\label{sec:related}
\paragraph{Closed walks in bounded-width CSPs.}
Kozik proved that \emph{singleton linear arc consistency} (SLAC) decides satisfiability for bounded-width templates. At a SLAC fixed point, each remaining value at a variable $v$ can return to itself along every closed walk at $v$. One step of his proof follows the equivalence classes of a variable domain along walks and restricts the domain to one class~\cite[Theorem~3.3 and Section~9]{Kozik}. Barto and Kozik use conditions on how closed walks transport subsets of a domain to obtain a polynomial-time algorithm whose expected fraction of violated constraints tends to zero with the optimum~\cite[Sections~3 and~5]{BartoKozikRobust}. Their condition~(P3) requires that if two successive closed walks take a subset back to itself, the first already takes it back to itself. Our structural theorem gives a strictly weaker sufficient condition for satisfiability than reaching a SLAC fixed point. When every domain is nonempty and every remaining value has support in each incident constraint, our two graph conditions can already certify satisfiability while SLAC would still remove a value and (P3) fails (Example~\ref{ex:slac} in Appendix~\ref{sec:slac-comparison}). We use this weaker criterion to show that, on a far instance satisfying these support and nonemptiness conditions, there are many variables at which the tester can find a closed walk that rules out at least one value.

Brady uses a Helly property of stable subalgebras to restrict variable domains~\cite[Proposition~3.15.3 and Lemma~3.15.10]{BradyNotes}. In each algebra covered by his theorem, any finite family of pairwise-intersecting nonempty stable subalgebras has a common element. He also uses an order on quotient classes to exclude a nontrivial cyclic permutation along a closed walk~\cite[proof of Theorem~3.18.11]{BradyNotes}. We use Brady's stability theorem~\cite[Theorem~3.15.6]{BradyNotes} and obtain the class order by numbering the components of $H(J)$. To choose which class to keep, we need one class $C$ such that every closed walk on this quotient has a traversal starting and ending in $C$. For walks that do not permute the classes, we show that such a class exists whenever their guard implications are jointly satisfiable (Theorem~\ref{thm:all-common-diagonal}). The proof uses Kozik's theorem on pairs of closed walks~\cite[Theorem~A.2]{Kozik}. This stopping criterion lets us bound how many constraints must be deleted to make the instance satisfiable (Lemma~\ref{lem:static-repair}).

\paragraph{Testing bounded-degree CSPs.}
A CSP has \emph{width~1} if propagating the allowed values of individual variables through the constraints decides satisfiability. Yoshida~\cite{Yos11} related the approximation guarantees for bounded-degree CSPs to the integrality gap of the basic LP relaxation. Together with the analysis of this relaxation by Kun et al.~\cite{KOTYZ12}, this gives constant-query satisfiability testers for width-1 CSPs. Already on an odd cycle with two colors, each color at one end of an edge is compatible with the opposite color at the other end, so propagation leaves both colors available at every vertex. Thus 2-colorability and 2SAT both fall outside width~1. For 2SAT the basic LP relaxation of the maximum fraction of satisfied clauses can attain $1$ on instances a constant distance from satisfiability~\cite{KOTYZ12}.

For 2-colorability on $n$ vertices, Goldreich and Ron gave a one-sided tester using $\widetilde O(\sqrt n)$ queries~\cite{GR99} and proved an $\Omega(\sqrt n)$ lower bound~\cite{GR02}. For 2SAT on $n$ variables, the one-sided upper bound is $\widetilde O(n^{1/2+\nu})$ for every fixed $0<\nu<1/2$~\cite{Yos26TwoSAT}, and the lower bound is $\Omega(\sqrt n)$~\cite{Yos11}.

Bogdanov, Obata, and Trevisan~\cite{BOT02} also proved a linear query lower bound for bounded-degree 3LIN, whose constraints are linear equations modulo two on three variables. Its template has unbounded width, so this lower bound also follows from Fei's theorem~\cite{Fei26}.

For general background on property testing, see the books of Goldreich~\cite{Gol17} and Bhattacharyya and Yoshida~\cite{BY22}.

\paragraph{Other models for testing CSPs.}
CSP property testing has also been studied with other forms of query access. The \emph{dense model} asks the same satisfiability question as the bounded-degree model. A query specifies a tuple of variables and returns the constraints on that tuple. For constraints of fixed arity $k$, an $n$-variable instance is $\varepsilon$-far if at least $\varepsilon n^k$ constraints must be deleted to make it satisfiable. At this distance scale, satisfiability admits constant-query testers~\cite{AE02,AS03}.

In \emph{assignment testing}, the instance is known and a query reveals the value of a proposed assignment at one variable. Distance is the minimum fraction of variable values that must change to give a solution, measured under a given distribution on variables. Bhattacharyya and Yoshida~\cite{BY13} characterized which Boolean templates admit sublinear-query assignment testers and which admit constant-query testers. For arbitrary finite templates, Chen, Valeriote, and Yoshida~\cite[Theorem~1.2]{CVY19} showed that constant-query assignment testing is possible exactly when the template has both a majority polymorphism and a \emph{Maltsev polymorphism}. A majority polymorphism returns the repeated value whenever at least two of its three inputs agree. A Maltsev polymorphism is a ternary polymorphism $p$ satisfying $p(x,x,y)=p(y,x,x)=y$ for every pair of values $x,y$ of the same variable type.

\subsection{Organization}
Section~\ref{sec:preliminaries} specifies the incidence model and gives the reduction to a core template. Section~\ref{sec:static} gives an algorithm that decides satisfiability by reducing variable domains and bounds the number of constraint deletions needed to make its stopping criterion hold. Section~\ref{sec:structure} proves the criterion. Section~\ref{sec:csp-round} then constructs one round with sublinear access, and Section~\ref{sec:csp-tester} composes rounds to prove the main theorem. Sections~\ref{sec:rooted} and~\ref{sec:reversible-search} give the implementations and query bounds for the directed and undirected path searches, respectively.

\section{Preliminaries}\label{sec:preliminaries}

\subsection{The incidence model}

For an integer $t\ge0$, write $[t]=\{1,\ldots,t\}$, with $[0]=\varnothing$. Let $S$ be a finite set of variable types, called \emph{sorts}, and $\mathcal R$ a finite set of names for constraint relations, called \emph{relation symbols}. A finite \emph{CSP template} on these sets is a tuple
\[
       \Gamma=\bigl(S,\mathcal R,(D_s)_{s\in S},
                          (\boldsymbol s_R,R^\Gamma)_{R\in\mathcal R}\bigr).
\]
Each sort $s\in S$ has a finite nonempty alphabet $D_s$. Each symbol $R\in\mathcal R$ has an ordered list of sorts $\boldsymbol s_R=(s_{R,1},\ldots,s_{R,k})\in S^k$, whose length $k\ge1$ is its arity, and a relation $R^\Gamma\subseteq\prod_{i=1}^k D_{s_{R,i}}$ of allowed tuples.\footnote{A constraint of arity zero would have no incidence slot.} For example, the template for 2-colorability has one sort with alphabet $\{0,1\}$ and one binary symbol $R$ with $R^\Gamma=\{(0,1),(1,0)\}$.

Fix a template $\Gamma$. A \emph{CSP instance} over $\Gamma$ is a tuple
\[
                        I=(V,s_I,\mathcal C_I),
\]
where $V=[n]$ is the set of variables, $n\ge1$, the map $s_I:V\to S$ gives their sorts, and $\mathcal C_I$ is a finite set of constraints. The alphabet at $v\in V$ is $\Sigma_v=D_{s_I(v)}$. A \emph{constraint} $C\in\mathcal C_I$ is a pair $(R,\boldsymbol v_C)$, usually written $R(v_1,\ldots,v_k)$. Here $R\in\mathcal R$ is a symbol of arity $k$ and $\boldsymbol v_C=(v_1,\ldots,v_k)\in V^k$ is its ordered \emph{scope}, with $s_I(v_i)=s_{R,i}$ for each $i\in[k]$. A variable may occupy several positions of a scope. Each pair of symbol and ordered scope appears at most once in $\mathcal C_I$.

An \emph{assignment} $f\in\prod_{v\in V}\Sigma_v$ satisfies $C=R(v_1,\ldots,v_k)$ if $(f(v_1),\ldots,f(v_k))\in R^\Gamma$. It is a \emph{solution} of $I$ if it satisfies every $C\in\mathcal C_I$. For example, over the 2-colorability template, a constraint $R(u,v)$ requires $f(u)\ne f(v)$, and the constraints in $\mathcal C_I$ specify which pairs of vertices must receive different colors.

The tester knows $n$, the sort map $s_I$, and an integer bound $\Delta\ge1$ on the number of constraints containing any one variable. It accesses $\mathcal C_I$ through $\Delta$ slots at each variable. A constraint occupies one slot at each distinct variable in its scope. A query $(v,i)\in[n]\times[\Delta]$ returns the relation symbol and scope of the constraint in slot $i$ at $v$, or a null symbol if the slot is vacant. Vacancies may occur anywhere.\footnote{If repeated constraints are allowed, scanning the $\Delta$ slots at a queried variable lets us keep only its first slot for each distinct constraint. Each constraint has at most $\Delta$ copies, so this preserves satisfiability and reduces the minimum number of violations by at most a factor of $\Delta$.}

Write $\tau(I)$ for the minimum number of constraints violated by an assignment in the given domains, equivalently the minimum number whose deletion makes $I$ satisfiable. For a distance parameter $\varepsilon>0$, we call $I$ \emph{$\varepsilon$-far} if $\tau(I)\ge\varepsilon\Delta n$. A \emph{one-sided $\varepsilon$-tester} accepts every satisfiable input for every outcome of its randomness and rejects every $\varepsilon$-far input with probability at least $2/3$.

\subsection{Working on a core template}\label{sec:core-template}

Let $\Gamma'$ have the same sorts, relation symbols, and sort lists as $\Gamma$, with alphabets $D'_s$. A \emph{homomorphism} $h:\Gamma\to\Gamma'$ acts on sort $s$ by a map $h_s:D_s\to D'_s$. We write $h(a)=h_s(a)$ for an input $a$ of sort $s$. For each relation symbol $R$, it sends every tuple $(a_1,\ldots,a_k)\in R^\Gamma$ to a tuple $(h(a_1),\ldots,h(a_k))\in R^{\Gamma'}$. A homomorphism from $\Gamma$ to itself is an \emph{endomorphism}. A finite template is a \emph{core} if every endomorphism is bijective on each sort.

For $t\ge1$, a $t$-ary \emph{polymorphism} of $\Gamma$ is a family $g=(g_s:D_s^t\to D_s)_{s\in S}$ preserving every $R^\Gamma$ under coordinatewise application. For a symbol $R$ of arity $k$ and tuples $\boldsymbol a^1,\ldots,\boldsymbol a^t\in R^\Gamma$, this means that the tuple with $i$th entry $g_{s_{R,i}}(a_i^1,\ldots,a_i^t)$ also belongs to $R^\Gamma$. We write $g$ for $g_s$ when the sort of its arguments is clear. In particular, the unary polymorphisms of $\Gamma$ are its endomorphisms. Passing to a core supplies the operations used to justify the domain reductions.

Every finite template has an induced core subtemplate~\cite[Proposition~1.4.3]{BradyNotes}. Fix such a core $\Gamma_0$ with alphabets $D_s^0\subseteq D_s$. Since it is induced, each $k$-ary symbol $R$ satisfies $R^{\Gamma_0}=R^\Gamma\cap\prod_{i=1}^k D^0_{s_{R,i}}$. Fix a \emph{retraction} $\rho:\Gamma\to\Gamma_0$. With several sorts, we use the disjoint union of their alphabets and include each alphabet as a unary relation, so $\rho$ maps every value to one of the same sort.\footnote{Bounded width carries over because local consistency either detects that a variable must lie in two disjoint alphabets or restricts each constrained variable to its required alphabet, where the original checks apply.} Both $\rho$ and the inclusion $\iota:\Gamma_0\to\Gamma$ are homomorphisms, and $\rho\circ\iota$ is the identity on $\Gamma_0$.

For $I=(V,s_I,\mathcal C_I)$ over $\Gamma$, let the core instance $I_0$ be the same tuple interpreted over $\Gamma_0$. Each constraint $C=R(v_1,\ldots,v_k)$ now uses the relation $R^{\Gamma_0}$. At each variable $v$, the \emph{core alphabet} is $\Sigma_v^0\coloneqq\rho(\Sigma_v)\subseteq\Sigma_v$. For subsequent computations, when a variable occupies several positions in the scope of $C$, retain only tuples that agree at those positions, then keep the first position for each distinct variable in both the scope and the relation. The resulting constraint retains its index $C$ in $\mathcal C_I$.

The following lemma explains why it suffices to construct the tester for the core instance $I_0$.

\begin{lemma}[Reduction to a core]\label{lem:core-retraction}
The instance $I_0$ over the induced core satisfies $\tau(I_0)=\tau(I)$. Each incidence query to $I_0$ can be simulated by one query to the same slot of $I$. For a bounded-width template, its core alphabets admit idempotent ternary and quaternary polymorphisms witnessing bounded width.
\end{lemma}

\begin{proof}
Write $\operatorname{viol}_I(f)$ for the number of constraints violated by an assignment $f$. For assignments $f\in\prod_{v=1}^n\Sigma_v$ to $I$ and $h\in\prod_{v=1}^n\Sigma_v^0$ to $I_0$,
\[
  \operatorname{viol}_{I_0}(\rho\circ f)\le \operatorname{viol}_I(f),
  \qquad
  \operatorname{viol}_I(\iota\circ h)=\operatorname{viol}_{I_0}(h).
\]
Indeed, $\rho$ takes the tuple of each satisfied constraint to an allowed core tuple. On core tuples the original and induced relations agree. Minimizing in the two directions gives $\tau(I_0)=\tau(I)$.

Passing to the core preserves bounded width, as does expanding the core by all singleton unary relations. The expanded template has ternary and quaternary \emph{weak near-unanimity} polymorphisms witnessing bounded width~\cite[Section~3.2 and Theorems~3.3 and~3.7]{BartoKozikRobust}. On each core alphabet $D$, these operations have types $D^3\to D$ and $D^4\to D$ and preserve allowed tuples under coordinatewise application. Fix $a,b\in D$. For either operation, the output on inputs equal to $a$ except for one $b$ is independent of the position of $b$. The bounded-width identities also give the same output in this case for the two arities. Since either operation $f$ preserves the singleton $\{a\}$, it satisfies $f(a,\ldots,a)=a$. The operations also restrict to the respective sorts. The singleton expansion supplies these operations for the analysis, while the input constraints are precisely those of $I_0$.

From the original scope and relation symbol returned by a slot of $I$, interpret the relation on the core domains and identify repeated coordinates. Requiring equal entries in those coordinates preserves satisfaction and is respected by coordinatewise operations.
\end{proof}

\paragraph{A bounded-width core template for the domino example.}
The constant map to $\mathtt{22}$ preserves the matching relation $R$ and equality in Example~\ref{ex:domino}, since $\mathtt{22}$ matches itself. To obtain a core on the full domino alphabet $D$, we take the template for $I_{\mathrm{dom}}$ to consist of $R$, equality, and the unary relation $\{d\}$ for each $d\in D$. Every endomorphism preserves each singleton and hence fixes every domino.

To construct a majority polymorphism on $D$, partition the digits into $P=\{0,1,4\}$ and $Q=\{2,3\}$. For three digits in one part, take their median in numerical order. Otherwise take the first input from the part that occurs twice. Apply this rule separately to the left and right digits of three dominoes.

Each domino has both digits in the same part. If the inputs use both parts, the rule therefore takes both digits from the same input domino. If all three use $P$, each has exactly one zero, so the median is zero on the side where at least two inputs have zero and is $1$ or $4$ on the other side. If all three use $Q$, the left digit of each is at most its right digit, and taking medians preserves this inequality. Thus the output belongs to $D$.

Applying the same rule to matching digits preserves $R$, and applying the same operation to equal dominoes preserves equality. Whenever two of three input dominoes agree, the operation returns that domino, so it is a majority operation and preserves every singleton $\{d\}$. Taking this majority on the first three of four inputs gives a quaternary polymorphism that returns $a$ whenever at least three inputs equal $a$. These two polymorphisms witness bounded width~\cite[Theorem~3.7]{BartoKozikRobust}.

\section{Deciding Satisfiability with the Full Instance}\label{sec:static}

Suppose we can inspect every constraint. We give a decision algorithm that repeatedly removes values from variable domains. The question is when it can safely stop and declare the instance satisfiable. We state the bounded-width criterion that justifies this decision and then give a quantitative consequence for instances far from satisfiability.

\subsection{Values supported by the constraints}

By Lemma~\ref{lem:core-retraction}, we may take the input $I$ over the bounded-width core $\Gamma_0$. From here on, $\Sigma_v$ denotes the core alphabet at $v$, and we use the ternary and quaternary polymorphisms from that lemma. Fix upper bounds $q$ on alphabet size and $r$ on arity. For each variable $v\in[n]$, keep a set $A_v\subseteq\Sigma_v$ of candidate values, initially its full alphabet. A domain or relation is \emph{compatible} if it is closed under both polymorphisms, applied coordinatewise to tuples. The full domains and input relations are compatible.

The current domains form the \emph{domain profile} $\boldsymbol{A}=(A_v)_{v\in[n]}$. For each constraint $C\in\mathcal C_I$, write $\boldsymbol v_C=(v_1,\ldots,v_k)$ for its scope after repeated coordinates have been identified as in Section~\ref{sec:preliminaries}. Let $Z_C\subseteq\prod_{i=1}^k\Sigma_{v_i}$ be its allowed relation on those coordinates. Its restriction to the current domains is
\[
                 C[\boldsymbol A]=Z_C\cap\prod_{i=1}^k A_{v_i}.
\]
For $i\in[k]$, a value $a\in A_{v_i}$ has \emph{support} in $C[\boldsymbol{A}]$ if some tuple of $C[\boldsymbol{A}]$ has $i$th entry $a$. Every solution value must have support in every incident constraint. Thus the incident constraints alone give the domain
\[
 U_v\coloneqq A_v\cap\bigcap_{C\ni v}\operatorname{proj}_v C[\boldsymbol{A}].
\]
Here $C\ni v$ means that $v$ occurs in the scope of $C$, and $\operatorname{proj}_v C[\boldsymbol{A}]\subseteq A_v$ is the set of values in the coordinate for $v$. At an isolated variable we take $U_v=A_v$. All projections use the domains before the update. If $U_v\subsetneq A_v$, replacing $A_v$ by $U_v$ preserves every solution. Projections and intersections of compatible relations are compatible, so the new domain is compatible as well. A restricted constraint is \emph{subdirect} if it projects onto the full current domain at each coordinate. When all domains are nonempty, every restricted constraint is subdirect exactly when every value has support in each incident constraint, that is, when $U_v=A_v$ for every $v$.

\subsection{Two ways for a walk to exclude a value}\label{sec:two-graphs}

Assume now that all current domains are nonempty and every value has support at every incident constraint. Keeping the variables and constraint indices of $I$ gives the restricted instance
\[
             J=\bigl([n],(A^J_v)_{v\in[n]},
                    (\boldsymbol v_C,C[\boldsymbol A])_{C\in\mathcal C_I}\bigr),
             \qquad A^J_v=A_v.
\]
We build two graphs whose paths certify that a value cannot return to itself on a closed walk. Directed arcs record implications between set memberships, and undirected edges record equivalences.

A step of a walk in $J$ goes from $u$ to $v$ through a constraint containing both variables. Its relation $R\subseteq A^J_u\times A^J_v$ is the projection of the restricted constraint relation onto the two coordinates. For $S\subseteq A^J_u$, write $R(S)\coloneqq\{b\in A^J_v:(a,b)\in R\text{ for some }a\in S\}$. For $T'\subseteq A^J_v$ write $R^{-1}(T')\coloneqq R^\top(T')$, where $R^\top\subseteq A^J_v\times A^J_u$ is the \emph{transpose relation}. If two successive steps visit domains $X,Y,Z$ and have relations $R_1\subseteq X\times Y$ and $R_2\subseteq Y\times Z$, their \emph{product} $R_1R_2\subseteq X\times Z$ follows $R_1$ and then $R_2$ through a common value in $Y$.

A \emph{walk} in $J$ is a sequence $p=(v_0,C_1,v_1,\ldots,C_m,v_m)$ of variables $v_j\in[n]$ and constraints $C_j$ of $J$. For each $j\in[m]$, the scope of $C_j$ contains $v_{j-1}$ and $v_j$. Write $R_j\subseteq A^J_{v_{j-1}}\times A^J_{v_j}$ for that step relation. A \emph{traversal} of $p$ is a tuple $(a_0,\ldots,a_m)\in\prod_{j=0}^m A^J_{v_j}$ with $(a_{j-1},a_j)\in R_j$ for every $j\in[m]$. Its endpoint pair is $(a_0,a_m)$. The \emph{endpoint relation} $R_p\subseteq A^J_{v_0}\times A^J_{v_m}$ consists of all such pairs, equivalently the product of the successive step relations. The empty walk at $v$ has the identity relation on $A^J_v$. A walk is \emph{closed} if $v_m=v_0$. Even on a closed walk, the two endpoint values can differ. The \emph{diagonal support} of a closed walk $p$ at $u$ is the set of values that can return to themselves along $p$,
\[
                 \{a\in A^J_u:(a,a)\in R_p\}.
\]
Every solution assigns the same value to $u$ at both ends of $p$, so we can restrict $A^J_u$ to this set. In Figure~\ref{fig:domino-walk}, the step through $R(u,v)$ followed by equality has endpoint relation $R$. Its diagonal support consists of the two dominoes $\mathtt{22}$ and $\mathtt{33}$ whose digits agree.

\paragraph{Directed paths between opposite guard literals.}
The directed path search looks for a path that carries membership in a set $S$ to membership in a disjoint set $T$ at the same variable. We encode each step by a Boolean clause so that the step supports both the forward implication and its contrapositive. For any finite domain $X$, write $\operatorname{Guard}(X)$ for its \emph{guards}, the ordered pairs $(S,T)$ of disjoint nonempty subsets of $X$. At each CSP variable $v\in[n]$ we introduce one Boolean variable for each unordered pair $\{S,T\}$ with $(S,T)\in\operatorname{Guard}(A^J_v)$. Its two literals are $(v,S,T)$, which tracks membership in $S$, and its complement $(v,T,S)$, which tracks membership in $T$. In Example~\ref{ex:domino}, one literal at $u$ tracks the two dominoes beginning with $0$, and its complement tracks the two ending in $0$. A clause $(a\vee b)$ gives two arcs $\bar a\to b$ and $\bar b\to a$ in the implication graph of the formula. The clauses must guarantee that whenever a solution has its value in the set at the tail of an implication, it also has its value in the set at the head.

For each step $R$ from $u$ to $v$ and guards $(S,T)$ at $u$ and $(S',T')$ at $v$, insert the clause for the implication $(u,S,T)\to(v,S',T')$ whenever
\begin{equation}\label{eq:two-guard-step}
                  R(S)\subseteq S',\qquad R^{-1}(T')\subseteq T .
\end{equation}
The first inclusion propagates membership along the step. The second does the same for the contrapositive $(v,T',S')\to(u,T,S)$ along the reversed step. Include the clauses given by the identity relation at each variable as well. These \emph{intrinsic clauses} allow an assertion to be weakened at the same variable. Denote the resulting 2CNF by $F(J)$, the \emph{guard formula}. Each clause occurrence carries its generating constraint and coordinates, or its variable for an intrinsic clause. Different constraints can therefore supply separate occurrences of the same Boolean clause. Each such clause represents both an implication and its contrapositive. Tautologies are discarded. Steps between different variables use different Boolean variables, and an identity step from a literal to its complement would require $S\subseteq T$. Thus all remaining clauses use two distinct Boolean variables.

In the implication graph $\Imp(F(J))$, a path from a literal $(u,S,T)$ to its complement $(u,T,S)$ projects to a closed CSP walk at $u$. Keep the CSP variable at each vertex and follow the recorded constraint for each nonintrinsic arc. Each step sends the first set at its tail into the first set at its head. Thus every traversal starting in $S$ ends in $T$, which is disjoint from $S$. Intrinsic arcs use the identity step and require no constraint.

\paragraph{Undirected paths between subsets at the same variable.}
The undirected path search looks for two distinct subsets of the same domain whose membership tests agree along a closed walk. If membership in $S$ is equivalent to membership in $T$ upon return to $u$, a value in $S\mathbin{\triangle}T$ cannot be used at $u$. Here $S,T$ need only be different. For example, the walk in Figure~\ref{fig:domino-walk} transports the set of dominoes ending in $2$ to the set beginning with $2$. The two subsets overlap at $\mathtt{22}$ and differ on $\mathtt{23}$.

The undirected graph $H(J)$ has vertex set $V(H(J))=\{(u,S):u\in[n],\ \varnothing\ne S\subsetneq A^J_u\}$. For a step $R$ from $u$ to $v$, join $(u,S)$ and $(v,S')$ if $R(S)=S'$ and $R^{-1}(S')=S$. By subdirectness, these two equalities hold exactly when $a\in S\Leftrightarrow b\in S'$ for every $(a,b)\in R$. Label each edge with the constraint that generated it and keep parallel edges from different constraints distinct. Along a path in $H(J)$ from $(u,S)$ to $(u,T)$, the equivalences compose. For every traversal of the projected walk, the starting value lies in $S$ if and only if the final value lies in $T$. For $a\in S\mathbin{\triangle}T$, the two membership tests disagree, so no traversal can both start and end at $a$. Hence $a$ lies outside the diagonal support of this closed walk.

\begin{lemma}[Restricting a domain along a closed walk]\label{lem:walk-support}
For a variable $v\in[n]$, let $p$ be a closed walk at $v$ through compatible restricted constraints of $J$. Its diagonal support is compatible and contains the value at $v$ of every solution in the current domains. A path in $\Imp(F(J))$ between complementary guard literals at $v$, or a path in $H(J)$ between vertices for distinct subsets of $A_v^J$ at $v$, yields such a walk with diagonal support strictly smaller than $A^J_v$.
\end{lemma}

\begin{proof}
A solution gives a traversal returning to its value at $v$. Let $f$ be either polymorphism and $k$ its arity. Write the fixed walk as $p=(v_0,C_1,v_1,\ldots,C_m,v_m)$ with $v_0=v_m=v$. For $a_1,\ldots,a_k$ in its diagonal support, choose for each $i$ a traversal of this same walk with values $x_{i,0},\ldots,x_{i,m}$, where $x_{i,0}=x_{i,m}=a_i$. At visit $j$ all $k$ values lie in $A^J_{v_j}$, so put $y_j=f(x_{1,j},\ldots,x_{k,j})$. At step $j$ all pairs $(x_{i,j-1},x_{i,j})$ lie in the step relation through $C_j$. Since $f$ preserves this relation, it also contains $(y_{j-1},y_j)$. Thus $y_0,\ldots,y_m$ is a traversal of $p$ with $y_0=y_m=f(a_1,\ldots,a_k)$, proving closure.

For a guard path the support omits its nonempty starting set. For a path in $H(J)$ from $(v,S)$ to $(v,T)$ it omits the nonempty symmetric difference $S\mathbin{\triangle}T$.
\end{proof}

\subsection{When can domain reduction stop?}

If the guard formula is unsatisfiable, its implication graph has a literal and its complement in one strongly connected component, so it supplies a path that shrinks a domain. In $H(J)$, a path between distinct subsets at the same variable also shrinks its domain. If both tests pass, we must still justify accepting the instance. Here bounded width enters. The following theorem is proved in Section~\ref{sec:structure}.

\begin{theorem}[Satisfiability from the two graph conditions]\label{thm:csp-round-structure}
Let $J$ be a finite CSP instance on $[n]$ with a nonempty current domain $A^J_v\subseteq\Sigma_v$ for each $v\in[n]$. Suppose that the domains and constraint relations are compatible with the idempotent ternary and quaternary polymorphisms witnessing bounded width, and that each constraint projects onto the entire current domain at each coordinate. Assume that $F(J)$ is satisfiable and that, for every $v\in[n]$ and every pair of distinct nonempty subsets $S,T\subsetneq A^J_v$, the vertices $(v,S)$ and $(v,T)$ lie in different connected components of $H(J)$. Then $J$ has a solution in the current domains.
\end{theorem}

\begin{algorithm}[H]
\caption{Deciding satisfiability by domain reduction}\label{alg:static}
\begin{algorithmic}
\State \textbf{Input} A finite instance $I$ on $[n]$ over the core $\Gamma_0$.
\State $A_v \gets \Sigma_v$ for every variable $v$
\While{every $A_v$ is nonempty}
  \State For each $v$, compute the set $U_v$ of values in $A_v$ supported by every incident constraint.
  \If{$U_v\subsetneq A_v$ for some $v$}
    \State $A_v \gets U_v$ for every $v$
    \State \textbf{continue}
  \EndIf
  \State Let $J$ be the restriction of $I$ to the current domains.
  \State Compute the strongly connected components of $\Imp(F(J))$.
  \If{some component contains a guard literal $s=(v,S,T)$ and its complement $\bar s$}
    \State Find a directed path from $s$ to $\bar s$ in that component.
  \ElsIf{a component of $H(J)$ contains $(v,S)$ and $(v,T)$ with $S\ne T$}
    \State Find a path from $(v,S)$ to $(v,T)$ in that component.
  \Else
    \State \Return \textsc{Accept}
  \EndIf
  \State Project the path to a closed CSP walk $p$ at its starting variable $v$.
  \State $A_v \gets \{a\in A_v:(a,a)\in R_p\}$
\EndWhile
\State \Return \textsc{Reject}
\end{algorithmic}
\end{algorithm}

We now use the stopping criterion to prove correctness and the decrease in the domain sizes to bound the number of iterations.

\begin{proposition}\label{prop:static}
On an instance $I$ over $\Gamma_0$, Algorithm~\ref{alg:static} decides satisfiability after at most $\sum_v|\Sigma_v|$ iterations that strictly reduce a domain.
\end{proposition}
\begin{proof}
Every update preserves all solutions and leaves compatible domains, by the support check and Lemma~\ref{lem:walk-support}. Each update decreases the total number of candidate values by at least one. Thus the loop terminates, and rejection certifies unsatisfiability. At acceptance, every domain is nonempty and every constraint is subdirect. The directed path search found no strongly connected component containing both signs of a Boolean variable. The implication graph criterion for 2SAT gives a satisfying assignment of $F(J)$~\cite{APT79}. The undirected path search found that no two distinct subsets at one variable are connected in $H(J)$. Theorem~\ref{thm:csp-round-structure} gives a solution in the surviving domains and hence in the original instance.
\end{proof}

\subsection{How many constraints suffice to repair the instance?}

The stopping criterion gives a bound on the number of constraints we must delete from $J$. Given a partition $\mathcal P$ of $V(H(J))$, let $m_{\mathrm{cut}}$ count edges crossing between parts of $\mathcal P$, counting parallel edges separately. Let $t$ count CSP variables $v$ for which some part of $\mathcal P$ contains both $(v,S)$ and $(v,T)$ with $S\ne T$. The third contribution comes from the guard formula. Write $\tau(F(J))$ for the minimum number of its clauses violated by a Boolean assignment.

\begin{lemma}[Distance bound from a partition]\label{lem:static-repair}
Let $J$ have degree at most $\Delta\ge1$ and nonempty compatible domains with subdirect compatible constraints over the core. For every partition $\mathcal P$ of $V(H(J))$, the numbers $m_{\mathrm{cut}}$ and $t$ defined above satisfy
\[
                      \tau(J)\le\Delta\,\tau(F(J))+m_{\mathrm{cut}}+\Delta t .
\]
\end{lemma}
\begin{proof}
Fix a Boolean assignment attaining $\tau(F(J))$. For each violated clause supplied by a constraint, delete that constraint. For each violated intrinsic clause at $v$, delete all constraints incident to $v$. This deletes at most $\Delta\,\tau(F(J))$ constraints. At each variable isolated because of an intrinsic violation, order its domain and set $(v,S,T)$ true exactly when $\max S>\max T$. Disjointness makes this a Boolean assignment. The inclusions $S\subseteq S'$ and $T'\subseteq T$ preserve the comparison, so the intrinsic clauses hold. Keep the old assignment everywhere else.

Delete the constraint that generated each crossing edge and all constraints incident to the $t$ variables counted above. This deletes at most $m_{\mathrm{cut}}+\Delta t$ further constraints. The domains stay fixed, so deleting constraints only removes guard clauses and edges of $H(J)$. Every remaining path in $H(J)$ lies in one part. At a variable counted in $t$ there are now no nontrivial paths, and at every other variable each part contains at most one of its subsets. The modified Boolean assignment satisfies all surviving guard clauses. The surviving constraints are subdirect on the same nonempty domains, so Theorem~\ref{thm:csp-round-structure} gives a solution after the deletions.
\end{proof}

\section{Satisfiability from the Two Graph Conditions}\label{sec:structure}

We prove Theorem~\ref{thm:csp-round-structure}. Let $J$ have nonempty compatible domains and subdirect compatible constraints. A satisfying assignment of its guard formula chooses one of each pair of opposite guards and respects all the guard implications. In $H(J)$, the theorem assumes that distinct subsets at the same variable lie in different connected components. We will show that under these hypotheses $J$ has a solution.

\begin{figure}[!htb]
 \centering
 \begin{tikzpicture}[manuscript diagram]
 \node[literal node] (r) at (0,0) {$r$};
 \node[literal node] (u1) at (-2.4,.85) {$u_{W_1}$};
 \node[literal node] (v1) at (-2.4,-.85) {$v_{W_1}$};
 \node[literal node] (u2) at (2.4,.85) {$u_{W_2}$};
 \node[literal node] (v2) at (2.4,-.85) {$v_{W_2}$};
 \foreach \v in {u1,v1,u2,v2}
   \draw[draw=black!65] (r) -- node[midway,fill=white,inner sep=1pt] {$=$} (\v);
 \draw[diagram arrow] (u1) -- node[midway,left] {$W_1$} (v1);
 \draw[diagram arrow] (u2) -- node[midway,right] {$W_2$} (v2);
\end{tikzpicture}

 \caption{Two triangles with a shared root. A value $d$ at $r$ extends to a solution exactly when $(d,d)\in W_1\cap W_2$.}
 \label{fig:shared-root}
\end{figure}
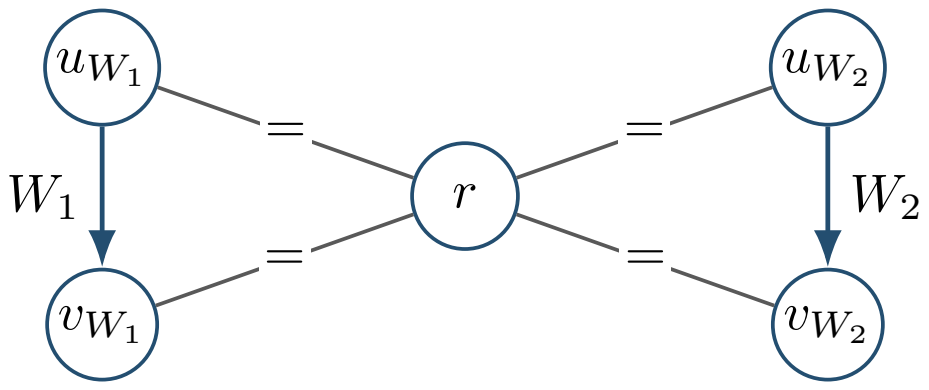

\begin{example}[Two triangles with a shared root]
Consider the two triangles in Figure~\ref{fig:shared-root}. All five variables have the same domain $D$, and the triangles share the root variable $r$. Triangle $i\in\{1,2\}$ has a binary relation $W_i\subseteq D^2$ on its two outer variables $u_{W_i},v_{W_i}$. Two equality constraints copy the root value $d\in D$ to both of them. The triangle admits $d$ at its root exactly when $(d,d)\in W_i$. For example, if the only diagonal pair of $W_1$ is $(0,0)$ and the only diagonal pair of $W_2$ is $(1,1)$, each triangle has a solution on its own. Together they have none. A solution requires a \emph{common diagonal pair} $(d,d)$ belonging to both relations.
\end{example}

The same requirement arises for walks. The endpoint relation of a closed walk at a variable consists of its possible pairs of endpoint values. A solution uses a single value at that variable, so its diagonal pair must belong to every one of these relations.

Suppose, for contradiction, that $J$ satisfies the hypotheses of Theorem~\ref{thm:csp-round-structure} but has no solution. Let $q$ bound its variable domain sizes. From $J$ we obtain an unsatisfiable instance whose variable domains have size at most $q$ and carry majority operations that preserve its constraints coordinatewise. Each coordinate projection is onto, and we can choose guard orientations and orders on nonempty proper subsets of the domains and relations so that these choices agree under projection. Among all unsatisfiable instances with these properties, choose $J_{\mathrm{maj}}$ minimizing the sum of its variable domain sizes.

A \emph{majority algebra} $(D;m)$ is a set $D$ equipped with a ternary operation $m:D^3\to D$ satisfying $m(a,a,b)=m(a,b,a)=m(b,a,a)=a$ for all $a,b\in D$. A partition of $D$ \emph{respects} $m$ if the class of $m(x,y,z)$ is determined by the classes of $x,y,z$. The algebra is \emph{simple} if its only such partitions are the partition into singletons and the one-class partition.

Choose a variable of $J_{\mathrm{maj}}$ with more than one value. We partition its domain so that the classes form a nontrivial simple majority algebra of size at most $q$. Using the common diagonal property of Theorem~\ref{thm:all-common-diagonal}, we find a class $a$ such that every closed walk based at this quotient admits a traversal from $a$ back to $a$. The proof of Lemma~\ref{thm:simple-majority-residual} uses this class to restrict the domains and constraint relations while preserving the properties above. The chosen variable keeps only values in $a$. Any solution using the restricted domains and tuples would solve $J_{\mathrm{maj}}$, so the restricted instance is still unsatisfiable. Its domain sizes have a strictly smaller sum, since the chosen domain shrinks and all other domains can only shrink. This contradicts the choice of $J_{\mathrm{maj}}$ and proves that $J$ has a solution.

\subsection{From the CSP to a system of Helly spaces}

Fix an instance $J$ satisfying the hypotheses of Theorem~\ref{thm:csp-round-structure} and a satisfying assignment of $F(J)$. At each variable $v$, this assignment chooses one of $(v,S,T)$ and $(v,T,S)$ for each pair of disjoint nonempty subsets $S,T$ of its domain. This choice orients the pair. We use $H(J)$ to order \emph{all} nonempty proper subsets of the domain at $v$. Indeed, for any two such subsets $U\ne V$, the theorem assumes that $(v,U)$ and $(v,V)$ lie in different connected components, even when $U\cap V\ne\varnothing$. Number the components of $H(J)$ once, in any order. At each variable $v$, put $U\prec_v V$ if the component of $(v,U)$ has a smaller number than that of $(v,V)$. This gives a strict total order at each variable.

We first extend the orientations and orders to each constraint relation so that projection onto each coordinate recovers the choices at its variable. We then restrict each variable domain and each constraint relation to a nonempty subset. On each restricted set we construct a family of subsets in which every finite collection of pairwise-intersecting nonempty members has a common point. Any solution of this restricted system gives a solution of $J$.

\subsubsection{Guard implications and coordinate projections}

We need to carry the guard choices and subset orders from variable domains to the allowed tuples of each constraint, so that projecting onto a coordinate recovers the choices at its variable.

On a finite nonempty set $X$, recall that $g=(S,T)\in\operatorname{Guard}(X)$ means that $S,T\subseteq X$ are disjoint and nonempty. Put $\bar g=(T,S)$. An \emph{intrinsic guard orientation} is a map $\theta:\operatorname{Guard}(X)\to\{0,1\}$ that chooses exactly one of $g,\bar g$ as true for every guard $g$ and has the following property. Once $(S,T)$ is true, enlarging $S$ or shrinking $T$ must keep the resulting guard true. Equivalently, the true guards are upward closed under
\[
 (S,T)\preceq (S',T')\quad\Longleftrightarrow\quad
                  S\subseteq S',\quad T'\subseteq T .
\]
These are precisely the implications in~\eqref{eq:two-guard-step} for the identity relation on $X$. They depend only on the subsets of $X$, hence the term \emph{intrinsic}.

For finite domains $X,Y$ with guard orientations, a relation $R\subseteq X\times Y$ \emph{respects} these orientations if every implication satisfying~\eqref{eq:two-guard-step} takes a true guard on $X$ to a true guard on $Y$. The contrapositive then gives the same property for $R^\top$ in the reverse direction.

The \emph{data} on a finite nonempty set $X$ consist of an intrinsic guard orientation $\theta$ on $X$ and a strict total order $\prec$ on the nonempty proper subsets of $X$. Write $d=(\theta,\prec)$ for this pair and $\mathcal D(X)$ for the set of all such pairs. To compare the data on a constraint relation with those on one coordinate, identify each subset of the coordinate domain with its inverse image, the set of allowed tuples whose entry at that coordinate belongs to the subset. More generally, a surjection $f:X\to Y$ induces a map $f_*:\mathcal D(X)\to\mathcal D(Y)$. For $d=(\theta,\prec)\in\mathcal D(X)$, the image $f_*d=(\theta',\prec')$ is determined by the following rules for a guard $(S,T)$ on $Y$ and nonempty proper subsets $U,V\subsetneq Y$.
\[
 \theta'(S,T)=\theta(f^{-1}S,f^{-1}T),\qquad
 U\prec' V\ \Longleftrightarrow\ f^{-1}U\prec f^{-1}V .
\]
Surjectivity preserves distinctions between subsets, and inverse images preserve the inclusions defining $\preceq$. For a further surjection $h:Y\to Z$ we have $(h\circ f)_*d=h_*(f_*d)$. The graph of $f$ respects the orientations on $X$ and $Y$. Indeed an implication from $(S,T)$ on $X$ to $(U,V)$ on $Y$ is precisely $(S,T)\preceq(f^{-1}U,f^{-1}V)$.

For a coordinate projection $p$ onto a variable domain, each true guard $(S,T)$ on that domain prescribes a true guard $(p^{-1}S,p^{-1}T)$ on the constraint relation. We need to extend the choices prescribed by all coordinates to an orientation of all guards on the relation.

\begin{lemma}[Extending a guard orientation]\label{lem:guard-extension}
Let $X$ be a finite nonempty domain and $\mathcal P$ a set of guards on $X$. If $g\not\preceq\bar h$ for all $g,h\in\mathcal P$, then there is an intrinsic guard orientation $\theta$ on $X$ with $\theta(g)=1$ for every $g\in\mathcal P$.
\end{lemma}
\begin{proof}
Take the upward closure of $\mathcal P$. If it contained both $u$ and $\bar u$, there would be guards $g,h\in\mathcal P$ with $g\preceq u$ and $h\preceq\bar u$, giving $g\preceq u\preceq\bar h$. For an undecided pair, add one guard and close upwards again. A conflict with a previously true guard would, by contraposition, put the complement of the added guard in the previous upward closure. A conflict between two consequences of the added guard would put it below its own complement, which is impossible for disjoint nonempty sets. Repeating until every pair is decided gives the orientation.
\end{proof}

For a constraint $c$ with scope $(v_1,\ldots,v_k)$, let $Z\subseteq\prod_{i=1}^k A^J_{v_i}$ be its set of allowed tuples, with coordinate projections $p_i:Z\to A^J_{v_i}$. A solution chooses one value per variable and one tuple per constraint, with each tuple projecting to the chosen values. At each variable $v$, the pair $d_v=(\theta_v,\prec_v)$ records the orientation chosen by the satisfying assignment of $F(J)$ and the subset order given by the component numbers in $H(J)$. We seek a guard orientation on $Z$ and a strict total order on its nonempty proper subsets that together induce $d_{v_i}$ under each projection $p_i$.

\begin{example}[Orientations and subset orders for one constraint]
Let $x$ and $y$ both have domain $\{0,1,2\}$ and impose the single constraint $(x,y)\in Z$, where $Z=\{(0,0),(1,1),(1,2),(2,2)\}$ (Figure~\ref{fig:tuple-projections}). The pairs $d_x$ and $d_y$ are not unique. To specify one choice, first observe that membership in $\{0\}$ agrees at $x$ and $y$ for every allowed tuple in $Z$, as does membership in its complement $\{1,2\}$. These are the only nonempty proper subsets whose membership agrees across the two coordinates. Indeed, the three diagonal tuples force the subsets at $x$ and $y$ to coincide, and the tuple $(1,2)$ forces $1$ and $2$ to be either both in or both out. Thus $\{0\}$ and $\{1,2\}$ must appear in the same relative order at $x$ and $y$. All other vertices of $H(J)$ are isolated. In particular, any permutation of the six subsets can serve as a common order at $x$ and $y$. For this example, take
\[
 \{0\}\prec\{1\}\prec\{2\}\prec\{0,1\}\prec\{0,2\}\prec\{1,2\}.
\]

For the orientations, read the tuples in the order $(1,2),(1,1),(2,2),(0,0)$. At each coordinate, declare $(S,T)$ true if the first value encountered in $S\cup T$ belongs to $S$. Thus $\theta_x$ tests the values in the order $1,2,0$, and $\theta_y$ in the order $2,1,0$. The rule respects every guard implication because passing from premise to conclusion can only enlarge the set of tuples selected by the first guard set and shrink the set selected by the second.
In particular, the two inclusions on the right of the figure give an implication from $g=(\{2\},\{1\})$ at $x$ to $g$ at $y$. Our choice gives $\theta_x(g)=0$ and $\theta_y(g)=1$, which satisfies this implication.
\end{example}

\begin{figure}[!htb]
 \centering
 \begin{tikzpicture}[manuscript diagram]
 \node at (2.65,.65) {Membership equivalence};
 \node at (7.7,.65) {Guard implication};
 \draw[black!45] (1.2,.37) -- (4.1,.37);
 \draw[black!45] (4.6,.37) -- (10.8,.37);
 \node at (0,0) {$(x,y)$};
 \foreach \pos/\test in {1.65/{x=0},3.65/{y=0},5.1/{x=2},7.1/{y=2},8.35/{y=1},10.35/{x=1}}
   \node at (\pos,0) {$\test$};
 \node at (2.65,0) {$\Leftrightarrow$};
 \node at (6.1,0) {$\Rightarrow$};
 \node at (9.35,0) {$\Rightarrow$};
 \fill[walkblue!9] (-.68,-1.63) rectangle (10.96,-1.19);
 \foreach \yy/\tuple in {-.47/{(0,0)},-.94/{(1,1)},-1.41/{(1,2)},-1.88/{(2,2)}}{
   \node at (0,\yy) {$\tuple$};
 }
 \draw[black!25] (.85,-.24) -- (.85,-2.1);
 \foreach \pos/\yy in {1.65/-.47,3.65/-.47,8.35/-.94,10.35/-.94,7.1/-1.41,10.35/-1.41,5.1/-1.88,7.1/-1.88}
   \fill[walkblue] (\pos,\yy) circle[radius=2.4pt];
\end{tikzpicture}

 \caption{Each row represents one allowed tuple $(a,b)\in Z$, with $x=a$ and $y=b$. A dot indicates that the tuple satisfies the column heading. The first two columns of dots select the same subset of $Z$. In each pair on the right, the first subset is contained in the second. The shaded tuple $(1,2)$ makes both inclusions strict.}
 \label{fig:tuple-projections}
\end{figure}

For a constraint with allowed tuple set $Z$, the next lemma constructs a guard orientation on $Z$ and a strict total order on the nonempty proper subsets of $Z$. Each coordinate projection takes this pair to the prescribed orientation and subset order at its variable.

\begin{lemma}[Extending guard orientations and subset orders to a constraint relation]\label{lem:tuple-guard-order}
Let $J$ satisfy the hypotheses of Theorem~\ref{thm:csp-round-structure}. Fix a satisfying assignment of $F(J)$ and a numbering of the connected components of $H(J)$. For each variable $v$, let $d_v=(\theta_v,\prec_v)\in\mathcal D(A^J_v)$ consist of the guard orientation induced by this assignment and the order on the nonempty proper subsets of $A^J_v$ induced by this numbering. Let $c$ be any constraint of $J$ with scope $(v_1,\ldots,v_k)$, relation $Z\subseteq\prod_{i=1}^k A^J_{v_i}$, and coordinate projections $p_i:Z\to A^J_{v_i}$. Then there is a pair $d_c=(\theta_c,\prec_c)\in\mathcal D(Z)$ such that $(p_i)_*d_c=d_{v_i}$ for every $i\in[k]$.
\end{lemma}

\begin{proof}
For each $i\in[k]$ and each nonempty $S\subsetneq A^J_{v_i}$, the inverse image $p_i^{-1}S=\{\boldsymbol{z}\in Z:z_i\in S\}$ consists of the allowed tuples whose $i$th coordinate lies in $S$. Assign this set the component number of $(v_i,S)$. For a different coordinate $j\in[k]$ and a nonempty $T\subsetneq A^J_{v_j}$, suppose $p_i^{-1}S=p_j^{-1}T$. Then on every tuple in $Z$, the $i$th entry lies in $S$ if and only if the $j$th entry lies in $T$. Subdirectness makes the two images across the step exactly $T$ and $S$, so the two vertices share a component number. At each coordinate $i$, distinct subsets of $A^J_{v_i}$ have distinct inverse images because $p_i$ is onto, and they have distinct component numbers by hypothesis. Order all the sets of the form $p_i^{-1}S$ by their assigned numbers, breaking ties arbitrarily. Insert all remaining nonempty proper subsets of $Z$ anywhere in this order.

For each guard $(S,T)$ that is true at $v_i$, prescribe $(p_i^{-1}S,p_i^{-1}T)$ as true on $Z$. If a prescribed guard were below the opposite of another prescribed guard under $\preceq$, the two inclusions between inverse images would give \eqref{eq:two-guard-step} from a true guard to a false one across $c$ (or an intrinsic implication at one coordinate). This contradicts the chosen satisfying assignment of $F(J)$. Lemma~\ref{lem:guard-extension} extends the prescribed guards to an intrinsic orientation. The order and the orientation impose separate conditions on $Z$, so together they give the required pair $d_c$.
\end{proof}

\subsubsection{Restricting the data to stable elements}

We next restrict the variable domains and constraint relations so that we can intersect the sets of values reachable along different walks, while preserving the guard orientations and subset orders under projection. To describe how a walk moves among these sets, let $Q$ be a directed multigraph with node set $V(Q)$ and arrow set $E(Q)$. A \emph{diagram} on $Q$ is a tuple
\[
        \mathcal G=\bigl(Q,(X_x)_{x\in V(Q)},(f_e)_{e\in E(Q)}\bigr),
\]
where $X_x$ is the set at node $x$ and $f_e:X_x\to X_y$ is the map assigned to an arrow $e:x\to y$. A node may carry additional structure on $X_x$, such as a majority operation $m_x:X_x^3\to X_x$ or a datum $d_x\in\mathcal D(X_x)$. A walk follows successive arrows in either direction, each step starting where the previous one ended. A traversal assigns a value in $X_x$ to each visit to $x$. Across $e:x\to y$, values $a\in X_x$ and $b\in X_y$ must satisfy $f_e(a)=b$, whether the walk goes from $x$ to $y$ or from $y$ to $x$.

For example, the \emph{projection diagram} of a CSP instance has one node for each variable, carrying its domain, and one for each constraint, carrying its allowed relation. Each position in a constraint's scope gives an arrow from the constraint to the variable in that position, carrying the corresponding coordinate projection. If we choose a value at one node, each walk to another node gives a set of values reachable there. If every closed walk from the chosen value can return to it, we can follow one walk out and another back to see that their reachable sets intersect. To restrict the domain we need a value in \emph{all} these sets. We therefore seek a family of subsets at each node that contains the reachable sets and in which pairwise intersection guarantees a common point. Since a walk can follow a projection in either direction, images and inverse images must take members of one family to members of the other.

A \emph{finite Helly space} is a pair $(X,\mathcal C_X)$, where $X$ is a nonempty finite set and the members of $\mathcal C_X\subseteq 2^X$ are called \emph{convex sets}. The family $\mathcal C_X$ contains $\varnothing$, $X$, and all singletons, and is closed under intersections. It must also satisfy the \emph{Helly property}, meaning that every finite family of pairwise-intersecting nonempty members of $\mathcal C_X$ has a common point. When we restrict $(X,\mathcal C_X)$ to a nonempty $K\in\mathcal C_X$, the induced space is $(K,\mathcal C_K)$ with $\mathcal C_K=\{K\cap L:L\in\mathcal C_X\}$. The members of $\mathcal C_K$ are precisely the convex sets of $X$ contained in $K$, since $\mathcal C_X$ is closed under intersections. They give $K$ the Helly property as well.

Let $V$ be a finite set of variables and $E$ a finite set indexing the constraints. For each $c\in E$, write $k_c$ for its arity and $\boldsymbol v_c=(v_{c,1},\ldots,v_{c,k_c})\in V^{k_c}$ for its ordered scope. A \emph{system of finite Helly spaces} is a tuple
\[
 \mathcal S=\Bigl(V,E,\;
       \bigl((X_v,\mathcal C_v)\bigr)_{v\in V},\;
       \bigl(\boldsymbol v_c,(Z_c,\mathcal C_c),(p_{c,i})_{i\in[k_c]}\bigr)_{c\in E}
       \Bigr).
\]
Each variable $v\in V$ has a finite Helly space $(X_v,\mathcal C_v)$ of values. Each constraint $c\in E$ has a finite Helly space $(Z_c,\mathcal C_c)$ and, for each position $i\in[k_c]$, a surjection $p_{c,i}:Z_c\to X_{v_{c,i}}$. Thus the projection diagram of $\mathcal S$ has node set $V\sqcup E$ and an arrow $c\to v_{c,i}$ carrying $p_{c,i}$ for each scope position. Writing $v=v_{c,i}$, we require $p_{c,i}(L)\in\mathcal C_v$ for every $L\in\mathcal C_c$ and $p_{c,i}^{-1}(K)\in\mathcal C_c$ for every $K\in\mathcal C_v$.

A \emph{solution} of $\mathcal S$ consists of choices $x_v\in X_v$ for $v\in V$ and $z_c\in Z_c$ for $c\in E$ such that $p_{c,i}(z_c)=x_{v_{c,i}}$ for every $c\in E$ and $i\in[k_c]$. We can also equip the spaces with data $d_v\in\mathcal D(X_v)$ and $d_c\in\mathcal D(Z_c)$, each consisting of an intrinsic guard orientation and a strict total order on the nonempty proper subsets. These are \emph{matching data} if $(p_{c,i})_*d_c=d_{v_{c,i}}$ for every $c\in E$ and $i\in[k_c]$.

In the system constructed from $J$ below, $V=[n]$ and $E$ indexes the constraints of $J$, with their original scopes. When discussing one constraint $c$, we abbreviate its scope to $(v_1,\ldots,v_k)$. Here $X_v\subseteq A^J_v$ consists of retained values, $Z_c\subseteq\prod_{i=1}^k X_{v_i}$ consists of retained allowed tuples, and $p_{c,i}(z)=z_i$ for $z\in Z_c$.

\begin{lemma}[Restriction to Helly spaces]\label{lem:csp-to-helly}
Let $J$ satisfy the hypotheses of Theorem~\ref{thm:csp-round-structure}, with data extended to its constraint relations by Lemma~\ref{lem:tuple-guard-order}. One can choose a nonempty set of values $X_v\subseteq A^J_v$ at each variable and a nonempty set $Z_c$ of allowed tuples at each constraint $c$ so that the retained domains and relations form a system $\mathcal S$ of finite Helly spaces with matching data under the coordinate projections. Every solution of $\mathcal S$ gives a solution of $J$.
\end{lemma}

\begin{proof}
We will use Brady's stability theorem~\cite[Theorem~3.15.6]{BradyNotes} to choose which values and tuples to retain. A \emph{subalgebra} is a nonempty subset closed under the operations. Brady's theorem supplies a notion of stability for such subsets. In each variable domain or constraint relation $A$, we keep the elements whose singletons are stable in $A$. Intersecting the stable subalgebras with this set of retained elements will give the nonempty convex sets.

To use the same notion of stability on both sides of every coordinate projection, regard each sort as an algebra whose operations are the idempotent polymorphisms in Theorem~\ref{thm:csp-round-structure}. The bounded-width term identities hold coordinatewise on the finite product of the sorts and persist under finite products, subalgebras and homomorphic images. Brady's criterion applies to the entire class obtained from the product in this way.\footnote{In the terminology of~\cite[Corollary~3.13.9 and Theorem~3.14.1]{BradyNotes}, the bounded-width identities ensure that this class is an affine-free pseudovariety of finite idempotent Taylor algebras, the hypotheses of the stability theorem.} Each sort is an image of the product, each current domain is a subalgebra of its sort, and each constraint relation is a subalgebra of a product of current domains.

Brady's theorem guarantees that there is a binary relation on this class of algebras satisfying the axioms of a \emph{stability concept}~\cite[Definition~3.15.1 and Theorem~3.15.6]{BradyNotes}. Fix one such relation for the entire proof. We call a subalgebra $C$ of $A$ \emph{stable in $A$}, and write $C\unlhd A$, if the chosen relation holds for $(C,A)$ or if $C=A$.

We use the following properties of the relation. Stability is transitive, and two stable subalgebras of $A$ with nonempty intersection have an intersection stable in each of them. Images and inverse images of stable subalgebras under \emph{surjective homomorphisms} (surjections commuting with the operations) are stable in the corresponding algebras~\cite[Definition~3.15.1]{BradyNotes}. A finite family of pairwise-intersecting nonempty stable subalgebras of $A$ has a common point~\cite[Proposition~3.15.3]{BradyNotes}, and each nonempty algebra here contains a stable singleton~\cite[Proposition~3.15.5]{BradyNotes}. Including $A\unlhd A$ preserves these properties.

Call $a\in A$ a \emph{stable element} of $A$ if $\{a\}\unlhd A$, and write $X(A)\coloneqq\{a\in A:\{a\}\unlhd A\}$. For a variable $v$ we take $X_v=X(A^J_v)$, and for a constraint $c$ with allowed tuple set $Z$ we take $Z_c=X(Z)$. The convex sets on $X(A)$ are the empty set and the intersections $C\cap X(A)$, where $C$ ranges over the nonempty stable subalgebras of $A$. The intersection and transitivity properties of stability give $C\cap X(A)=X(C)$. These convex sets include the singletons and are closed under intersections. To verify the Helly property, suppose that the nonempty sets $C_1\cap X(A),\ldots,C_k\cap X(A)$ meet pairwise. Then the $C_i$ meet pairwise, so their intersection is nonempty and stable in $A$. A stable element of this intersection is stable in $A$ by transitivity and hence belongs to every $C_i\cap X(A)$.

For a surjective homomorphism $f:A\to B$ we have $f(X(A))=X(B)$. Images of stable singletons are stable, and the inverse image of each stable singleton contains a stable singleton. Applying the equality to $f|_C:C\to f(C)$ gives $f(C\cap X(A))=f(C)\cap X(B)$, which is convex in $X(B)$ because $f(C)$ is stable in $B$. For a nonempty stable subalgebra $E$ of $B$, the inverse image of $E\cap X(B)$ under $f|_{X(A)}$ is $f^{-1}(E)\cap X(A)$. This is convex in $X(A)$ because $f^{-1}(E)$ is stable in $A$.

We must still choose orders and orientations on the restricted spaces. Choosing them independently at each node could give a constraint space $Z_c$ and a variable space $X_{v_i}$ different orders on subsets corresponding under $p_{c,i}$. We will read both the order and the orientation on $X(A)$ from the original datum on $A$ by lifting subsets in a way that commutes with inverse images. First associate with each $a\in A$ the smallest stable subalgebra $C_a\subseteq A$ containing $a$, the intersection of all such subalgebras. Its stable elements form the set $G_A(a)\coloneqq X(C_a)\subseteq X(A)$. This set is nonempty and equals $\{a\}$ if $a\in X(A)$. The image $f(C_a)$ is stable and contains $f(a)$. Moreover, the inverse image of any stable subalgebra containing $f(a)$ contains $C_a$. Thus $f(C_a)=C_{f(a)}$, where the latter intersection is taken in $B$. Consequently $f(G_A(a))=G_B(f(a))$.

Define the \emph{lift} $P_A:2^{X(A)}\to 2^A$ on each subset $U\subseteq X(A)$ by
\[
                    P_A(U)\coloneqq \{a\in A:G_A(a)\subseteq U\}.
\]
This lift preserves inclusion and disjointness, and $P_A(U)\cap X(A)=U$. We can therefore read the order on subsets and the truth of guards from their lifts. Intrinsic implications remain valid because the lift preserves inclusion. For the restricted map $\widehat f=f|_{X(A)}:X(A)\to X(B)$ and a subset $V\subseteq X(B)$ the identity for $G_A$ gives $P_A(\widehat f^{-1}V)=f^{-1}(P_B(V))$. Thus the data still match under all coordinate projections after restriction to stable elements. In a solution of $\mathcal S$, the tuple $z_c\in Z_c$ chosen for each constraint $c$ is allowed in $J$, and its $i$th entry is the chosen value $x_{v_i}\in X_{v_i}$. Thus the values $x_v$ solve $J$.
\end{proof}

\subsection{Reduction to simple majority algebras}\label{sec:reduction}

We reduce the question of whether a system of Helly spaces has a solution to a property of simple majority algebras. The bound $q$ in the reduction applies to the variable domains $X_v$, even when the constraint spaces $Z_c$ are larger.

For a majority algebra $(D;m)$, a \emph{congruence} $\sim$ is an equivalence relation on $D$ such that the class $[m(x,y,z)]$ depends only on the classes $[x],[y],[z]$. The \emph{quotient algebra} $(D/{\sim}\,;\bar m)$ has these classes as its elements and operation $\bar m([x],[y],[z])=[m(x,y,z)]$. The quotient map takes $x\in D$ to $[x]\in D/{\sim}$. A relation on majority algebras is compatible if it is closed under their coordinatewise majority operation. A subdirect binary relation is \emph{linked} if its bipartite graph, with a separate copy of each coordinate domain, is connected.

A finite simple majority algebra $(D;m)$ has the \emph{common diagonal property} if, for each intrinsic guard orientation $\theta$ on $D$ and each family $\mathcal R$ of linked subdirect compatible relations $R\subseteq D^2$ respecting $\theta$, there is an $a\in D$ such that $(a,a)\in R$ for every $R\in\mathcal R$. Theorem~\ref{thm:all-common-diagonal} proves this property for every nontrivial finite simple majority algebra. We first show what follows from the property at sizes up to a given bound $q$.

\begin{lemma}[Reduction at domain size $q$]\label{thm:simple-majority-residual}
Fix $q\ge1$ and let $\mathcal S$ be a system of finite Helly spaces with matching data and variable domains $X_v$ of size at most $q$. If every nontrivial finite simple majority algebra of size at most $q$ has the common diagonal property, then $\mathcal S$ has a solution.
\end{lemma}

We prove the lemma by contradiction. If $\mathcal S$ has no solution, Lemma~\ref{lem:majority-counterexample} gives an unsatisfiable instance whose variable domains have size at most $q$ and carry majority operations that preserve the constraint relations coordinatewise. Choose one minimizing the sum of its variable domain sizes, and take a nontrivial simple quotient $D$ of one of its variable domains $X_v$. Since $|D|\le |X_v|\le q$, the hypothesis applies to $D$. In Section~\ref{sec:majority-quotient} we use a common diagonal pair for the linked endpoint relations of closed walks at $D$ to restrict $X_v$ to a single quotient class while preserving unsatisfiability, contradicting minimality.

\subsubsection{Obtaining majority operations from an unsatisfiable system of Helly spaces}

Among unsatisfiable systems of Helly spaces with matching data and variable domains of size at most $q$, we will choose a system $\mathcal S_0$ minimizing its largest variable domain size. To obtain majority operations on its domains $X_v$, we build a system $\mathcal T$ with a variable $(v,\boldsymbol{a})$ for every ordered triple $\boldsymbol{a}\in X_v^3$. Its chosen value will be the output of the operation on that triple. If two entries agree, this new variable must take the repeated value. On every nonsingleton domain we need a proper set of possible outputs for each triple, so that minimality gives a solution on smaller domains. Finally, three allowed tuples must yield another allowed tuple when we combine their entries coordinatewise. For each triple of points in a constraint space $Z_c$, we will therefore choose a candidate set that projects onto the candidate set for each corresponding triple of variable values. The next lemma supplies these sets and preserves the matching data on them.

For finite Helly spaces $(X,\mathcal C_X)$ and $(Y,\mathcal C_Y)$, a map $f:X\to Y$ \emph{preserves convex sets under images and inverse images} if
\begin{equation}\label{eq:helly-convex-images}
 f(C)\in\mathcal C_Y \quad(C\in\mathcal C_X),
 \qquad
 f^{-1}(E)\in\mathcal C_X \quad(E\in\mathcal C_Y).
\end{equation}
The coordinate projections $p_{c,i}:Z_c\to X_{v_i}$ in a system of Helly spaces are surjective and satisfy~\eqref{eq:helly-convex-images}. For nonempty $C\in\mathcal C_X$, write $f|_C:C\to f(C)$ for the restricted surjection. On triples we write $f(\boldsymbol{a})=(f(a_1),f(a_2),f(a_3))$ for $\boldsymbol{a}=(a_1,a_2,a_3)\in X^3$.

\begin{lemma}[Convex restrictions and triples]\label{lem:helly-majority-domains}
The following hold for finite Helly spaces.
\begin{enumerate}
\item[(i)] Each datum $d\in\mathcal D(X)$ induces a datum $d_C\in\mathcal D(C)$ on every nonempty $C\in\mathcal C_X$. For every surjection $f:X\to Y$ satisfying~\eqref{eq:helly-convex-images}, $(f|_C)_*d_C=(f_*d)_{f(C)}$.
\item[(ii)] There is a single rule assigning to every finite Helly space $(X,\mathcal C_X)$ a map $K_X:X^3\to\mathcal C_X$. For each triple $\boldsymbol a\in X^3$, the set $K_X(\boldsymbol a)$ is nonempty, is proper if $|X|>1$, and equals $\{a\}$ if $a$ occurs at least twice in $\boldsymbol a$.

Let $(Y,\mathcal C_Y)$ be another finite Helly space, with $K_Y$ given by the same rule. For every surjection $f:X\to Y$ satisfying the image and inverse-image conditions~\eqref{eq:helly-convex-images} and every $\boldsymbol a\in X^3$,
\[
                 f(K_X(\boldsymbol{a}))=K_Y(f(\boldsymbol{a})).
\]
\end{enumerate}
\end{lemma}

\begin{proof}
For (i), we need to lift subsets of $C$ back to $X$ so that we can use the orientation and order already given on $X$. As in the restriction to stable elements, we associate to each $a\in X$ a nonempty subset of $C$ by putting
\[
 G_C(a)\coloneqq C\cap\!\!\bigcap_{\substack{L\in\mathcal C_X,\ a\in L\\
                                     L\cap C\ne\varnothing}}\!\! L .
\]
The sets in the intersection meet pairwise, so $G_C(a)$ is nonempty. When $a\in C$, the singleton $\{a\}$ occurs in the intersection. Fix a surjection $f:X\to Y$ satisfying~\eqref{eq:helly-convex-images}. We claim $f(G_C(a))=G_{f(C)}(f(a))$. For the inclusion from left to right, pull each defining target set back to $X$. For the reverse inclusion, let $y\in G_{f(C)}(f(a))$. The convex fiber $f^{-1}(\{y\})$ meets $C$ and each defining $L$, because $f(L)$ is a convex set containing $f(a)$ and meeting $f(C)$. Helly gives a point of this fiber in $G_C(a)$. Now lift subsets $U\subseteq C$ to $\{a\in X:G_C(a)\subseteq U\}$. As for stable elements, the lifts preserve inclusions and disjointness, restrict to $U$ on $C$, and commute with inverse images under $f|_C$. Reading both parts of $d$ on the lifts proves (i).

For (ii), fix a finite Helly space $(X,\mathcal C_X)$ and a triple $\boldsymbol a=(a_1,a_2,a_3)\in X^3$. Let $T_X$ be the intersection of the three \emph{convex hulls} of pairs of entries, where the hull of a set is the intersection of the convex sets containing it. The three hulls meet pairwise, so $T_X$ is nonempty and convex. Set $K_X(\boldsymbol a)\coloneqq G_{T_X}(a_1)$, a nonempty convex subset of $T_X$. If an entry $a$ is repeated, then $T_X=\{a\}$ because one of the hulls is $\{a\}$. If $|X|>1$, either $T_X$ is proper or $T_X=X$ and $G_{T_X}(a_1)=\{a_1\}$.

Now let $f:X\to Y$ be a surjection satisfying~\eqref{eq:helly-convex-images}. Apply the same construction in $(Y,\mathcal C_Y)$ to $f(\boldsymbol a)=(f(a_1),f(a_2),f(a_3))$, and write $T_Y$ for the intersection of its three hulls. For each pair $a_i,a_j$, the image of its hull is convex and contains $f(a_i),f(a_j)$, so it contains their hull in $Y$. Conversely, the inverse image of that target hull is convex and contains $a_i,a_j$, so it contains their hull in $X$. Thus $f$ maps each of the three hulls onto its counterpart, giving $f(T_X)\subseteq T_Y$.
Each $y\in T_Y$ belongs to all three target hulls, so its convex fiber $f^{-1}(\{y\})$ meets each of the three source hulls. Since the source hulls also meet pairwise, the Helly property gives a point common to the fiber and all three hulls, hence a point of $T_X$ over $y$. Hence $f(T_X)=T_Y$. Applying the identity for $G_C$ from part~(i) with $C=T_X$ gives $f(K_X(\boldsymbol{a}))=G_{T_Y}(f(a_1))=K_Y(f(\boldsymbol{a}))$.
\end{proof}

We now use the sets $K_X(\boldsymbol a)$ of possible outputs for triples to construct majority operations on the variable domains of an unsatisfiable instance.

\begin{lemma}[An unsatisfiable instance with majority operations on its domains]\label{lem:majority-counterexample}
Let $\mathcal S$ be a system of finite Helly spaces with matching data and variable domains of size at most $q$. If $\mathcal S$ has no solution, there exists an unsatisfiable CSP instance $J_{\mathrm{maj}}$ with matching data on its variable domains and constraint relations. Each variable domain $X_v$ of $J_{\mathrm{maj}}$ has size at most $q$. One can choose majority operations $m_v:X_v^3\to X_v$ such that, for every constraint $c$ with scope $(v_1,\ldots,v_k)$, the relation $R_c\subseteq\prod_{i=1}^k X_{v_i}$ is subdirect and closed under $(m_{v_1},\ldots,m_{v_k})$ applied coordinatewise.
\end{lemma}

\begin{proof}
Since $\mathcal S$ has no solution, we can choose an unsatisfiable system of Helly spaces $\mathcal S_0$ with matching data and variable domains of size at most $q$ whose largest variable domain is as small as possible. Let $V_0$ and $E_0$ index the variables and constraints of $\mathcal S_0$, with spaces $(X_v,\mathcal C_v)$ for $v\in V_0$ and $(Z_c,\mathcal C_c)$ for $c\in E_0$. Set $s\coloneqq\max_{v\in V_0}|X_v|$. Then $s>1$, since with singleton variable domains any choice from each nonempty $Z_c$ projects correctly.

Construct a system of Helly spaces $\mathcal T$ on triples. For each $v\in V_0$ and $\boldsymbol{a}\in X_v^3$, give $\mathcal T$ a variable $(v,\boldsymbol{a})$ with domain $K_{X_v}(\boldsymbol{a})$. For each $c\in E_0$ with scope $(v_1,\ldots,v_k)$ and each $\boldsymbol{z}\in Z_c^3$, give $\mathcal T$ a constraint $(c,\boldsymbol{z})$ with underlying set $K_{Z_c}(\boldsymbol{z})$. The variable at position $i\in[k]$ of its scope is $(v_i,p_{c,i}(\boldsymbol{z}))$. Equip each of these sets with its induced Helly space. For each coordinate $i$, apply Lemma~\ref{lem:helly-majority-domains}(ii) with $X=Z_c$, $Y=X_{v_i}$, and $f=p_{c,i}$ to obtain
\[
 p_{c,i}(K_{Z_c}(\boldsymbol{z}))=K_{X_{v_i}}(p_{c,i}(\boldsymbol{z})),
\]
so restricting $p_{c,i}$ gives the required surjection at position $i$. Since $(p_{c,i})_*d_c=d_{v_i}$ in $\mathcal S_0$, part~(i) of the same lemma ensures that the guard orientation and subset order induced on $K_{Z_c}(\boldsymbol{z})$ project to those induced on $K_{X_{v_i}}(p_{c,i}(\boldsymbol{z}))$. Thus the data in $\mathcal T$ match. Under a restricted projection the image of a convex set is its original image, and the inverse image of a convex set is its original inverse image intersected with the source candidate set. Both are therefore convex in the respective restricted spaces. By part~(ii), each variable domain of size greater than one is replaced by proper subsets, so the largest new variable domain has size less than $s$.

By minimality of $s$, $\mathcal T$ has a solution $\sigma$. Define $m_v:X_v^3\to X_v$ by $m_v(\boldsymbol{a})=\sigma(v,\boldsymbol{a})\in K_{X_v}(\boldsymbol{a})$.
If $a$ occurs at least twice in $\boldsymbol{a}$, then Lemma~\ref{lem:helly-majority-domains}(ii) gives $K_{X_v}(\boldsymbol{a})=\{a\}$. The solution must therefore assign $a$ to $(v,\boldsymbol{a})$, so $m_v(a,a,b)=m_v(a,b,a)=m_v(b,a,a)=a$ for all $a,b\in X_v$. Thus $m_v$ is a majority operation.

Construct $J_{\mathrm{maj}}$ on the variable domains $X_v$ of $\mathcal S_0$. For each constraint $c$ of $\mathcal S_0$ with scope $(v_1,\ldots,v_k)$, take $R_c\subseteq\prod_{i=1}^k X_{v_i}$ to be the image of $Z_c$ under the map $z\mapsto(p_{c,1}(z),\ldots,p_{c,k}(z))$. Each $p_{c,i}$ is onto, so $R_c$ is subdirect.
Given three tuples in $R_c$, choose one preimage for each, obtaining $\boldsymbol{z}\in Z_c^3$. The point $\sigma(c,\boldsymbol{z})\in K_{Z_c}(\boldsymbol{z})$ projects in each coordinate to the majority of the corresponding three entries. Thus $R_c$ is closed under the operations $m_{v_i}$. Project $d_c\in\mathcal D(Z_c)$ along the surjection $Z_c\to R_c$. Its projections to the variables are still their given data, by composition. Any solution of $J_{\mathrm{maj}}$ would extend to a solution of $\mathcal S_0$ by choosing a preimage in $Z_c$ of the assigned tuple in each $R_c$. Thus $J_{\mathrm{maj}}$ is unsatisfiable.
\end{proof}

\subsubsection{Closed walks at a simple quotient}\label{sec:majority-quotient}

For the second step of the reduction, choose an unsatisfiable instance $J_{\mathrm{maj}}$ as in Lemma~\ref{lem:majority-counterexample} minimizing the sum of its variable domain sizes. Fix the majority operation on each variable domain and the matching data supplied by the lemma. We want to shrink a nonsingleton domain $X_v$ while keeping the restricted constraint relations subdirect and their data consistent with those at the variables. To use the common diagonal hypothesis of Lemma~\ref{thm:simple-majority-residual}, choose a nontrivial simple quotient $(D;m_D)$ of $(X_v;m_v)$ and let $\pi:X_v\to D$ be the quotient map. Restricting $X_v$ to values in a single class $a\in D$ would already shrink it. To decide which class we can keep, we will track the classes in which a walk can start and end.

Form $\mathcal G_\pi$ by adjoining to the projection diagram of $J_{\mathrm{maj}}$ a node $r$ carrying $D$ and an arrow $v\to r$ carrying $\pi$. Each constraint node $c$ carries its relation $R_c$, and each variable node $u$ carries its domain $X_u$. The maps on the arrows are
\[
 R_c \xrightarrow{\operatorname{pr}_i} X_{v_i}
       \quad\text{for each $c$ with scope $(v_1,\ldots,v_k)$ and each $i\in[k]$},
 \qquad
 X_v \xrightarrow{\pi} D ,
\]
where $\operatorname{pr}_i(\boldsymbol t)=t_i$ for $\boldsymbol t\in R_c$.

To go from $X_{v_i}$ through $R_c$ to $X_{v_j}$, we choose an allowed tuple with the prescribed $i$th entry and read its $j$th entry. A traversal leaving $D$ at a class $a\in D$ chooses a representative in $X_v$. To return to $a$ it may use any representative of the same class.

The majority operation on a variable node $u$ is $m_u:X_u^3\to X_u$. On a constraint node $c$ use the coordinatewise majority $m_c:R_c^3\to R_c$ given by
\[
             (m_c(\boldsymbol{r},\boldsymbol{s},\boldsymbol{t}))_i=m_{v_i}(r_i,s_i,t_i)
             \qquad(\boldsymbol{r},\boldsymbol{s},\boldsymbol{t}\in R_c,\ i\in[k]).
\]
Lemma~\ref{lem:majority-counterexample} gives closure of $R_c$ under this operation and surjectivity of each $\operatorname{pr}_i$. The displayed identity shows that $\operatorname{pr}_i$ preserves majority. At $r$ the induced majority operation $m_D$ makes the quotient map $\pi$ a surjective majority homomorphism as well.

Each variable node $u$ and constraint node $c$ also carries the datum supplied with $J_{\mathrm{maj}}$, respectively $d_u\in\mathcal D(X_u)$ and $d_c\in\mathcal D(R_c)$. Each datum consists of a guard orientation and a strict total order on the nonempty proper subsets of its node's domain. They satisfy $(\operatorname{pr}_i)_*d_c=d_{v_i}$ at every coordinate. Give the quotient node the datum $d_r=\pi_*d_v\in\mathcal D(D)$, so the data match along the added arrow as well.

We seek one class $a$ such that every closed walk at $D$ admits a traversal from $a$ back to $a$. In terms of endpoint relations, this asks for the pair $(a,a)$ to belong to all of them. We first determine which relations can occur and then show how a common diagonal pair lets us restrict $X_v$ to values in that class.

Each step of a walk respects the guard orientations at its ends. To use the common diagonal hypothesis, we need this property for the endpoint relation of the whole walk. It suffices to factor any implication across that relation into implications between guards at successive visits.

\begin{lemma}[Factoring a guard implication]\label{lem:guard-walk-factor}
Let $X_0,\ldots,X_k$ be sets and, for each $i\in[k]$, let $R_i\subseteq X_{i-1}\times X_i$ be a subdirect relation. Write $R=R_1\cdots R_k\subseteq X_0\times X_k$ for their product in traversal order. For guards $g=(S,T)$ on $X_0$ and $g'=(S',T')$ on $X_k$, the inclusions $R(S)\subseteq S'$ and $R^{-1}(T')\subseteq T$ hold if and only if there are guards $g_i$ on $X_i$ for $0\le i\le k$ such that $g\preceq g_0$, $g_k\preceq g'$, and each $g_{i-1}\to g_i$ satisfies~\eqref{eq:two-guard-step} for $R_i$. In particular, if each step respects the orientations at its ends, the product respects the orientations at the two ends of the walk.
\end{lemma}

\begin{proof}
The image inclusions compose in traversal order, and the inverse-image inclusions compose in reverse order. Conversely, suppose the two inclusions hold for $R$. At cut $i\in\{0,\ldots,k\}$ use the guard $(S_i,T_i)$ on $X_i$ defined by
\[
        S_i=(R_1\cdots R_i)(S),\qquad
        T_i=(R_{i+1}\cdots R_k)^{-1}(T'),
\]
where an empty product denotes identity. Both sets are nonempty by subdirectness. A point in their intersection would join a prefix from $S$ to a suffix ending in $T'$, contrary to $R(S)\subseteq S'$ and $S'\cap T'=\varnothing$. Between consecutive cuts $R_i(S_{i-1})=S_i$ and $R_i^{-1}(T_i)=T_{i-1}$. At the first cut $S_0=S$ and $T_0\subseteq T$, so $(S,T)\preceq(S_0,T_0)$. At the last cut $S_k\subseteq S'$ and $T_k=T'$, giving the final intrinsic implication. The intermediate guards are chosen separately at each visit, including repeated visits to a variable.
\end{proof}

For a walk through $\mathcal G_\pi$, take the $R_i$ in Lemma~\ref{lem:guard-walk-factor} to be the graphs of the successive maps, transposed whenever the walk follows a map backwards. We apply the lemma to closed walks at the simple quotient $D$. If the endpoint relation of a closed walk at $D$ is unlinked, we will also use the subset orders along the walk to show that it is equality. The argument applies to any diagram of surjective majority homomorphisms with matching data. We will use it with $\mathcal G=\mathcal G_\pi$.

\begin{lemma}\label{lem:simple-return-relations}
Let $\mathcal G$ be a diagram in which each node $x$ carries a finite majority algebra $(X_x;m_x)$ and a datum $d_x\in\mathcal D(X_x)$. Suppose each arrow $f:X_x\to X_y$ is a surjective majority homomorphism and satisfies $f_*d_x=d_y$. If a node $r$ carries a nontrivial simple majority algebra $(D;m_D)$, then for every closed walk $p$ at $r$, the endpoint relation $R_p\subseteq D^2$ respects the guard orientation at $D$ and is either a linked subdirect compatible relation or equality.
\end{lemma}

\begin{proof}
Write $R=R_p$ for the endpoint relation of $p$, allowing the two visits to the base node to take different values. Each step uses the graph of a surjective majority homomorphism or its transpose, both subdirect and compatible. Composing them preserves these properties, since triples of traversals can be combined coordinatewise. Each arrow respects the orientations by projection of the data. Lemma~\ref{lem:guard-walk-factor} gives the claim about the orientation at $D$.

Since $R$ is subdirect and compatible, the components of its bipartite graph induce a congruence on each copy of $D$~\cite[Fact~4.1]{Kozik}. If $R$ is unlinked, each congruence has more than one class and hence is equality by simplicity. Each component then consists of one vertex on each side, so $R$ is the graph of a permutation $\sigma:D\to D$.

It remains to show that $\sigma$ preserves the order of the singletons of $D$. Brady rules out a nontrivial cyclic permutation by following an order on quotient classes along a closed walk~\cite[proof of Theorem~3.18.11]{BradyNotes}. Here we use the matching subset orders at successive visits. Cut the walk at any visit to a node with domain $X$, and fix $t\in X$. Let $L_t\subseteq D$ consist of the possible starting values of a prefix ending at $t$, and $R_t\subseteq D$ of the possible final values of a suffix starting at $t$. Subdirectness makes both sets nonempty. Concatenating at $t$ gives $L_t\times R_t\subseteq\operatorname{graph}(\sigma)$, so $L_t=\{a\}$ and $R_t=\{\sigma(a)\}$ for a unique $a\in D$. Group the values $t$ at this cut by their left endpoint $a$. Every $a$ occurs, so these groups form a partition into nonempty proper subsets.

Across any arrow in the walk, a value and its image belong to the groups indexed by the same $a$, since that step extends to a traversal of the whole walk. Thus the group indexed by $a$ in the source of the arrow is the inverse image of the corresponding group in its target, even when the walk traverses the arrow backwards. The projected data therefore preserve the order of any two groups at successive cuts. At the initial and final cuts the corresponding parts are $\{a\}$ and $\{\sigma(a)\}$. Thus $\sigma$ preserves the strict total order on the singletons of $D$. A finite total order admits only the identity order automorphism, so $R$ is equality.
\end{proof}

By Lemma~\ref{lem:simple-return-relations} and the common diagonal hypothesis, we can choose a class $a\in D$ to which every closed walk at $D$ can return. We want to keep only values of $X_v$ in this class. Which values at the other variables and which tuples in each constraint can we keep so that every coordinate projection is still onto? Consider two walks from $D$ to the same node. Follow the first walk out and the second one back, choosing a traversal from $a$ back to $a$. Its value at the end of the first walk is reachable from $a$ along both walks. To pass from these pairwise intersections to a value reachable along every walk, we now use the majority operations to give the nodes the structure of Helly spaces.

In a majority algebra $(X;m)$, a set $C\subseteq X$ is \emph{convex with respect to $m$} if $m(x,y,z)\in C$ whenever at least two of $x,y,z\in X$ belong to $C$. Write $\mathcal C_X$ for the family of these sets, so the space at this algebra is $(X,\mathcal C_X)$. At each node $x$ of $\mathcal G_\pi$, take $\mathcal C_x$ to be the family of subsets of its domain $X_x$ that are convex with respect to its majority operation $m_x$. This uses the coordinatewise majority at a constraint node and the induced majority at the quotient node. The family contains $\varnothing$, $X$, and every singleton, and is closed under intersections. For three pairwise-intersecting nonempty convex sets, the majority of one point from each pairwise intersection belongs to all three sets. For a larger family, intersect each of the other members with the last member. The three-set case makes the resulting family pairwise-intersecting, so induction gives the Helly property.

Under a surjective majority homomorphism $f:X\to Y$, the inverse image of a convex subset of $Y$ is convex in $X$ because $f$ commutes with the majority operations. For a convex set $C\subseteq X$, take a triple in $Y$ with two entries in $f(C)$. Lift those two entries to $C$ and the third to $X$. The majority of the lifts belongs to $C$, so the majority of the original triple belongs to $f(C)$. Thus $f(C)$ is convex in $Y$. Thus the coordinate projections and quotient map $\pi$ of $\mathcal G_\pi$ preserve convex sets under images and inverse images between the Helly spaces $(X_x,\mathcal C_x)$ at their endpoints. Starting from $\{a\}$ at $D$, each walk in $\mathcal G_\pi$ therefore gives a convex set of reachable values at its final node.

The next lemma applies to any finite diagram $\mathcal G$ of Helly spaces with matching data. Here we take $\mathcal G=\mathcal G_\pi$ with the data $d_x\in\mathcal D(X_x)$ already chosen at its nodes, the quotient node $r$ as the starting node, and $U=\{a\}\subseteq D$. The lemma lets us restrict each node in the component of $r$ to values reachable along every walk from $r$ while keeping the arrows onto.

\begin{lemma}[Restriction from a set at one node]\label{lem:convex-return-restriction}
Let $\mathcal G$ be a finite diagram with a finite Helly space $(X_x,\mathcal C_x)$ and a datum $d_x\in\mathcal D(X_x)$ at each node $x$. Suppose each arrow $f:X_x\to X_y$ is surjective, preserves convex sets under images and inverse images, and satisfies $f_*d_x=d_y$. Fix a node $r$ of $\mathcal G$ and a nonempty $U\in\mathcal C_r$. Suppose every closed walk at $r$ has a traversal that starts and ends in $U$. Then we can choose a nonempty $C_x\in\mathcal C_x$ at each node so that $C_r\subseteq U$, every restricted arrow is onto, and the induced data match. If $U=\{a\}$, then $C_r=\{a\}$.
\end{lemma}

\begin{proof}
For a walk $p$ from $r$ to $x$, let $R_p(U)\subseteq X_x$ be the values reachable from $U$ along $p$. For $x$ in the component of $r$, put
\[
                    C_x\coloneqq\bigcap_{p:r\leadsto x} R_p(U).
\]
Each image is nonempty and convex, since an arrow acts by image or inverse image along the walk. For two such walks $p,h$, follow $p$ and then the reverse of $h$. A traversal from $U$ back to $U$ on this closed walk has an intermediate value in $R_p(U)\cap R_h(U)$. Although the intersection ranges over walks, only finitely many distinct subsets of $X_x$ can occur. The Helly property therefore gives $C_x\ne\varnothing$. The empty walk at $r$ gives $C_r\subseteq U$.

For an arrow $f:X_x\to X_y$, append its reverse to each walk ending at $y$. This gives $C_x\subseteq f^{-1}(C_y)$. For $t\in C_y$, append $f$ to every walk $p$ ending at $x$. Then $t\in f(R_p(U))$, so the convex fiber of $t$ meets each $R_p(U)$. These images already meet pairwise, and Helly gives a preimage of $t$ in $C_x$. This proves $f(C_x)=C_y$. Keep the full spaces on other components and apply Lemma~\ref{lem:helly-majority-domains}(i) to every arrow to get matching data on the restrictions.
\end{proof}

\begin{proof}[Proof of Lemma~\ref{thm:simple-majority-residual}]
Fix the domain-size bound $q$ and assume the common diagonal property for simple majority algebras of size at most $q$. Suppose $\mathcal S$ has no solution. Lemma~\ref{lem:majority-counterexample} gives an unsatisfiable instance with matching data and variable domains of size at most $q$. Each domain carries a majority operation, and applying these operations coordinatewise preserves each subdirect constraint relation. Restricting one domain can leave the maximum domain size unchanged, so among instances with these properties and no solution choose $J_{\mathrm{maj}}$ minimizing the \emph{sum} of the variable domain sizes. Choose a variable $v$ whose domain $X_v$ has at least two elements. A maximal proper congruence of its finite majority algebra gives a surjection $\pi:X_v\to D$ onto a nontrivial simple quotient. Form the diagram $\mathcal G_\pi$ from $J_{\mathrm{maj}}$ and $\pi$, giving the quotient node $r$ the datum $d_r=\pi_*d_v$. In particular $|D|\le |X_v|\le q$.

Consider the linked endpoint relations of closed walks at $D$. By Lemma~\ref{lem:simple-return-relations} applied to $\mathcal G_\pi$ at $r$, each such relation respects the guard orientation on $D$. Since $|D|\le q$, the common diagonal hypothesis gives $a\in D$ with $(a,a)$ in every relation in this family. If the family is empty, choose any $a\in D$. All other closed walks at $D$ have equality as their endpoint relation. Thus every closed walk at $D$ can return $a$ to itself.

Use the convex sets defined by the majority operation on each node. The coordinate projections and the quotient map $\pi$ are surjective majority homomorphisms, so they preserve these convex sets under images and inverse images.

Apply Lemma~\ref{lem:convex-return-restriction} to $\mathcal G_\pi$ with $X_r=D$ and $U=\{a\}$. It gives $C_r=\{a\}$ and keeps every restricted map onto. In particular, $\pi(C_v)=\{a\}$, so $C_v\subseteq\pi^{-1}(\{a\})\subsetneq X_v$.

Forget the added quotient node and its arrow. Each restricted constraint relation is a nonempty convex subset of the original relation $R_c$, so it is closed under the coordinatewise majority operation. It projects onto each restricted variable domain with matching data. A solution using these tuples would also solve $J_{\mathrm{maj}}$. The restricted instance therefore contradicts the minimality of $J_{\mathrm{maj}}$, since its variable domain sizes have a smaller sum. Hence $\mathcal S$ has a solution.
\end{proof}

\subsection{A common diagonal pair at every domain size}\label{sec:common-diagonal}

At the simple quotient, all the linked endpoint relations respect the same guard orientation. This orientation chooses between disjoint sets of classes. Why must there be one class to which every closed walk can return? The following theorem supplies such a class at every domain size.

\begin{theorem}[Common diagonal pair]\label{thm:all-common-diagonal}
Let $A$ be a finite set with $|A|>1$ and $m:A^3\to A$ a majority operation such that $(A;m)$ is simple. Let $\theta$ be an intrinsic guard orientation on $A$. For every family $\mathcal R$ of linked subdirect compatible relations $R\subseteq A^2$ respecting $\theta$, there is an $a\in A$ such that $(a,a)\in R$ for every $R\in\mathcal R$.
\end{theorem}

Suppose the theorem fails. Choose a counterexample whose simple majority algebra $(A;m)$ has minimum size $s=|A|$. Write $\theta$ for its guard orientation. By the choice of $s$, every family satisfying the hypotheses on a smaller algebra has a common diagonal pair. Write $\Delta_A\coloneqq\{(a,a):a\in A\}$ for equality on $A$, and let $\mathcal M\subseteq 2^{A^2}$ consist of $\Delta_A$ and \emph{all} linked subdirect compatible relations on $A$ respecting $\theta$. This finite family still has no common diagonal pair. We keep $(A;m)$, $\theta$, and $\mathcal M$ fixed for the rest of this subsection.

We seek a guard $g$ for which one relation in $\mathcal M$ forces $g\to\bar g$ and another forces $\bar g\to g$. Whichever guard $\theta$ chooses as true would then imply its opposite. We first use the minimality of $A$ to rule out certain factorizations through a smaller domain. We use this restriction to obtain a partial order on $A$ and then to derive the two implications for the pair of singletons consisting of its least and greatest elements.

The family $\mathcal M$ is closed under transposes by contraposition, and under products, read from left to right, by Lemma~\ref{lem:guard-walk-factor}. Indeed, products preserve compatibility and subdirectness. For relations $R,S\subseteq A^2$ with $R$ linked and $S$ subdirect, any two left vertices sharing a neighbor in $R$ still share a neighbor in $RS$, since the old neighbor has a successor in $S$. Thus all left vertices are connected and every right vertex has a neighbor. Transposing gives linkedness also when the second factor is linked.

\subsubsection{Factoring through a smaller domain}

Suppose $P\in\mathcal M$ factors as $K_1K_2^\top$ through a smaller majority algebra $(B;m_B)$, where $K_1,K_2\subseteq A\times B$ are linked, subdirect and compatible. We want to show that $P$ contains every diagonal pair. The column of $K_i$ at $b\in B$ is the fiber $K_i^{-1}(\{b\})=\{a\in A:(a,b)\in K_i\}$. It is \emph{full} if it equals $A$. If both factors have a full column at the same $b$, every $a$ can follow $K_1$ to $b$ and $K_2^\top$ back to $a$.

To find a common full column, we will use the following construction first on $A$ and then on $B$. For a finite set $D$ and a finite family $\mathcal W$ of relations $W\subseteq D^2$, construct the \emph{shared-root instance} $I_D(\mathcal W)$ as follows. Introduce one root variable $r$ with domain $D$. For each $W\in\mathcal W$, add two fresh variables $u_W,v_W$ with domain $D$ and the three constraints
\[
            r=u_W,\qquad (u_W,v_W)\in W,\qquad v_W=r .
\]
Each $W$ thus contributes one triangle, and all the triangles share $r$. Figure~\ref{fig:shared-root} shows $I_D(\{W_1,W_2\})$. The two equalities in each triangle force its outer variables to take the root value, so $r=d$ extends to a solution of $I_D(\mathcal W)$ exactly when $(d,d)\in W$ for every $W\in\mathcal W$.

On $A$ and $B$ we use the convex sets determined by their majority operations as in Section~\ref{sec:majority-quotient}. In particular, $U\subseteq A$ is convex if $m(x,y,z)\in U$ whenever at least two of $x,y,z\in A$ belong to $U$. Using the instance on $A$, we show that if such a $U$ is nonempty and $(U\times U)\cap W\ne\varnothing$ for every $W\in\mathcal M$, then $U=A$. In the instance on $B$, we seek one root value $b$ such that every $W\in\mathcal M$ contains a pair $(x,y)$ with both entries in $U=K_1^{-1}(\{b\})\cap K_2^{-1}(\{b\})$. Once we show that $U$ is nonempty and convex, the result on $A$ gives $U=A$, so both fibers equal $A$.

Now equip $D$ with a majority operation $m_D:D^3\to D$ and an intrinsic guard orientation $\theta$. Suppose each $W\in\mathcal W$ is linked, subdirect, compatible with $m_D$, and respects $\theta$. Give each variable of $I_D(\mathcal W)$ the orientation $\theta$. Fix $W\in\mathcal W$. By the assumption that $W$ is linked, its bipartite graph $G_W$ is connected. This graph has a left and a right copy of $D$ and an edge from $a$ on the left to $b$ on the right for each $(a,b)\in W$. If $W$ supplied an edge of $H(I_D(\mathcal W))$ between $(u_W,S)$ and $(v_W,T)$, then $a\in S$ would be equivalent to $b\in T$ for every $(a,b)\in W$. Thus the vertices in $S$ on the left together with those in $T$ on the right would have no edge of $G_W$ to their complement. Since $S$ is nonempty and proper, this would disconnect $G_W$.

Thus only the equality constraints supply edges of $H(I_D(\mathcal W))$, and each such edge joins two copies of the same subset. Any total order on the nonempty proper subsets of $D$ now orders the components, and the common orientation satisfies the guard formula. Lemma~\ref{lem:tuple-guard-order} extends these data to each constraint relation. Use $m_D$ to define the convex sets on $D$ and the coordinatewise majority to define the convex sets in each constraint relation. Subdirectness makes the coordinate projections onto, and compatibility makes them majority homomorphisms. Hence their images and inverse images of convex sets are convex. With the matching data just constructed, $I_D(\mathcal W)$ is a system to which Lemma~\ref{thm:simple-majority-residual} applies whenever its common diagonal hypothesis holds at the required domain size.

On $A$, take $\mathcal W_A=\mathcal M\setminus\{\Delta_A\}$, the family of linked members of $\mathcal M$. Since $\Delta_A$ contains every diagonal pair and $\mathcal M$ has no common diagonal pair, $I_A(\mathcal W_A)$ is unsatisfiable. At \emph{any} variable its closed walks have endpoint relations in $\mathcal M$. To see this also in the diagram of coordinate projections, split a walk at every variable visit. Passing through a constraint node gives its binary relation or its transpose when the walk uses different coordinates, and equality when it returns through the same coordinate, by surjectivity. The resulting product belongs to $\mathcal M$, including equality for the empty walk.

It follows that for every nonempty proper convex $U\subset A$ there is a $W\in\mathcal M$ disjoint from $U\times U$. Otherwise every closed walk at $r$ would have a traversal from $U$ back to $U$. Apply Lemma~\ref{lem:convex-return-restriction} to the projection diagram of $I_A(\mathcal W_A)$ at its root $r$, whose domain is $X_r=A$. The resulting system $\mathcal S_U$ would have a nonempty convex set $C_x$ at each node $x$, with $C_r\subseteq U$, all coordinate projections onto, and matching data. At each node $x$ with restricted set $C_x$, take as convex sets the intersections $C_x\cap L$, where $L$ ranges over the original convex sets at $x$. The restricted coordinate projections still preserve convex sets under images and inverse images. Every tuple in a restricted equality constraint has the form $(x,x)$, so its two coordinate projections have the same image. Since both projections are onto, the two restricted variable domains coincide. Each $u_W$ and $v_W$ is joined to $r$ by an equality constraint, so every restricted variable domain would equal the root domain and have size at most $|U|\le s-1$. Minimality of $s$ supplies the common diagonal hypothesis of Lemma~\ref{thm:simple-majority-residual} at $q=s-1$. Thus $\mathcal S_U$ would have a solution, which would also solve $I_A(\mathcal W_A)$, a contradiction.

We now use this property of the convex subsets of $A$ to find a common full column in relations from $A$ to $B$.

\begin{lemma}[A common full column]\label{lem:common-diagonal-fiber}
Let $(B;m_B)$ be a majority algebra with $1\le |B|<s$, and let $K_1,\ldots,K_t\subseteq A\times B$ be linked subdirect compatible relations, with $t\ge1$. If each $K_iK_j^\top$ contains a member of $\mathcal M$, there is a $b\in B$ with $K_i^{-1}(\{b\})=A$ for every $i$.
\end{lemma}

\begin{proof}
First we choose an orientation on $B$ respected by all the $K_i$ with $\theta$ on $A$. Whenever a guard that is true under $\theta$ implies a guard on $B$ across some $K_i$, we require the latter guard to be true.

Take any two guards $h=(S,T)$ and $h'=(U,V)$ on $B$ required to be true in this way. Choose true guards $g,g'$ on $A$ giving the implications $g\xrightarrow{K_i}h$ and $g'\xrightarrow{K_j}h'$. Since $h'=(U,V)$ must be true, its opposite $\overline{h'}=(V,U)$ must be false. A conflict would arise if $h\preceq\overline{h'}$, meaning $S\subseteq V$ and $U\subseteq T$, because then making $h$ true would force $\overline{h'}$ to be true as well. Suppose these inclusions hold. Taking the contrapositive of $g'\xrightarrow{K_j}h'$ gives the last step in the chain
\[
          g \ \xrightarrow{K_i}\ h \ \preceq\ \overline{h'}
                \ \xrightarrow{K_j^\top}\ \overline{g'} .
\]
By Lemma~\ref{lem:guard-walk-factor} the two inclusions in~\eqref{eq:two-guard-step} hold for $K_iK_j^\top$ and these endpoint guards. Both inclusions persist on every subrelation, hence on the member of $\mathcal M$ contained in the product. This would imply the false guard $\overline{g'}$ from the true guard $g$, contradicting the fact that every member of $\mathcal M$ respects $\theta$. Thus $h\not\preceq\overline{h'}$ for every such pair. By Lemma~\ref{lem:guard-extension}, an intrinsic orientation on $B$ makes all the required guards true. Each $K_i$ therefore respects the orientations on $A$ and $B$, and by contraposition $K_i^\top$ respects them in the reverse direction.

To apply minimality on $B$, we express a condition on the fibers of the $K_i$ as a diagonal condition on $B$. A candidate $b\in B$ must work for each $i,j\in[t]$ and $W\in\mathcal M$. For these $i,j,W$, we want a pair $(x,y)\in W$ with $(x,b)\in K_i$ and $(y,b)\in K_j$. This says precisely that $(b,b)\in K_i^\top W K_j$, so we seek a common diagonal pair for all these relations. Put $\mathcal W_B=\{K_i^\top W K_j : i,j\in[t],\ W\in\mathcal M\}$. Its members are compatible, subdirect and linked, and respect the chosen orientation by Lemma~\ref{lem:guard-walk-factor}. Thus the construction above gives $I_B(\mathcal W_B)$ the required Helly spaces and matching data. Every variable, including the root, has domain $B$. Minimality of $s$ therefore gives the hypothesis of Lemma~\ref{thm:simple-majority-residual} at $q=|B|<s$, irrespective of the sizes of the constraint relations or the congruences of $B$. The lemma gives a solution of $I_B(\mathcal W_B)$ whose root value $b\in B$ satisfies $(b,b)\in K_i^\top W K_j$ for every $i,j,W$.

For $i\in[t]$, put $U_i=K_i^{-1}(\{b\})=\{x\in A:(x,b)\in K_i\}$. This set is nonempty because $K_i$ projects onto $B$. To prove convexity, take any $x_1,x_2,x_3\in A$ with at least two in $U_i$. For each $x_j\in U_i$, set $b_j=b$, so that $(x_j,b_j)\in K_i$. For any remaining $x_j$, choose $b_j\in B$ with $(x_j,b_j)\in K_i$, which is possible because $K_i$ projects onto $A$. Applying $m$ and $m_B$ coordinatewise to these three pairs gives
\[
       \bigl(m(x_1,x_2,x_3),m_B(b_1,b_2,b_3)\bigr)\in K_i
\]
by compatibility. At least two of $b_1,b_2,b_3$ equal $b$, so the second coordinate is $b$. By the definition of $U_i$, the first coordinate $m(x_1,x_2,x_3)$ belongs to $U_i$, proving convexity.

Taking $W=\Delta_A$ in $(b,b)\in K_i^\top W K_j$ gives $U_i\cap U_j\ne\varnothing$ for every $i,j$. Fix any $W\in\mathcal M$. For each $i$, take the two subsets $\{(x,y)\in W:x\in U_i\}$ and $\{(x,y)\in W:y\in U_i\}$. Both are convex in $W$ for the coordinatewise majority, since they are inverse images of $U_i$ under the coordinate projections. Two on the same coordinate meet by the fiber intersections and surjectivity. Two on different coordinates meet because $(b,b)\in K_i^\top W K_j$. Put $U\coloneqq\bigcap_i U_i$. The Helly property of the majority algebra on $W$ gives a tuple in $W\cap(U\times U)$. Thus $U$ is nonempty and convex in $A$, and every $W$ contains such a tuple. We showed using $I_A(\mathcal W_A)$ that for every proper nonempty convex $U$ some member of $\mathcal M$ misses $U\times U$. Hence $U=A$, and every $a\in A$ is related to $b$ by every $K_i$.
\end{proof}

A common full column in two factors provides a return path for every value of $A$. This gives the following obstruction to factorization.

\begin{corollary}[Factoring a relation that misses a diagonal pair]\label{cor:no-small-factor}
If $P\in\mathcal M$ misses $(a,a)$ for some $a\in A$, then $P$ cannot factor as $K_1K_2^\top$ through a majority algebra $(B;m_B)$ of size less than $s$ with linked subdirect compatible factors $K_1,K_2\subseteq A\times B$.
\end{corollary}
\begin{proof}
Suppose $P=K_1K_2^\top$. To apply Lemma~\ref{lem:common-diagonal-fiber}, we check that each $K_iK_j^\top$ with $i,j\in\{1,2\}$ contains a member of $\mathcal M$. For $i\ne j$, the products are $K_1K_2^\top=P$ and $K_2K_1^\top=P^\top$, both in $\mathcal M$ since $\mathcal M$ is closed under transposes. For $i=j$, subdirectness gives $\Delta_A\subseteq K_iK_i^\top$, and $\Delta_A\in\mathcal M$. The lemma therefore gives a common full column $b\in B$. In particular, $(a,b)\in K_1\cap K_2$, so $(a,a)\in K_1K_2^\top=P$, a contradiction.
\end{proof}

\subsubsection{An order from two closed walks}

From two closed walks in the unsatisfiable instance $I_A(\mathcal W_A)$ we construct a partial order on $A$ with a least element $0$ and a greatest element $1$. We will use their positions in this order to show that relations in $\mathcal M$ force both implications between $(\{0\},\{1\})$ and $(\{1\},\{0\})$.

We will choose an idempotent power of the endpoint relation of a closed walk. To use this power as an order, we first show that every idempotent relation in $\mathcal M$ contains every diagonal pair.

\begin{lemma}[Diagonals of idempotent relations]\label{lem:idempotent-reflexive}
If $H\in\mathcal M$ and $H^2=H$, then $H$ contains every pair $(a,a)$ for $a\in A$.
\end{lemma}
\begin{proof}
For equality there is nothing to prove. Otherwise $H$ is linked, and $H^2=H$ gives transitivity. Let $E\coloneqq\{e\in A:(e,e)\in H\}$. For each $(x,y)\in H$ there is an $e\in E$ with $(x,e),(e,y)\in H$. Indeed, $H^j=H$ for all $j\ge1$, so there are directed walks from $x$ to $y$ of every positive length. A sufficiently long one repeats an interior vertex $e$. By transitivity $(x,e),(e,e),(e,y)\in H$. Subdirectness now gives each vertex both a successor and a predecessor in $E$. Compatibility of $H$ makes $E$ a majority subalgebra.

Put $K_1\coloneqq H\cap(A\times E)$ and $K_2\coloneqq H^\top\cap(A\times E)$. Both are compatible and subdirect. To see that $K_1$ is linked, take a bipartite path for $H$ between any two left vertices. Replace each right vertex $y$ by a successor $e\in E$. Transitivity retains its incident edges, and every vertex of $E$ on the right has a neighbor. Use the same argument for $H^\top$ to get linkedness of $K_2$. The edge factorization and transitivity give $H=K_1K_2^\top$. If $E\subsetneq A$, choose $a\in A\setminus E$. Then $H$ misses $(a,a)$ and factors through the smaller algebra $E$, contradicting Corollary~\ref{cor:no-small-factor}. Thus $E=A$.
\end{proof}

With reflexivity established for idempotent relations, we return to the construction of the order on $A$.

\begin{lemma}\label{lem:common-diagonal-order}
There is a compatible partial order $\le$ on $A$ whose relation $H=\{(x,y)\in A^2:x\le y\}$ belongs to $\mathcal M$. The order has a strict comparison, a least element $0$, and a greatest element $1$, and $(A,\le)$ is a lattice.
\end{lemma}

\begin{proof}
\emph{Two closed walks.} In the shared-root instance $I_A(\mathcal W_A)$, we seek a variable $v$, a value $a\in A$, and closed walks $p,q$ at $v$ such that $a$ cannot return to itself on any walk consisting of a positive number of repetitions of $p,q$ followed by one more copy of $p$. Equivalently, we want
\[
                    (a,a)\notin (R_pR_q)^j R_p \qquad(j\ge1).
\]
This condition gives $(R_pR_q)^j\ne A^2$ for every $j\ge1$. Indeed, if any such power equaled $A^2$, then appending $R_p$ would give $A^2R_p=A^2$ by subdirectness, and the product would contain $(a,a)$.

Kozik's $pq$ theorem gives the required walks on $I_A(\mathcal W_A)$. To check its hypotheses, follow Kozik~\cite[Section~3]{Kozik} and add all singleton unary relations and then all unary relations definable by existentially quantified conjunctions of constraints and equalities. Every endomorphism preserves each singleton and thus fixes every element, so the expanded template is a rigid core. Its majority polymorphism preserves all the added relations and gives the algebraic hypothesis of Kozik's theorem.\footnote{A majority term gives congruence distributivity~\cite[Theorem~A.4.4 and Example~A.4.2]{BradyNotes}, which implies the meet-semidistributivity required by Kozik.} Give each variable its full unary domain $A$. Every binary constraint projects onto $A$ at both ends. Thus each value has support in every incident constraint, which is the arc-consistency hypothesis in Kozik's theorem. The contrapositive of Kozik's theorem~\cite[Definition~A.1 and Theorem~A.2]{Kozik} now supplies $v,a,p,q$ as above. Both endpoint relations $R_p,R_q$ belong to $\mathcal M$, as shown for every closed walk in $I_A(\mathcal W_A)$.

There are only finitely many binary relations on $A$, so the powers of $R_pR_q$ are eventually periodic. Choose $k$ divisible by a period and at least as large as the exponent at which periodicity begins. The powers at $k$ and $2k$ then agree, so $H=(R_pR_q)^k$ satisfies $H^2=H$. The argument above at $j=k$ gives $H\ne A^2$. Since $\mathcal M$ is closed under products, $H\in\mathcal M$, and Lemma~\ref{lem:idempotent-reflexive} gives reflexivity of $H$. 
The identity $H^2=H$ also gives transitivity. The missing pair $(a,a)$ in $(R_pR_q)^kR_p$ rules out $R_p=R_q=\Delta_A$, so at least one factor is linked and hence $H$ is linked. 
Its symmetric part $H\cap H^\top$ is a compatible equivalence, hence a congruence. Simplicity and $H\ne A^2$ force that congruence to be equality. Thus $H$ is a partial order, which we denote by $\le$. Since $|A|>1$, equality has a disconnected bipartite graph. The linked relation $H$ therefore contains a strict comparison.

\emph{The two ends of the order.} Let $B\subseteq A$ be the set of maximal elements of this order. The strict comparison gives $1\le |B|<s$. Define $m_B:B^3\to B$ by choosing, for each triple $(b_1,b_2,b_3)\in B^3$, an output $m_B(b_1,b_2,b_3)$ that is a maximal element above $m(b_1,b_2,b_3)$. If an input $b$ is repeated, then $m$ returns $b$, already maximal, so the only possible choice is $b$. Thus $m_B$ is a majority operation. Put $K\coloneqq\{(x,b)\in A\times B:x\le b\}$. Compatibility of the order makes $m$ monotone, so $x_i\le b_i$ for all $i$ gives $m(x_1,x_2,x_3)\le m(b_1,b_2,b_3)\le m_B(b_1,b_2,b_3)$. This proves compatibility of $K$. It is subdirect. To connect any two left vertices in $K$, take a bipartite path between them in the order relation. Replace each right vertex by a maximal element above it. Transitivity preserves each edge, and every maximal element has a neighbor in $K$. Since $KK^\top$ contains $\Delta_A$, Lemma~\ref{lem:common-diagonal-fiber} gives a full column, hence a greatest element $1$. The reverse order is also linked and compatible and belongs to $\mathcal M$. Applying the same argument to it gives a least element $0$.

Finally, for $x,y\in A$, the element $m(x,y,0)$ lies below both $x$ and $y$, by monotonicity and the identities $m(x,y,x)=x$ and $m(x,y,y)=y$. Each common lower bound $z$ lies below $m(x,y,0)$ because $z=m(z,z,0)$. Thus $x\wedge y=m(x,y,0)$, and dually $x\vee y=m(x,y,1)$.
\end{proof}

\subsubsection{Opposite implications at the two ends of the order}

For the guard $g=(\{0\},\{1\})$, a relation $P$ forces $g\to\bar g$ if every pair of $P$ with a $0$ in either coordinate has a $1$ in the other. The next lemma gives this property for any proper relation in $\mathcal M$ closed upwards in both coordinates. Applying it in the reverse order gives $\bar g\to g$ for a proper relation closed downwards in both coordinates.

\begin{lemma}\label{lem:common-diagonal-upper}
Suppose $P\in\mathcal M$ satisfies $P\subsetneq A^2$ and is upward closed in both coordinates of the order in Lemma~\ref{lem:common-diagonal-order}. Then $P(\{0\})=P^{-1}(\{0\})=\{1\}$.
\end{lemma}

\begin{proof}
The row $P(\{0\})=\{y\in A:(0,y)\in P\}$ is nonempty by subdirectness. Since $1$ is the greatest element, upward closure in the second coordinate gives $(0,1)\in P$. We must exclude every other entry in this row. Also, $(0,0)\notin P$, since upward closure from $(0,0)$ would give $P=A^2$.

Suppose $(0,e)\in P$ for some $e<1$. We will show that every pair in $P$ can then be recovered from a pair whose second coordinate lies in $B=\{b\in A:b\le e\}$. Since $1\notin B$, this will give a factorization through a smaller algebra, contrary to Corollary~\ref{cor:no-small-factor}.

Upward closure in the first coordinate gives $(x,e)\in P$ for every $x\in A$. Fix $u$ with $(u,0)\in P$, using subdirectness in the second coordinate. For any $(x,y)\in P$, apply majority coordinatewise to $(x,y)$, $(x,e)$, and $(u,0)$. The first coordinate is $m(x,x,u)=x$ and the second is $m(y,e,0)=y\wedge e$. Compatibility of $P$ thus gives $(x,y\wedge e)\in P$. In particular, for every $(x,y)\in P$ we have a $b=y\wedge e$ in $B$ with $(x,b)\in P$ and $b\le y$. Conversely, given such a $b$, upward closure in the second coordinate gives $(x,y)\in P$. This is exactly the factorization $P=K_1K_2^\top$ with
\[
 K_1=P\cap(A\times B),\qquad K_2=\{(y,b)\in A\times B:b\le y\}.
\]
Monotonicity of $m$ makes $B$ a majority subalgebra, and compatibility of $P$ and of the order gives compatibility of the two factors. For every $b\in B$, subdirectness and upward closure of $P$ give $(1,b)\in K_1$, and $b\le1$ gives $(1,b)\in K_2$. Both factors thus have a full row at $1$. They also have full columns, at $e$ for $K_1$ and at $0$ for $K_2$, so both are linked and subdirect. Corollary~\ref{cor:no-small-factor} rules out this factorization because $P$ misses $(0,0)$ and $|B|<s$. Hence no $e<1$ belongs to $P(\{0\})$, leaving $P(\{0\})=\{1\}$. Applying the same argument to $P^\top\in\mathcal M$ gives $P^{-1}(\{0\})=\{1\}$.
\end{proof}

\begin{proof}[Proof of Theorem~\ref{thm:all-common-diagonal}]
Let $H=\{(x,y)\in A^2:x\le y\}$ be the order from Lemma~\ref{lem:common-diagonal-order}, with least element $0$ and greatest element $1$. Since $\mathcal M$ has no common diagonal pair, choose $R,S\in\mathcal M$ missing $(0,0)$ and $(1,1)$, respectively. The product $P=H^\top R H$ contains $(x,y)$ exactly when some $(u,v)\in R$ has $u\le x$ and $v\le y$. Thus it is upward closed and still misses $(0,0)$. Dually $Q=H S H^\top$ is downward closed and still misses $(1,1)$. Both products belong to $\mathcal M$. Lemma~\ref{lem:common-diagonal-upper}, applied to $P$ in the order $H$ and to $Q$ in the dual order, gives
\[
    P(\{0\})=P^{-1}(\{0\})=\{1\},\qquad
    Q(\{1\})=Q^{-1}(\{1\})=\{0\}.
\]
Take $g=(\{0\},\{1\})$, a guard since $0\ne1$. For $g\to\bar g$ the two inclusions of~\eqref{eq:two-guard-step} require $P(\{0\})\subseteq\{1\}$ and $P^{-1}(\{0\})\subseteq\{1\}$. For $\bar g\to g$ they require $Q(\{1\})\subseteq\{0\}$ and $Q^{-1}(\{1\})\subseteq\{0\}$. Thus $P$ and $Q$ force opposite implications between complementary guards. Whichever one $\theta$ chooses as true implies the false one, a contradiction.
\end{proof}

\begin{proof}[Proof of Theorem~\ref{thm:csp-round-structure}]
Fix a satisfying assignment of $F(J)$ and number the components of $H(J)$. Lemma~\ref{lem:tuple-guard-order} extends the resulting guard orientations and subset orders to the constraint relations. Lemma~\ref{lem:csp-to-helly} then restricts the domains and relations of $J$ to a system $\mathcal S$ of finite Helly spaces with matching data.

Let $q$ be the largest variable domain size of $J$. Each restricted variable domain still has size at most $q$. Theorem~\ref{thm:all-common-diagonal} gives the common diagonal property for every nontrivial simple majority algebra of size at most $q$, so Lemma~\ref{thm:simple-majority-residual} gives a solution of $\mathcal S$. For each constraint $c$ of $J$ with scope $(v_1,\ldots,v_k)$, this solution chooses an allowed tuple $z_c\in Z_c$ whose $i$th entry is the chosen value $x_{v_i}\in X_{v_i}$. These values therefore solve $J$ in its current domains.
\end{proof}

\section{Finding Domain Reductions with Sublinear Queries}\label{sec:csp-round}

How can we find values to remove from the current domains using only sublinear queries? With access to the full instance, Algorithm~\ref{alg:static} first checks for empty domains and removes values that lack support in an incident constraint. Suppose every domain is nonempty and every remaining value has support, and let $J$ be the instance restricted to these domains. The algorithm then looks for complementary guard literals in the same strongly connected component of the implication graph of $F(J)$, or for two distinct subsets of one variable's domain in the same connected component of $H(J)$. In either case, a path between the two vertices gives a closed CSP walk on which some value cannot return to itself, so we can remove that value. If neither case occurs, Theorem~\ref{thm:csp-round-structure} guarantees a solution in the current domains. Finding one such path suffices to shrink a domain, but searching an entire graph can take linearly many queries.

What does distance from satisfiability tell us about where to search? Suppose the instance is far and the same local support and nonemptiness assumptions hold. 
By Lemma~\ref{lem:static-repair}, for any partition of the vertices of $H(J)$ with few edges crossing between parts, either every Boolean assignment violates many guard clauses or many CSP variables have two distinct subsets in the same part. When the guard formula is far from satisfiable, the directed path search can find paths from guard literals to their complements. For the undirected path search, we construct a partition with few crossing edges that lets us recover a path between any two subset vertices in the same part.

We use these searches to implement one round of domain reduction without listing all the new domains. The round first samples variables to check for empty domains. If the sample finds none, the round preprocesses the two graphs. On a request at a variable $v$, the resulting oracle checks local support and, if every value has support, keeps the values that can return to themselves on every closed walk found at $v$. We show that on a far instance, with high constant probability the sample detects an empty domain or the oracle gives a strictly smaller domain at a constant fraction of all variables. This fraction counts even variables never requested, so we can use it to bound the number of rounds.

Fix a bounded-width core template $\Gamma$ with alphabet sizes at most $q$ and relation arities at most $r$.
The round has incidence access to an instance $I=([n],s_I,\mathcal C_I)$ over $\Gamma$ with degree bound $\Delta$ and oracle access to a fixed domain profile $\boldsymbol{A}=(A_v)_{v\in[n]}$. Each domain $A_v\subseteq\Sigma_v$ may be empty and is compatible, meaning that it is closed under the ternary and quaternary polymorphisms chosen in Section~\ref{sec:static}. A request at $v\in[n]$ returns $A_v$. Each incidence query or domain request counts as one query. The distance $\tau(I)$ is measured in the full alphabets $\Sigma_v$.

The following theorem bounds the query cost of one round and quantifies how many domains it shrinks on a far input if it does not report an empty domain.

\begin{theorem}[One round]\label{thm:csp-round}
For every $0<\varepsilon\le1$ there is a constant $\gamma=\gamma(\Gamma,\Delta,q,r,\varepsilon)>0$ with the following property. For every fixed exponent $b\in(0,1/2)$ and failure probability $\kappa\in(0,1/4)$, a randomized procedure given incidence access to $I$ and oracle access to the fixed profile $\boldsymbol{A}$ uses $\widetilde O(n^{1-b})$ queries during preprocessing, after which it either reports an empty input domain or returns a domain oracle that, on a request at $v\in[n]$, gives a new domain $A'_v\subseteq A_v$. Each subsequent request costs $\widetilde O(n^{2b})$ queries. These bounds hold for every outcome of the randomness.

If preprocessing returns a domain oracle, fixing the randomness of the round determines a single domain profile $\boldsymbol{A}'=(A'_v)_{v\in[n]}$ for all variables, including those never requested. The domain oracle returns $A'_v$ whenever $v$ is requested, for every adaptive order of requests. Each $A'_v$ is compatible and contains the value at $v$ of every solution in the input domains. Any empty-domain report is valid.

If $\tau(I)\ge\varepsilon\Delta n$, then with probability at least $1-\kappa$ either preprocessing reports an empty input domain or
\[
                 |\{v\in[n]:A'_v\subsetneq A_v\}|\ge\gamma n .
\]
\end{theorem}

\subsection{Access to the two graphs}\label{sec:round-input}

A single support check may already remove a value. To search for walks at the other variables, we need an instance whose constraints are all subdirect. We must be able to read its incidences without first checking support everywhere.
For a variable $v$, let $U_v$ be the intersection of $A_v$ with the projections at $v$ of all incident constraints restricted to the current domains. Computing $U_v$ needs only the domains in those constraints. Let $E=\{v\in[n]:A_v=\varnothing\}$ and $L=\{v\in[n]:U_v\subsetneq A_v\}$. An empty domain certifies a contradiction. For $v\in E\cup L$ the round already has its answer $U_v$. We search for paths only at the other variables.

Let $\mathcal C_J$ consist of the constraints in $\mathcal C_I$ whose scopes avoid $E\cup L$. Using the restricted relations from Section~\ref{sec:static}, define
\[
  J=\bigl([n],(A^J_v)_{v\in[n]},
          (\boldsymbol v_C,C[\boldsymbol A])_{C\in\mathcal C_J}\bigr).
\]
At $v\notin E\cup L$ put $A^J_v=A_v$. Give each isolated variable of $E\cup L$ a dummy singleton $A^J_v\subseteq\Sigma_v$ in $J$ only. 
Every domain of $J$ is nonempty. Each retained constraint is subdirect because $U_v=A_v$ for every variable $v$ in its scope.
The retained relations are compatible, and the dummy singletons are compatible by idempotence. There is no need to list $E$ or $L$. To read an incidence of $J$, test membership in these sets at the variables in the constraint's scope by reading their incident constraints and the domains in those constraints. Since $\Delta,r,q$ are bounded, this uses $O_{\Delta,r,q}(1)$ queries.

\paragraph{Incidence queries to the two graphs.}
To simulate queries to $F(J)$, we need to know its number of Boolean variables without reading every current domain. Reserve $c_F\ge1$ positions per CSP variable, enough to index all unordered pairs of disjoint nonempty subsets of a domain of size $q$. The Boolean variable at an unused position is isolated. Thus $F(J)$ has $n_F\coloneqq c_F n$ Boolean variables, so $\Imp(F(J))$ has $2n_F$ literal vertices. Each Boolean variable occurs in at most $\Delta_F$ clauses for a constant $\Delta_F\ge2$ depending only on $\Delta,r,q$. Index its incidence slots by an original incidence with a choice of coordinates and guards, or by an intrinsic clause at the corresponding CSP variable. The source constraint (or the variable for an intrinsic clause), the ordered coordinates, and the guards identify the same clause occurrence at both Boolean endpoints. Reading a slot takes $O_{\Delta,r,q}(1)$ queries.

For $H(J)$ reserve $c_H\ge1$ positions per variable for the possible subsets, with unused positions isolated. After padding, $H(J)$ has $n_H\coloneqq c_Hn$ vertices. Let $\Delta_H\ge1$ bound its maximum degree. Both $c_H$ and $\Delta_H$ depend only on $\Delta,r,q$, and each graph incidence can again be read with $O_{\Delta,r,q}(1)$ queries.

\subsection{Preprocessing and the answer at a variable}

Algorithm~\ref{alg:round} computes the new domain $A'_v$ when a CSP variable $v$ is requested. It first samples variables and reports an empty domain if it finds one. Otherwise it preprocesses $F(J)$ and $H(J)$ once for all subsequent requests. At a requested variable $v$, the support check already gives the answer $U_v$ if $A_v$ is empty or $U_v\subsetneq A_v$. When $U_v=A_v\ne\varnothing$, the algorithm uses two graph oracles to find closed walks that rule out values at $v$. The paths returned by either oracle may visit a vertex more than once.

For each guard variable at $v$ with literals $s,\bar s$, the \emph{implication path oracle} searches $\Imp(F(J))$ for paths $s\leadsto\bar s$ and $\bar s\leadsto s$. A path in either direction projects to a walk that rules out the values tracked by its starting literal. In Section~\ref{sec:rooted} we will construct the oracle and prove that if every Boolean assignment violates at least $\varepsilon n/8$ clauses of $F(J)$, then with probability at least $1-\kappa/3$ there are $\Omega(n_F)$ guard variables at which a request would return both paths (Theorem~\ref{thm:rooted-variable}).

The \emph{partition oracle} assigns a label to each subset vertex $(v,S)$ in $H(J)$. On request it returns either a label unique to that vertex or a label identifying a target together with a path to the target. Algorithm~\ref{alg:round} queries this oracle at $(v,S)$ for each nonempty proper subset $S$ of $A_v$. If distinct subsets $S,T$ receive the same label, joining their paths gives a path from $(v,S)$ to $(v,T)$ whose projection rules out every value in $S\mathbin{\triangle}T$. The parameter $B$ in Algorithm~\ref{alg:round} controls how many forward walks the partition oracle samples per requested vertex. To apply the distance bound of Lemma~\ref{lem:static-repair} to this partition, we need few edges between different labels. In Section~\ref{sec:reversible-search} we will construct the oracle so that, with probability at least $1-\kappa/3$, at most $\varepsilon\Delta n/8$ edges cross between parts for the parameters in Algorithm~\ref{alg:round} (Lemma~\ref{lem:partition}).

Algorithm~\ref{alg:round} returns the values in $A_v$ that can return to themselves on every closed walk obtained from either oracle. If neither search supplies a walk, the answer is $A_v$.

\begin{algorithm}[!htbp]
\caption{One round of domain reduction}\label{alg:round}
\begin{algorithmic}
\State \textbf{Input} Incidence access to $I$, a domain oracle $v\mapsto A_v$ on $[n]$, $\varepsilon$, exponent $0<b<1/2$, and failure probability $0<\kappa<1/4$.
\Statex \textbf{Preprocessing}
\State Use fresh randomness for the round. Sample $\lceil(4/\varepsilon)\log(3/\kappa)\rceil$ variables independently and uniformly from $[n]$ and query their domains.
\If{some sampled variable $v$ has $A_v=\varnothing$}
  \State \Return a report that $A_v$ is empty
\EndIf
\State Preprocess $F(J)$ by Algorithm~\ref{alg:implication} with degree bound $\Delta_F$, exponent $b$, distance $\varepsilon/(8c_F)$, and failure probability $\kappa/3$.
\State Preprocess $H(J)$ by Algorithm~\ref{alg:partition} with $B=\lceil n_H^{2b}\rceil$, failure probability $\kappa/3$, and a constant $0<\lambda<1$ satisfying $\lambda\Delta_H n_H\le\varepsilon\Delta n/8$.
\Statex \textbf{Request at a CSP variable $v\in[n]$}
\State Compute $U_v$, the values supported by every incident constraint.
\If{$A_v=\varnothing$ or $U_v\subsetneq A_v$}
  \State \Return $U_v$
\EndIf
\State $A'_v \gets U_v$
\For{each Boolean guard variable $x$ at $v$ in $F(J)$}
  \State Query the implication path oracle at $x$.
  \For{each reported path}
    \State Project the path to a closed CSP walk $p$ and intersect $A'_v$ with its diagonal support.
  \EndFor
\EndFor
\State Query the partition oracle at $(v,S)$ for every nonempty proper subset $S$ of $A_v$.
\For{each pair of distinct subsets with the same label}
  \State Join their paths at the common target and project to a closed CSP walk $p$.
  \State Intersect $A'_v$ with the diagonal support of $p$.
\EndFor
\State \Return $A'_v$
\end{algorithmic}
\end{algorithm}

For each saved path the searches retain the composition of its step relations. A step that stays at the current graph vertex uses the identity relation, as does an arc supplied by an intrinsic guard clause. Extending a path composes another relation, and reversing a path transposes its relation. Thus the diagonal supports in Algorithm~\ref{alg:round} use only incidences already read. Repeated requests use the same preprocessing and random tapes.

\subsection{Correctness and query cost of one round}

\begin{proof}[Proof of Theorem~\ref{thm:csp-round}]
\emph{Validity of the answers.}
The local support check preserves every solution in the input domains. Every closed walk used in an answer at $v$ follows retained constraints. A solution therefore gives a traversal that starts and ends at the value it assigns to $v$. Lemma~\ref{lem:walk-support} gives compatibility of each diagonal support. Intersecting these supports with $U_v$ yields a compatible domain containing every solution value. Preprocessing reports an empty domain only after reading one. The random tapes and preprocessing of both searches determine the answer at every variable for all request orders.

\emph{Progress on a far input.}
On a far input, if $|E|\ge\varepsilon n/4$, sampling misses all empty domains with probability at most $\kappa/3$. If $|L|\ge\varepsilon n/4$, the local support check already shrinks at least that many domains. Suppose now that $|E|<\varepsilon n/4$ and $|L|<\varepsilon n/4$. Given an assignment $\sigma\in\prod_{v\in[n]} A^J_v$, form an assignment $\widehat\sigma$ to $I$ by keeping $\widehat\sigma(v)=\sigma(v)$ off $E\cup L$ and choosing $\widehat\sigma(v)\in\Sigma_v$ arbitrarily on $E\cup L$. For each retained constraint $C$, $\widehat\sigma$ violates $C$ exactly when $\sigma$ violates $C[\boldsymbol{A}]$. Only the at most $\Delta(|E|+|L|)$ discarded constraints can add violations. Thus, with $\tau(J)$ measured in its nonempty domains,
\begin{equation}\label{eq:retained-distance}
 \tau(J)\ge\tau(I)-\Delta(|E|+|L|)>\varepsilon\Delta n/2 .
\end{equation}

Apply Lemma~\ref{lem:static-repair} to $J$ with the partition given by the oracle labels. By Lemma~\ref{lem:partition} and the choice of $\lambda$, the number $m_{\mathrm{cut}}$ of crossing edges is at most $\varepsilon\Delta n/8$ except with probability $\kappa/3$. Write $t$ for the number of CSP variables at which two distinct subsets have the same label. Since $\tau(J)\le\Delta\,\tau(F(J))+m_{\mathrm{cut}}+\Delta t$, inequality~\eqref{eq:retained-distance} implies that at least one of the following holds.
\begin{itemize}
\item $\tau(F(J))\ge\varepsilon n/8$. This is the distance threshold $\delta n_F$ with $\delta=\varepsilon/(8c_F)$ and $n_F=c_F n$. Except with probability $\kappa/3$, Theorem~\ref{thm:rooted-variable} supplies paths in both directions at $\gamma_F n_F$ or more Boolean variables, for a constant $\gamma_F>0$ depending only on $\Delta_F,\delta$. Isolated Boolean variables cannot supply paths. At most $c_F$ guard variables belong to each CSP variable, so at least $\gamma_F n$ CSP domains shrink.
\item $t\ge\varepsilon n/8$. At each of these $t$ variables $v$, two vertices $(v,S)$ and $(v,T)$ with $S\ne T$ have certified paths to their common target. The path between the two subset vertices projects to a closed CSP walk that rules out every value in $S\mathbin{\triangle}T$ at $v$, so all $t$ domains shrink.
\end{itemize}
Indeed, if both inequalities failed, the repair bound would give $\tau(J)\le 3\varepsilon\Delta n/8$, contradicting~\eqref{eq:retained-distance}. Thus the sample and the two oracle guarantees give the claimed conclusion with $\gamma=\min\{\varepsilon/8,\gamma_F\}$ and total failure probability at most $\kappa$. In particular $\gamma$ is independent of the budget exponent $b$.

\emph{Query cost.} Recall that $n_F=c_F n$ and $n_H=c_Hn$. Preprocessing the implication path oracle costs $\widetilde O(n_F^{1-b})$ and preprocessing the partition oracle costs $\widetilde O(n_H^{1-2b})$. One request to the new domain oracle at $v$ makes at most $c_F$ implication path queries, each costing $\widetilde O(n_F^{2b})$, and at most $c_H$ partition queries, each costing $\widetilde O(n_H^{2b})$. The local support test and each simulated incidence have constant query cost. This gives the claimed shared and per-variable bounds.
\end{proof}

\section{Composing Rounds to Obtain the Tester}\label{sec:csp-tester}

We now compose the rounds of Theorem~\ref{thm:csp-round} into a tester on the core template. Every round preserves all solutions. On a far input, each round detects an empty domain or shrinks a constant fraction of the domains with high probability. Since each variable starts with only a constant number of values, a constant number of such rounds suffices to force rejection. The remaining question is how many queries reach the original input when a domain request triggers further requests in earlier rounds. We will show that their total cost is still sublinear, giving the following proposition.

\begin{proposition}[Tester on a core template]\label{prop:core-tester}
Let $\Gamma$ be a core template with the ternary and quaternary polymorphisms witnessing bounded width. For instances over $\Gamma$, Theorem~\ref{thm:csp-round} implies the one-sided tester and query bound of Theorem~\ref{thm:all-bounded-width-tester}.
\end{proposition}

For $0<\varepsilon\le1$, let $\gamma$ be the fraction of domains guaranteed to shrink in Theorem~\ref{thm:csp-round}. Put $A_v^{(0)}=\Sigma_v$ for each $v\in[n]$. Round $j$ reads domains from the preceding oracle $v\mapsto A_v^{(j-1)}$. If it returns an oracle, write $A_v^{(j)}\subseteq A_v^{(j-1)}$ for that oracle's answer at $v$. Since each alphabet has size at most $q$, the initial domains contain at most $qn$ values altogether. More than $q/\gamma$ rounds of guaranteed progress would exhaust all these values. A domain request in round $j$ can trigger further requests all the way back to the original input. We therefore increase the budget exponent $b_j$ from round to round. A larger $b_j$ decreases the preprocessing bound $\widetilde O(n^{1-b_j})$, offsetting the growing cost of answering each input query. We choose the exponents so that preprocessing in every round has the same bound in original incidence queries.

\begin{example}[A domain request in the second round]\label{ex:recursive-request}
Extend the domino instance $I_{\mathrm{dom}}$ of Example~\ref{ex:domino} by a variable $w$ with the sole constraint $u=w$. The initial domain at each of $u,v,w$ is the full seven-domino core alphabet $D$. A second-round request at $w$ asks the first-round oracle for $A_w^{(1)}$ and $A_u^{(1)}$. Suppose the oracle finds the closed walk in Figure~\ref{fig:domino-walk} when answering the request at $u$. It returns $A_u^{(1)}=\{\mathtt{22},\mathtt{33}\}$, since only these two values can return to themselves and each occurs in a solution. Both solutions extend to $w$, so $A_w^{(1)}$ contains both dominoes. The local support check for $u=w$ therefore gives $U_w^{(2)}=A_w^{(1)}\cap A_u^{(1)}=\{\mathtt{22},\mathtt{33}\}$.
\end{example}

\begin{algorithm}[H]
\caption{Testing a bounded-width CSP on a core template}\label{alg:tester}
\begin{algorithmic}
\State \textbf{Input} An $n$-variable instance $I$ over $\Gamma$ with incidence access and distance parameter $\varepsilon>0$.
\If{$\varepsilon>1$}
  \State \Return \textsc{Accept}
\EndIf
\State $T\gets\lfloor q/\gamma\rfloor+1$, \quad $\kappa\gets1/(6T)$, \quad $c\gets1/(2\cdot3^T)$
\State Use $v\mapsto A_v^{(0)}=\Sigma_v$ as the initial domain oracle.
\For{$j=1,\ldots,T$}
  \State $b_j\gets 3^{j-1}c$
  \State Run the preprocessing of Algorithm~\ref{alg:round} with $b_j$, $\kappa$, fresh randomness, and the domain oracle $v\mapsto A_v^{(j-1)}$. Interrupt the call as soon as it reports an empty domain or any recursive domain request returns $\varnothing$.
  \If{the call was interrupted}
    \State \Return \textsc{Reject}
  \EndIf
  \State Store the oracle $v\mapsto A_v^{(j)}$ for recursive requests and cache its first answer at each requested variable.
\EndFor
\State \Return \textsc{Accept}
\end{algorithmic}
\end{algorithm}

\begin{proof}[Proof of Proposition~\ref{prop:core-tester}]
For $\varepsilon>1$ the far case is empty, since positive arity bounds the number of constraints by $\Delta n$. Now assume $0<\varepsilon\le1$. By Theorem~\ref{thm:csp-round}, once the input domains and randomness of round $j$ are fixed, its output oracle determines $A_v^{(j)}$ even at variables $v$ never queried.

For every choice of randomness, each $A_v^{(j)}$ is a compatible subset of $A_v^{(j-1)}$. If $\sigma\in\prod_{v\in[n]}\Sigma_v$ solves $I$, then $\sigma(v)\in A_v^{(0)}$ for every $v\in[n]$. By Theorem~\ref{thm:csp-round}, $\sigma(v)$ survives every round. Thus preprocessing cannot report an empty domain, and every domain returned by a recursive request is nonempty. The tester accepts.

Suppose $\tau(I)\ge\varepsilon\Delta n$. The hypothesis on distance in the one-round theorem concerns $\tau(I)$ in the full alphabets, so it continues to hold in every round. Condition on the randomness of the rounds preceding round $j$. If round $j$ is reached, this determines its entire input domain profile, including the domains at variables never requested. With fresh randomness in round $j$, Theorem~\ref{thm:csp-round} gives probability at least $1-\kappa$ that preprocessing detects an empty domain or at least $\gamma n$ variables satisfy $A_v^{(j)}\subsetneq A_v^{(j-1)}$. These variables may include ones at which the oracle is never queried. Any empty domain observed during a recursive call also causes rejection. Averaging over the randomness of the preceding rounds, the probability of reaching round $j$ and then neither rejecting nor shrinking $\gamma n$ domains is at most $\kappa$. A union bound over $j$ bounds the probability of any such round by $T\kappa=1/6$.

To see why rejection is forced on the complementary event, suppose the tester accepts and consider the potential $\Phi_j\coloneqq\sum_{v=1}^n |A_v^{(j)}|$. Each strict inclusion decreases the corresponding summand by at least one and no summand increases. Thus $\Phi_T\le\Phi_0-T\gamma n\le qn-T\gamma n<0$, which is impossible. Hence the tester rejects with probability at least $5/6>2/3$.

\paragraph{Queries to the original input.}
For $0\le j\le T$, let $L_j$ bound the number of original incidence queries for either a single incidence or one request to the domain oracle for round $j$, after preprocessing is complete for rounds $1$ through $j$. An initial domain answer costs zero queries because the sort is known. We take $L_0=1$ to cover a direct incidence query as well. For $j\in[T]$, let $P_j$ bound the number of additional original queries used by preprocessing in round $j$, given the stored oracles from earlier rounds. Each input query counted by the one-round theorem costs at most $L_{j-1}$, and recursive calls reuse all previously stored preprocessing. Consequently we can take the following bounds for one domain answer and one preprocessing call, respectively.
\[
       L_j=\widetilde O(n^{2b_j})L_{j-1},\qquad
       P_j=\widetilde O(n^{1-b_j})L_{j-1}.
\]
To include the recursive cost of one domain request, write $a_j$ for the exponent in the bound $L_j=\widetilde O(n^{a_j})$. The first recurrence gives $a_0=0$ and $a_j=a_{j-1}+2b_j$, so the preprocessing exponent in round $j$ is $1-b_j+a_{j-1}$. With $b_j=3^{j-1}c$ as in Algorithm~\ref{alg:tester}, we have $a_j=2\sum_{i=1}^j b_i=c(3^j-1)$ and hence
\[
       1-b_j+a_{j-1}
          =1-3^{j-1}c+c(3^{j-1}-1)=1-c .
\]
All domain requests made by the tester occur inside one of the $T$ preprocessing calls or its recursive queries. Thus the total cost is at most $\sum_{j=1}^T P_j=\widetilde O_{\Gamma,\Delta,\varepsilon} (n^{1-c})$. Since $T$ is independent of $n$, the product of the logarithmic factors is still polylogarithmic in $n$. The query bounds hold for every choice of randomness, including those on which a round fails to make progress.
\end{proof}

\begin{proof}[Proof of Theorem~\ref{thm:all-bounded-width-tester}]
Given an instance $I$ over $\Gamma$, take the core instance $I_0$ over $\Gamma_0$ from Lemma~\ref{lem:core-retraction}. Then $\tau(I_0)=\tau(I)$, and $\Gamma_0$ has the required polymorphisms. Simulate each incidence of $I_0$ by reading the same slot of $I$. Proposition~\ref{prop:core-tester} now gives the one-sided error guarantee and the claimed query bound over the original template.
\end{proof}

\section{Implication Paths from Specified Variables}\label{sec:rooted}

At a requested CSP variable, the directed path search looks for a path from a guard literal to its complement. Such a path rules out the values tracked by the starting literal. The oracle performs the forward search at a variable only when asked. On a far 2CNF formula, we want it to be able to return paths in both directions at linearly many variables.

Let $\Phi=\bigwedge_{e\in[m]}(a_e\vee b_e)$ be a 2CNF formula on $n$ Boolean variables indexed by $[n]$. Each $e\in[m]$ indexes one clause occurrence, and its literals $a_e,b_e$ belong to distinct variables. In Section~\ref{sec:csp-round}, $\Phi$ is the guard formula $F(J)$ of the restricted CSP instance $J$, so the parameter $n$ here equals $n_F$ in that section. Write $\mathcal L=\mathcal L(\Phi)$ for the set of $2n$ literals, the vertices of the directed graph $\Imp(\Phi)$. For $x\in[n]$ we also use $x$ for the positive literal of variable $x$ and $\bar x$ for its negative literal. Let $\Delta$ bound the number of clause occurrences incident to a variable and let $\tau(\Phi)$ be the minimum number of occurrences violated by any assignment. An occupied incidence slot identifies its clause occurrence $e$, so parallel clauses are counted separately as in~\cite[footnote~2]{Yos26TwoSAT}. Each $e\in[m]$ supplies the arcs $\bar a_e\to b_e$ and $\bar b_e\to a_e$ of $\Imp(\Phi)$, both labeled by $e$.

We will show that one preprocessing step suffices for the following guarantee, even when later requests depend on earlier answers.

\begin{theorem}[Implication path oracle]\label{thm:rooted-variable}
For every degree bound $\Delta\ge2$ and distance parameter $\delta>0$ there is a constant $\gamma=\gamma(\Delta,\delta)>0$ with the following property. For each fixed exponent $b\in(0,1/2)$ and failure probability $\kappa\in(0,1)$, a randomized implication path oracle uses $\widetilde O(n^{1-b})$ incidence queries for preprocessing and $\widetilde O(n^{2b})$ per requested variable. On a request for a Boolean variable $x\in[n]$, the oracle searches $\Imp(\Phi)$ and can report a path $x\leadsto\bar x$, a path $\bar x\leadsto x$, both, or neither. Each path is returned with the generating clause occurrences. The paths are valid and the query bounds hold on every input for every outcome of the randomness.

If $\tau(\Phi)\ge\delta n$, then with probability at least $1-\kappa$ there is a set of at least $\gamma n$ variables at each of which the oracle would report both paths if requested. With the randomness fixed, answers are consistent under repeated and adaptive requests.
\end{theorem}

Fix a starting literal $s\in\mathcal L$ and a target variable $x\in[n]$. If $\Imp(\Phi)$ contains paths from $s$ to both literals $x$ and $\bar x$, then it contains a path from $s$ to $\bar s$. Indeed, reversing and complementing the path from $s$ to $\bar x$ gives a path from $x$ to $\bar s$ by contraposition. We first measure how much the endpoint probabilities of a random walk from $s$ overlap on complementary literals. On a far formula we prove a lower bound on this overlap at both literals of many variables (Lemma~\ref{lem:spread}). We then use one collection of reverse searches to recover paths to a complementary pair from every literal meeting the bound, regardless of the order of requests (Lemma~\ref{lem:share}).

\subsection{Endpoint overlap at a positive fraction of the variables}

For a search starting at a literal $s\in\mathcal L$, we want paths to both literals of some target variable. We count the target variables for which both endpoint probabilities exceed a shared random threshold. For each $\rho>0$ we choose the clause weights so that, on far formulas with sufficiently many Boolean variables, the expected number of such targets is at least $n^{-\rho}$ from both literals of a positive fraction of the starting variables.

When $m>0$, fix a probability distribution $\sigma$ on the clause indices $[m]$. The \emph{lazy walk} from $\ell\in\mathcal L$ stays put with probability $1/2$ and otherwise follows an outgoing implication, choosing its occurrence with probability proportional to its weight under $\sigma$. It stays put if all outgoing weights are zero. Write $P_\sigma\in[0,1]^{\mathcal L\times\mathcal L}$ for the transition matrix. Before each step, the walk stops independently with probability $\eta\in(0,1)$. We call this a \emph{geometrically stopped walk}, or simply a \emph{stopped walk}. Its \emph{endpoint kernel} is
\[
 R_{\sigma,\eta}=\eta\sum_{t\ge0}(1-\eta)^t P_\sigma^t.
\]
On an empty formula both kernels are the identity. Otherwise let $\pi$ be the probability distribution on $[m]$ obtained by normalizing the locally computable clause weights described below. For each starting literal $s\in\mathcal L$, write $p_s:\mathcal L\to[0,1]$ for the endpoint distribution from $s$. Thus $p_s(z)=R_{\pi,\eta}(s,z)$ for $z\in\mathcal L$, using the identity kernel in the empty case. For each target variable $x\in[n]$, we draw one uniform threshold in $(0,1)$ and use it for both $x$ and $\bar x$. The probability that both endpoint probabilities exceed their common threshold is $\min\{p_s(x),p_s(\bar x)\}$. We call the expected number of pairs that meet this condition the \emph{endpoint overlap} and denote it by
\[
 \omega(s)\coloneqq\sum_{x=1}^n\min\{p_s(x),p_s(\bar x)\}\in[0,1/2].
\]

\begin{lemma}[Endpoint overlap at many variables]\label{lem:spread}
Fix $\Delta\ge2$ and $\delta>0$. There are a constant $\gamma=\gamma(\Delta,\delta)>0$ and a stopping probability $\eta=\eta(\Delta,\delta,n)$ computable from $\Delta,\delta,n$, with $\eta^{-1}=O_{\Delta,\delta}(\log n)$. For every $\rho>0$, there are an integer $n_0=n_0(\Delta,\delta,\rho)$ and a choice of locally computable clause weights such that, whenever $\Phi$ has $n\ge n_0$ Boolean variables and $\tau(\Phi)\ge\delta n$, at least $\gamma n$ variables $x$ satisfy
\[
                  \min\{\omega(x),\omega(\bar x)\}\ge n^{-\rho}.
\]
On every input, each row and column of the transition matrix on $\mathcal L$ for the walk using these weights can be evaluated with $O_{\Delta,\delta,\rho}(1)$ incidence queries.
\end{lemma}

\begin{proof}
The oracle uses clause weights that it can compute locally. For the analysis we compare its walk with one based on a \emph{balanced} clause distribution, meaning that for each variable $x$, the implications leaving $x$ and those leaving $\bar x$ have the same total weight. For each starting literal $s\in\mathcal L$, let $T_s\subseteq\mathcal L$ contain one literal of smaller $p_s$-probability from each complementary pair, breaking ties arbitrarily. Then $p_s(T_s)=\omega(s)$. We find starting variables for which the comparison walk, started at either literal $s$, puts probability bounded below by a constant on $T_s$. We use relative entropy to bound how small $p_s(T_s)$ can be for either literal $s$ of each such variable. For distributions $q,p$ on the same finite set, their relative entropy is
\[
   \KL(q\|p)=\sum_{z:\,q(z)>0}q(z)\log\frac{q(z)}{p(z)},
\]
using natural logarithms and taking the value $+\infty$ if $p(z)=0$ for some $z$ with $q(z)>0$.

Suppose $\tau(\Phi)\ge\delta n$. Set $\delta_0=\min\{\delta/\Delta,1/4\}$. Since $\delta n\le\tau(\Phi)\le m\le\Delta n/2$, we have $\tau(\Phi)\ge\delta_0m$. Combining Theorems~3.2 and~4.1 of~\cite{Yos26TwoSAT} as in Section~6.3 of that paper gives the following guarantees. Fix $k=\delta_0 e^{-4/\delta_0}/4$ and $h=k^2/6400$. For every $0<\alpha\le1$, there is a deterministic rule assigning clause weights $w_e\in(0,1]$ with $O_{\Delta,\delta,\alpha}(1)$ incidence queries per weight on every input. On a far input, their sum $W$ is at least $km$. With $\pi_e=w_e/W$, there is a balanced comparison distribution $\widehat\pi$ such that $\widehat\pi_e\le\pi_e/(2h)$ for each clause $e$ and every assignment violates clauses of total $\widehat\pi$-weight at least $h$.

The parameter $\alpha$ controls how much the choice of an outgoing clause changes between the two walks. Draw a clause from $\widehat\pi$ and choose one of its two implications uniformly. Let $\nu$ be the distribution of its tail. For each literal $s$, $\nu(s)$ is half the total $\widehat\pi$-weight of the implications leaving $s$, so balance gives $\nu(s)=\nu(\bar s)$. The two implications of a clause are contrapositives, so the probability that the head is $s$ equals $\nu(\bar s)=\nu(s)$. Thus $\nu$ is stationary for the comparison walk. For a literal drawn from $\nu$, the expected relative entropy of the outgoing clause distribution under $\widehat\pi$ with respect to that under $\pi$ is at most $\alpha/2$.

\emph{Selecting starting variables.}
Use the stopping probability $\eta=\eta(h,n)$ from~\cite[Theorem~5.1]{Yos26TwoSAT} for both walks. Write $q_s=R_{\widehat\pi,\eta}(s,\cdot)$ for the comparison walk's endpoint distribution and recall that $p_s$ is the endpoint distribution from $s$ under $\pi$. If an endpoint $Z$ has distribution $q_s$, its complementary literal $\bar Z$ has distribution $z\mapsto q_s(\bar z)$. The \emph{affinity} between these two distributions is $a_s=2\sum_{x=1}^n\sqrt{q_s(x)q_s(\bar x)}$. By~\cite[Theorem~5.1]{Yos26TwoSAT}, $\E_{s\sim\nu}\min\{a_s,a_{\bar s}\}\ge b_h$ for a constant $b_h>0$ depending only on $h$. Since affinities are at most one, the starting literals for which both affinities are at least $b_h/2$ have $\nu$-mass at least $b_h/2$.

To transfer the bound to $p_s$, write $D_s=\KL(q_s\|p_s)$. The stopping probability satisfies $\eta^{-1}\le C_h\log(2n)$ for the constant $C_h>0$ of~\cite[Theorem~5.1]{Yos26TwoSAT}. Choose $\alpha=\min\{1,\rho b_h^3/(64C_h)\}$ to control the relative entropy accumulated before the walk stops. Draw the starting literal from $\nu$ in both experiments. At every non-lazy step of the comparison walk, the current literal then has distribution $\nu$. Thus the expected relative entropy at such a step is at most $\alpha/2$. The chain rule along the walk and data processing at its endpoint give
\[
       \E_{s\sim\nu}D_s
       \le \frac{1-\eta}{2\eta}\,\frac{\alpha}{2}
       \le d\coloneqq \tfrac14\alpha C_h\log(2n),
\]
as in~\cite[Lemma~6.1]{Yos26TwoSAT}. Here $(1-\eta)/(2\eta)$ is the expected number of non-lazy steps. By balance, $\E_{s\sim\nu}(D_s+D_{\bar s})\le 2d$. Let $\mathcal L'$ consist of the starting literals $s\in\mathcal L$ with $\min\{a_s,a_{\bar s}\}\ge b_h/2$ and $D_s+D_{\bar s}\le 8d/b_h$. The first condition holds on a set of $\nu$-mass at least $b_h/2$, and by Markov's inequality the literals violating the second have $\nu$-mass at most $b_h/4$. Hence $\nu(\mathcal L')\ge b_h/4$. Both conditions are symmetric in $s$ and $\bar s$, so $\mathcal L'$ is closed under complementation.

\emph{Endpoint overlap for the selected literals.}
Fix $s\in\mathcal L'$. Since $T_s$ contains one literal from each complementary pair, Cauchy--Schwarz gives
\[
  b_h/2\le a_s
     =2\sum_{z\in T_s}\sqrt{q_s(z)q_s(\bar z)}
     \le 2\sqrt{q_s(T_s)(1-q_s(T_s))}.
\]
Thus $q_s(T_s)\ge b_h^2/16$. Recording only whether the endpoint lies in $T_s$ gives a binary relative entropy of at most $D_s$. Since binary entropy is at most $\log 2$, this gives $D_s\ge q_s(T_s)\log(1/p_s(T_s))-\log 2$. In particular,
\[
 \log(1/\omega(s))\le \frac{16}{b_h^2}\left(\frac{8d}{b_h}+\log 2\right)
 \le \frac{\rho}{2}\log(2n)+\frac{16\log 2}{b_h^2}
\]
by our choice of $\alpha$. Take $n_0=\lceil 2^{1+32/(\rho b_h^2)}\rceil$. For $n\ge n_0$ the last expression is at most $\rho\log n$, so both literals of every variable represented in $\mathcal L'$ have overlap at least $n^{-\rho}$.

Finally, the two literals of each Boolean variable $x\in[n]$ have total $\nu$-mass
\[
 \nu(x)+\nu(\bar x)=\tfrac12\sum_{e\text{ incident to }x}\widehat\pi_e
 \le \frac{\Delta}{4hkm},
\]
since $w_e\le1$ and $W\ge km$. Thus $\mathcal L'$ represents at least $b_h hkm/\Delta$ variables. As $m\ge\delta n$, we can take $\gamma=\min\{1,b_h h k\delta/\Delta\}$, independently of $\rho$.

The stopping probability depends only on $\Delta,\delta,n$. Since $b_h$ and $C_h$ depend only on $h$, the chosen $\alpha$ depends only on $\Delta,\delta,\rho$. Thus the local rule uses $O_{\Delta,\delta,\rho}(1)$ queries per clause weight on every input. A row of the transition matrix uses only the relative weights of outgoing clauses. For a column, enumerate the incoming implications, evaluate their transition probabilities at their tails, and include the holding probability at the target. Bounded degree makes both query costs constant.
\end{proof}

\subsection{Reverse search for one target}

Before the starting literal is known, we can search backwards from a target and save paths to it. A later forward walk need only reach a state with a saved path to complete its route to the target. The next lemma bounds the cost of this preprocessing for one target.

Let $\Omega$ be a finite state space and $P\in[0,1]^{\Omega\times\Omega}$ a transition matrix, with $P(i,j)$ the probability of moving from state $i\in\Omega$ to state $j\in\Omega$. For the implication walk we take $\Omega=\mathcal L(\Phi)$ and $P=P_\pi$ on $\Imp(\Phi)$. If the walk stops with probability $\eta\in(0,1)$ before each step, its endpoint kernel is $K=\eta\sum_{t\ge0}(1-\eta)^tP^t$ on $\Omega$. We assume we can enumerate the positive entries in any column of $P$, with a witnessing arc for each transition between different states. For $z\in\Omega$, let $\boldsymbol{1}_z\in\{0,1\}^{\Omega}$ be the column vector indicating $\{z\}$. The entry of $K\boldsymbol{1}_z$ at $i\in\Omega$ is the probability of ending at $z$ from $i$.

For each state $i$, the reverse search accounts for part of the probability that a walk from $i$ ends at $z$ and leaves the rest to forward sampling. Following Lofgren, Banerjee, and Goel~\cite{LBG16}, we store the part already accounted for in a vector $\boldsymbol{u}=(u(i))_{i\in\Omega}$, the \emph{reserve}. A second vector $\boldsymbol{r}=(r(i))_{i\in\Omega}$, the \emph{residual}, gives the remaining contribution as $\E[r(Y)]$ when $Y\in\Omega$ is the endpoint of a stopped walk from $i$. One reverse update, called a \emph{push}, processes the residual at one state by enumerating its predecessors. We also store paths so that a positive reserve at $i$ or a positive residual at a sampled endpoint supplies a path from $i$ to $z$.

\begin{lemma}[Reverse search for one target]\label{lem:reverse-push}
For the stopped walk with transition matrix $P$ on $\Omega$ and endpoint kernel $K$, fix a target $z\in\Omega$ and a residual bound $d>0$. There is a procedure computing vectors $\boldsymbol{u},\boldsymbol{r}\in[0,\infty)^{\Omega}$ with
\[
 K\boldsymbol{1}_z=\boldsymbol{u}+K\boldsymbol{r},\qquad \|\boldsymbol{r}\|_\infty\le d .
\]
For each state $i\in\Omega$ with $u(i)>0$ or $r(i)>0$ the procedure stores a path from $i$ to $z$ with its arc labels. It uses at most $\sum_i K(i,z)/(\eta d)$ pushes, each requiring one column enumeration. Initialization and retrieval of the stored paths require no incidence queries.
\end{lemma}

\begin{algorithm}[H]
\caption{Reverse search for a target $z$}\label{alg:reverse}
\begin{algorithmic}
\State \textbf{Input} Column access to a transition matrix $P$ on $\Omega$ with labeled arcs, target state $z\in\Omega$, stopping probability $\eta$, and residual bound $d>0$.
\State $\boldsymbol{u}\gets\boldsymbol{0}$, \quad $\boldsymbol{r}\gets\boldsymbol{1}_z$. Store the empty path at $z$ for $r(z)$.
\While{some state $i$ has $r(i)>d$}
  \State $t\gets r(i)$. Save its path $p$ from $i$ to $z$.
  \State $r(i)\gets 0$, \quad $u(i)\gets u(i)+\eta t$. Store $p$ for $u(i)$.
  \For{each predecessor $j$ with $P(j,i)>0$}
    \State $r(j)\gets r(j)+(1-\eta)tP(j,i)$
    \If{$j=i$}
      \State Store $p$ for $r(j)$.
    \Else
      \State Store the labeled arc $j\to i$ with a pointer to $p$ for $r(j)$.
    \EndIf
  \EndFor
\EndWhile
\State \Return $\boldsymbol{u},\boldsymbol{r}$ and their stored paths
\end{algorithmic}
\end{algorithm}

\begin{proof}[Proof of Lemma~\ref{lem:reverse-push}]
Initially $K\boldsymbol{1}_z=\boldsymbol{u}+K\boldsymbol{r}$. The identity $K=\eta I+(1-\eta)KP$ preserves this equality at each push in Algorithm~\ref{alg:reverse}. Prepending an arc extends a valid path to $z$, so every positive entry retains a witness.

Each push increases $\sum_i u(i)$ by more than $\eta d$, and $u(i)\le K(i,z)$ by the invariant and nonnegativity. This bounds the number of pushes and guarantees termination with all residuals at most $d$. Only a push needs access to transitions.
\end{proof}

\subsection{Sharing reverse searches across starting literals}

Fix $\rho>0$. On a far formula with $n\ge n_0(\Delta,\delta,\rho)$, Lemma~\ref{lem:spread} supplies many Boolean variables with overlap at least $n^{-\rho}$ at both literals. We now build a search that succeeds simultaneously at all literals with that overlap. During preprocessing we run the reverse search of Lemma~\ref{lem:reverse-push} at every literal of $\Phi$, so a forward walk from a requested literal $s\in\mathcal L$ can continue from its endpoint along a saved path. For each target variable $x\in[n]$, a common threshold determines how far to push the reverse searches from $x$ and $\bar x$. Increasing the forward budget parameter $B$ allows more walks per requested literal, so the reverse searches can stop sooner.

\begin{lemma}[Shared search from specified literals]\label{lem:share}
On any input formula $\Phi$, take the walk of Lemma~\ref{lem:spread} on the literal set $\mathcal L(\Phi)$, with the local clause weights and stopping probability $\eta$ from that lemma. Let $0<\kappa<1$ be the failure probability, $\xi=n^{-\rho}$ the minimum overlap for an exponent $\rho>0$, and $B\in[1,n]$ the forward budget parameter. There is a procedure for searching from a specified literal $s\in\mathcal L$ that uses $\widetilde O(n/(B\xi))$ shared preprocessing queries and $\widetilde O(B)$ queries per requested literal for fixed $\Delta,\delta,\rho,\kappa$. A report at $s$ supplies two clause-labeled paths from $s$ to complementary literals. Every report is valid for every outcome of the randomness. With probability at least $1-\kappa$, the search reports a pair of paths at every $s\in\mathcal L$ with $\omega(s)\ge\xi$ if queried, in any order.
\end{lemma}

Fix a starting literal $s\in\mathcal L$. In each trial of Algorithm~\ref{alg:shared}, we draw one uniform threshold $\theta\in(0,1)$ for each target variable $x\in[n]$ and use it for both $x$ and $\bar x$ at every starting literal. Suppose $p_s(z)\ge\theta$ for a target literal $z\in\{x,\bar x\}$. How far must we search backwards from $z$ to recover a path from $s$? Run the reverse search of Lemma~\ref{lem:reverse-push} with residual bound $B\theta$. If $u(s)>0$, we already have a path. Otherwise, for the endpoint $Y$ of a stopped walk from $s$, the lemma gives $\E[r(Y)]=p_s(z)\ge\theta$ and $0\le r(Y)\le B\theta$. Consequently
\begin{equation}\label{eq:positive-residual-probability}
       \Pr[r(Y)>0]\ge \frac{\E[r(Y)]}{B\theta}\ge \frac{1}{B}.
\end{equation}
Whenever $r(Y)>0$, we can extend the forward walk by the saved path from $Y$ to $z$. Thus $\lceil B\rceil$ independent walks already give a constant probability of finding this path, and with enough repetitions we can find paths for all qualifying pairs of starting and target literals simultaneously with high probability.

Each requested literal uses its own random tape for forward walks. Break ties in the order of the trials, vertices, and incidence slots. Cache the answer on the first request at each literal and reuse it on later requests.

\begin{algorithm}[!htbp]
\caption{Shared search from a requested literal}\label{alg:shared}
\begin{algorithmic}
\State \textbf{Input} The walk on $\Imp(\Phi)$ from Lemma~\ref{lem:spread} with stopping probability $\eta$, minimum overlap $\xi$, forward budget parameter $B$, and failure probability $\kappa$.
\Statex \textbf{Preprocessing}
\State $N\gets\lceil\xi^{-1}\log(8n/\kappa)\rceil$, \quad $t_0\gets\kappa/(8Nn)$
\State Draw independent uniform thresholds $\theta_{kx}\in(0,1)$ for $(k,x)\in[N]\times[n]$.
\If{some $\theta_{kx}<t_0$}
  \State \Return an oracle that reports no paths on every request
\EndIf
\State Allow a total of $\lceil16Nn\log(1/t_0)/(\kappa\eta B)\rceil$ pushes across the following searches.
\For{each $(k,x)\in[N]\times[n]$ and each $z\in\{x,\bar x\}$}
  \State Run Algorithm~\ref{alg:reverse} at $z$ with residual bound $d=B\theta_{kx}$ up to the remaining push budget.
  \If{the search needs another push beyond the budget}
    \State \Return an oracle that reports no paths on every request
  \EndIf
  \State Store its reserve $\boldsymbol{u}_{kz}$, residual $\boldsymbol{r}_{kz}$, and labeled paths.
\EndFor
\Statex \textbf{Request at a starting literal $s\in\mathcal L(\Phi)$}
\State Use the random tape for $s$ to run $H=\lceil B\log(16Nn^2/\kappa)\rceil$ independent stopped walks from $s$, each capped at $\lceil\eta^{-1}\log(8nH/\kappa)\rceil$ steps. Keep the completed walks with the clause labels of their implication arcs.
\For{each $(k,x)\in[N]\times[n]$ in order}
  \For{each $z\in\{x,\bar x\}$}
    \If{$u_{kz}(s)>0$}
      \State Take the stored reserve path from $s$ to $z$.
    \ElsIf{a completed walk ends at a literal $y\in\mathcal L(\Phi)$ with $r_{kz}(y)>0$}
      \State Append the stored path from $y$ to $z$ to that walk.
    \EndIf
  \EndFor
  \If{both paths were found for this $(k,x)$}
    \State \Return the two paths
  \EndIf
\EndFor
\State \Return no paths
\end{algorithmic}
\end{algorithm}

\begin{proof}[Proof of Lemma~\ref{lem:share}]
\emph{Bounding the number of pushes during preprocessing.}
Lemma~\ref{lem:reverse-push} bounds the number of pushes for target $z\in\{x,\bar x\}$ in trial $k$ by $\sum_iR(i,z)/(\eta B\theta_{kx})$, where $R=R_{\pi,\eta}$ is the endpoint kernel on $\mathcal L$ and the sum runs over starting literals $i\in\mathcal L$. The column sums can vary with $z$, but their sum is $2n$ because $R$ is stochastic. The probability that some threshold is below $t_0$ is at most $Nn t_0=\kappa/8$. Counting zero pushes in this case and integrating the bound for each target over $[t_0,1]$, we obtain an expected total of at most
\[
                \frac{2Nn}{\eta B}\int_{t_0}^1\frac{d\theta}{\theta}
                =\frac{2Nn\log(1/t_0)}{\eta B}
\]
pushes. Initial unit vectors are implicit, and only pushes require incidence queries. Each push costs a constant number of queries by Lemma~\ref{lem:spread}. The push budget is at least $8/\kappa$ times this expectation bound. By Markov's inequality the probability that the reverse searches need more pushes than the budget allows is at most $\kappa/8$.

\emph{Existence of a target pair.}
Fix a starting literal $s\in\mathcal L$ and a trial $k\in[N]$. The thresholds $\theta_{kx}$ are independent across target variables $x\in[n]$, and the two literals of each $x$ share its threshold. Over this draw of thresholds, the probability that no target has both endpoint probabilities at least its threshold is
\[
    \prod_{x\in[n]}(1-\min\{p_s(x),p_s(\bar x)\})\le e^{-\omega(s)}.
\]
If $\omega(s)\ge\xi$, independence across trials bounds the probability that no target qualifies in any of the $N$ trials by $e^{-N\xi}$. The same thresholds apply at all $2n$ literals. A union bound over these literals shows that, with probability at least $1-2ne^{-N\xi}\ge1-\kappa/4$, every literal $s$ with $\omega(s)\ge\xi$ has a qualifying target in at least one trial.

\emph{Retrieving paths to the pair.}
Conditional on successful preprocessing, each reverse search in trial $k$ for a literal of variable $x$ has reached its residual bound $B\theta_{kx}$. For each starting literal $s\in\mathcal L$, trial $k\in[N]$, target variable $x\in[n]$, and literal $z\in\{x,\bar x\}$ with $p_s(z)\ge\theta_{kx}$, either a reserve path is available or~\eqref{eq:positive-residual-probability} with $\theta=\theta_{kx}$ gives success probability at least $1/B$ for each uncapped forward walk. With $H$ independent walks from each $s$, the probability of missing a path for any such triple $(s,k,z)$ is at most $4Nn^2 e^{-H/B}\le\kappa/4$.

The tapes couple all possible requests to the $2nH$ walks that would be made if every literal were queried. The probability that any of these exceeds the length cap is at most $\kappa/4$. The failure probabilities sum to at most $\kappa$. The length cap bounds the query cost per requested literal. Every reported pair consists of clause-labeled paths, even if the search from another literal misses a path.
\end{proof}

\paragraph{From a literal search to a variable query.}
Algorithm~\ref{alg:implication} implements the oracle of Theorem~\ref{thm:rooted-variable}. When $n\ge n_0(\Delta,\delta,b)$, it answers a request at $x\in[n]$ by running Algorithm~\ref{alg:shared} from each of $x$ and $\bar x$ with the same preprocessing. Each search that reaches a complementary pair yields a path from its starting literal to its complement. For smaller formulas the oracle reads the implication graph directly.

\begin{algorithm}[!htbp]
\caption{Implication path oracle on a Boolean formula $\Phi$}\label{alg:implication}
\begin{algorithmic}
\State \textbf{Input} Incidence access to a 2CNF formula $\Phi$ on $n$ Boolean variables, degree bound $\Delta$, distance $\delta$, exponent $0<b<1/2$, and failure probability $\kappa$.
\Statex \textbf{Preprocessing}
\If{$n<n_0(\Delta,\delta,b)$}
  \State Read and store the labeled graph $\Imp(\Phi)$.
\Else
  \State Preprocess the walk of Lemma~\ref{lem:spread} for $\rho=b$ by Algorithm~\ref{alg:shared} with $\xi=n^{-b}$, $B=\lceil n^{2b}\rceil$, and failure probability $\kappa$.
\EndIf
\Statex \textbf{Request at a Boolean variable $x\in[n]$}
\If{$\Imp(\Phi)$ is stored}
  \State \Return a labeled path for each direction of reachability between $x$ and $\bar x$
\EndIf
\State Initialize an empty set of paths.
\For{$s\in\{x,\bar x\}$}
  \State Query Algorithm~\ref{alg:shared} at $s$.
  \If{it returns paths $p:s\leadsto z$ and $q:s\leadsto\bar z$ for some literal $z\in\mathcal L(\Phi)$}
    \State Append the reverse complement of $q$ to $p$ and add the resulting labeled path from $s$ to $\bar s$ to the set.
  \EndIf
\EndFor
\State \Return the set of paths
\end{algorithmic}
\end{algorithm}

\begin{proof}[Proof of Theorem~\ref{thm:rooted-variable}]
For $n\ge n_0(\Delta,\delta,b)$, Lemma~\ref{lem:spread} supplies at least $\gamma n$ variables of a far formula with overlap at least $n^{-b}$ from both literals. On the simultaneous success event of Lemma~\ref{lem:share}, the searches from both literals succeed at every such variable, in any query order. Substituting $\xi=n^{-b}$ and $B=\lceil n^{2b}\rceil$ gives the claimed preprocessing and per-variable costs. Contraposition uses the same clause at each reversed step, so each concatenation is valid.

For $n<n_0(\Delta,\delta,b)$, let $X\subseteq[n]$ consist of the variables whose two literals can reach each other. Deleting their incident clauses leaves a satisfiable formula by the implication graph criterion~\cite{APT79}, so $\Delta|X|\ge\tau(\Phi)$. Reducing $\gamma$ to at most $\delta/\Delta$ covers these inputs. Reading and storing the graph uses $O(\Delta n_0(\Delta,\delta,b))$ incidence queries, a constant for fixed $\Delta,\delta,b$. Subsequent requests use the stored graph.
\end{proof}

\section{A Partition with Certified Paths}\label{sec:reversible-search}

The undirected path search in Algorithm~\ref{alg:static} uses the graph $H(J)$. At a CSP variable $v$, it seeks two distinct subsets $S,T$ of the current domain whose vertices $(v,S)$ and $(v,T)$ lie in the same connected component. A path between them certifies that for every solution $\sigma$, we have $\sigma(v)\in S$ if and only if $\sigma(v)\in T$. We can therefore rule out every value in $S\mathbin{\triangle}T$.

With sublinear queries, we allow a connected component to receive several labels. When two subset vertices at $v$ receive the same label, the partition oracle gives paths from both to a common target. Each edge on these paths identifies the CSP constraint that generated it. Joining the paths therefore gives a CSP walk certifying the equivalence at $v$. Splitting a component can cause us to miss such a pair. To control what we miss, the oracle ensures that with high constant probability few edges cross between labels. The constraints generating those edges can then be deleted at small cost. Suppose $J$ is far, every domain is nonempty, and every remaining value has support in each incident constraint. If some assignment violates few clauses of $F(J)$, Lemma~\ref{lem:static-repair} then implies that many variables have two distinct subsets with the same label. We construct the oracle for any bounded-degree undirected graph $H$ and apply it with $H=H(J)$.

\begin{lemma}[Partition oracle with certified paths]\label{lem:partition}
Let $H$ be an undirected graph with vertex set $V(H)=[M]=\{1,\ldots,M\}$ and maximum degree at most $\Delta_H\ge1$, given by incidence queries that distinguish parallel edge occurrences. For $0<\lambda<1$, a failure probability $\kappa\in(0,1)$, and a forward budget parameter $B\in[1,M]$, there is a partition oracle using $\widetilde O(M/B)$ preprocessing queries and $\widetilde O(B)$ queries per vertex for fixed $\Delta_H,\lambda,\kappa$. On a request at a vertex $x\in V(H)$, the oracle returns either a \emph{private label} unique to $x$ or a label $(k,z)$ giving a trial index $k$ and a target vertex $z\in V(H)$, together with a path in $H$ from $x$ to $z$. The returned path identifies the edge occurrence used at each step. Fixing the randomness gives a single labeling for every order of requests, and all reported paths are valid. With probability at least $1-\kappa$, at most $\lambda\Delta_H M$ edges have differently labeled endpoints.
\end{lemma}

We first analyze the partition obtained if all walk endpoint probabilities are known exactly. We then bound how much error in those probabilities the labeling rule tolerates. Finally, the oracle combines reverse searches with sampled walks to estimate these probabilities and certify a path to the target of each shared label.

\subsection{A partition defined by exact endpoint probabilities}

To count the edges cut by the labels, we sample a step of a random walk.

Let $P\in[0,1]^{M\times M}$ be the transition matrix of the walk that traverses each incident edge with probability $1/\Delta_H$ and holds on unused incidence slots. This symmetric kernel has the uniform stationary distribution. If the walk stops with probability $\eta\in(0,1)$ before each step, its endpoint kernel is $K\coloneqq\eta\sum_{t\ge0}(1-\eta)^t P^t$. For a starting vertex $x\in V(H)$, write $K_x=K(x,\cdot)$ for the endpoint distribution on $V(H)$.

We want neighboring vertices with similar endpoint distributions to select the same target. In each trial, we therefore use the same threshold at every vertex for a given target $z$. The comparisons at vertices $x$ and $y$ can then differ only if this threshold lies between $K_x(z)$ and $K_y(z)$. Let $N\ge1$ be the number of independent trials. In each trial $k\in[N]$, draw independent uniform thresholds $\theta_{kz}\in(0,1)$ for the target vertices $z\in V(H)$. At $x$ select the first trial $k$ for which some $K_x(z)\ge\theta_{kz}$ and use the least such $z$, giving the label $(k,z)$. If no target meets its threshold at $x$ in any trial, use the private label $(0,x)$. These choices define the labeling $\ell:V(H)\to\{0,\ldots,N\}\times V(H)$.

In a \emph{stationary step} $(X,Y)$ we choose $X$ uniformly from $V(H)$ and draw $Y\sim P(X,\cdot)$. For any labeling that cuts $m_{\mathrm{cut}}$ edges, a stationary step crosses a cut edge with probability $2m_{\mathrm{cut}}/(\Delta_H M)$. Each cut edge can be traversed in either direction, each with probability $1/(\Delta_H M)$. We therefore estimate the probability of different labels at the two ends of a step.

\begin{lemma}[Disagreement across a stationary step]\label{lem:exact-partition}
Draw a stationary step $(X,Y)$ on $V(H)$ independently of the thresholds defining $\ell$. Then $\Pr[\ell(X)\ne\ell(Y)]\le N s_\eta+e^{-N}$, where $s_\eta=\sqrt{2\eta\log M/(1-\eta)}$.
\end{lemma}

\begin{proof}
For a given trial $k$, target $z$, and vertices $x,y\in[M]$, the probability that exactly one of $K_x(z)$ and $K_y(z)$ exceeds the shared threshold is $|K_x(z)-K_y(z)|$. It suffices to bound the expected distance between the neighboring rows $K_X$ and $K_Y$. Each row $K_x$ is the mixture of the point mass at $x$, of weight $\eta$, and the rows $K_y$ with weights $(1-\eta)P(x,y)$. For a probability distribution $p$ on $[M]$, let $h(p)\coloneqq-\sum_{z\in[M]}p(z)\log p(z)$ be its \emph{Shannon entropy} in natural units. The entropy of a mixture minus the mean entropy of its components is their mean relative entropy to the mixture. Dropping the point-mass term and using stationarity gives
\[
 (1-\eta)\E\KL(K_Y\|K_X)
 \le \E h(K_X)-(1-\eta)\E h(K_Y)\le\eta\log M .
\]
Thus $\E\|K_X-K_Y\|_1\le s_\eta$ by Pinsker's inequality.

Fix $x,y$. If every comparison has the same outcome at both vertices and some pair $(k,z)$ meets its threshold at $x$, then both vertices choose the same first pair. A union bound over the comparisons gives probability at most $N\|K_x-K_y\|_1$ that some outcome differs. The other way the labels can differ is if both vertices receive their private labels. In one trial, the probability that no target meets its threshold at $x$ is at most $\exp(-\sum_z K_x(z))=e^{-1}$. Independence across trials gives $\Pr[\ell(x)=(0,x)]\le e^{-N}$. Averaging over the stationary step now gives $\Pr[\ell(X)\ne\ell(Y)]\le Ns_\eta+e^{-N}$.
\end{proof}

\subsection{How accurate must the comparisons be?}

For the partition defined by $\ell$, Lemma~\ref{lem:exact-partition} gives
\[
  \frac{2\,\E[m_{\mathrm{cut}}]}{\Delta_H M}\le N s_\eta+e^{-N},
\]
where the expectation is over the shared thresholds. We can make this bound small on every bounded-degree graph by first choosing $N$ large and then the stopping probability $\eta$ small. The latter choice makes the endpoint distributions at the two ends of a stationary step close on average, so the shared thresholds rarely distinguish them.

How does the cut probability change if we replace the exact endpoint probabilities by estimates? For each trial $k$ and vertices $x,z$, let $h_{kz}(x)$ be any real-valued estimate of $K_x(z)$. The estimates may depend on the thresholds. Using the same thresholds as for $\ell$, define $\widehat\ell(x)$ to be the lexicographically first pair $(k,z)$ for which $h_{kz}(x)\ge\theta_{kz}$, or the private label $(0,x)$ if there is no such pair.

Let $0<\beta<1/4$ specify the error we allow in each estimate. When $K_x(z)\ge\theta_{kz}$, we allow relative error at most $\beta$. When $K_x(z)$ is below the threshold, we allow an error of at most $\beta\theta_{kz}$. Thus we require
\begin{equation}\label{eq:partition-estimate-error}
     |h_{kz}(x)-K_x(z)|\le\beta\max\{K_x(z),\theta_{kz}\}
     \qquad\text{for all $k\in[N]$ and $x,z\in V(H)$.}
\end{equation}

\begin{lemma}[Stability of the threshold comparisons]\label{lem:partition-stability}
For each realization of the thresholds, let $Z$ be the largest probability $\Pr[\widehat\ell(X)\ne\widehat\ell(Y)]$ over all estimates satisfying~\eqref{eq:partition-estimate-error}, where the probability is over an independent stationary step $(X,Y)$. Then $\E Z\le Ns_\eta+e^{-N}+6N\beta$, where the expectation is over the thresholds.
\end{lemma}
\begin{proof}
The exact and estimated labels at $x$ agree whenever the same pairs $(k,z)$ meet their thresholds. Fix a vertex $x$, a trial $k$, and a target $z$, and write $p=K_x(z)$, $h=h_{kz}(x)$, and $\theta=\theta_{kz}$. If $h<\theta\le p$, then~\eqref{eq:partition-estimate-error} gives $h\ge(1-\beta)p$. If $p<\theta\le h$, it gives $h\le p+\beta\theta$, so $\theta\le p/(1-\beta)$. The two comparisons can therefore disagree only if
\[
  \theta_{kz}\in I_{xz}\coloneqq[(1-\beta)K_x(z),\,K_x(z)/(1-\beta)].
\]
This interval has length at most $3\beta K_x(z)$ since $\beta<1/4$. Each threshold is uniform on $(0,1)$, so for fixed $x$ the probability that $\theta_{kz}\in I_{xz}$ for some $(k,z)$ is at most $3N\beta\sum_z K_x(z)=3N\beta$.

Fix the thresholds and draw a stationary step $(X,Y)$. If $\ell(X)=\ell(Y)$ and no $\theta_{kz}$ lies in $I_{Xz}\cup I_{Yz}$, every choice of estimates satisfying~\eqref{eq:partition-estimate-error} preserves the common label. Hence $Z$ is at most the probability that the exact labels differ or that some threshold lies in its interval at either endpoint. Averaging over thresholds, Lemma~\ref{lem:exact-partition} bounds the probability of different exact labels by $Ns_\eta+e^{-N}$. The step is independent of the thresholds, so the interval bound contributes at most $3N\beta$ at each endpoint. Hence $\E Z\le Ns_\eta+e^{-N}+6N\beta$.
\end{proof}

\subsection{Computing a label and its path}

We now construct estimates satisfying~\eqref{eq:partition-estimate-error}. For each trial $k$ and target $z$, Algorithm~\ref{alg:partition} runs the reverse search of Lemma~\ref{lem:reverse-push} on $H$ with transition matrix $P$. The reserve $u_{kz}(x)$ accounts for part of $K_x(z)$. The rest is $\E[r_{kz}(Y)]$, where $Y$ is the endpoint of a stopped walk from $x$. At a requested vertex $x$, we therefore estimate $K_x(z)$ by adding the reserve to the average residual at sampled endpoints. If the estimate meets its threshold, either the reserve gives a stored path from $x$ to $z$, or a sampled walk reaches a vertex with a stored path to $z$.

On the first request at each vertex, the oracle caches the label and any path it returns.

\begin{algorithm}[!htbp]
\caption{Partition oracle on a bounded-degree undirected graph}\label{alg:partition}
\begin{algorithmic}
\State \textbf{Input} Incidence access to an undirected graph $H$ on $V(H)=[M]$, degree bound $\Delta_H$, parameter $\lambda$ for the bound $\lambda\Delta_H M$ on cut edges, failure probability $\kappa$, and forward budget parameter $B$. Use the walk $P$ that traverses each incident edge with probability $1/\Delta_H$ and holds on unused slots.
\Statex \textbf{Preprocessing}
\State $N\gets\lceil\log(12/(\lambda\kappa))\rceil$, \quad $\beta\gets\lambda\kappa/(72N)$, \quad $\eta\gets\bigl(1+2(12N/(\lambda\kappa))^2\log(2M)\bigr)^{-1}$
\State Draw independent uniform thresholds $\theta_{kz}\in(0,1)$ for $(k,z)\in[N]\times[M]$.
\State $t_0\gets\kappa/(10NM)$
\If{some $\theta_{kz}<t_0$}
  \State \Return an oracle that gives every vertex its private label
\EndIf
\State Allow a total of $\lceil10NM\log(1/t_0)/(\kappa\eta B)\rceil$ pushes across the following searches.
\For{each $(k,z)\in[N]\times[M]$}
  \State Run Algorithm~\ref{alg:reverse} on $P$ at $z$ with stopping probability $\eta$ and residual bound $d=B\theta_{kz}$ up to the remaining push budget.
  \If{the search needs another push beyond the budget}
    \State \Return an oracle that gives every vertex its private label
  \EndIf
  \State Store its reserve $\boldsymbol{u}_{kz}$, residual $\boldsymbol{r}_{kz}$, and labeled paths.
\EndFor
\Statex \textbf{Request at a vertex $x\in V(H)$}
\If{an answer for $x$ is cached}
  \State \Return the cached answer for $x$
\EndIf
\State $N_{\rm walk}\gets\lceil CB\beta^{-2}\log(10NM^2/\kappa)\rceil$ for a sufficiently large absolute constant $C$.
\For{$i=1,\ldots,N_{\rm walk}$}
  \State Draw the $i$th independent stopped walk from $x$ using the random tape for $x$, up to $\lceil\eta^{-1}\log(10M N_{\rm walk}/\kappa)\rceil$ steps.
  \If{the walk needs another step}
    \State \Return the private label of $x$
  \EndIf
  \State Save the walk and its endpoint $Y_i\in V(H)$.
\EndFor
\For{each $(k,z)\in[N]\times[M]$ in lexicographic order}
  \State $h\gets u_{kz}(x)+N_{\rm walk}^{-1}\sum_{i=1}^{N_{\rm walk}}r_{kz}(Y_i)$
  \If{$h\ge\theta_{kz}$}
    \If{$u_{kz}(x)>0$}
      \State \Return $(k,z)$ and the stored path from $x$ to $z$
    \EndIf
    \State Choose the least $i$ with $r_{kz}(Y_i)>0$ and append the stored path from $Y_i$ to $z$ to walk $i$.
    \State \Return $(k,z)$ and the resulting path
  \EndIf
\EndFor
\State \Return the private label of $x$
\end{algorithmic}
\end{algorithm}

\begin{proof}[Proof of Lemma~\ref{lem:partition}]
The reverse search gives $K\boldsymbol{1}_z=\boldsymbol{u}_{kz}+K\boldsymbol{r}_{kz}$ with $\|\boldsymbol{r}_{kz}\|_\infty\le B\theta_{kz}$. A passing estimate is positive, so either a reserve path or a forward path with a saved suffix witnesses the shared label.

\emph{Preprocessing cost.} Symmetry makes $K$ doubly stochastic. Lemma~\ref{lem:reverse-push} therefore bounds the number of pushes for $(k,z)$ by $1/(\eta B\theta_{kz})$. Each push takes one incidence scan. The probability of a threshold below $t_0$ is at most $NM t_0=\kappa/10$. Counting zero pushes in that case and integrating over $[t_0,1]$, the expected number of pushes before imposing the budget is at most $NM\log(1/t_0)/(\eta B)$. Markov's inequality bounds the probability of exceeding the budget by $\kappa/10$.

\emph{Accuracy of the comparisons.} Fix thresholds for which $\theta_{kz}\ge t_0$ for all $k,z$ and the reverse searches finish within the total push budget. For each vertex $x$, consider the $N_{\rm walk}$ walks specified by its tape, whether or not $x$ is requested. For a walk endpoint $Y$ drawn from $K_x$, the random variable $r_{kz}(Y)$ lies in $[0,B\theta_{kz}]$ and has mean $K_x(z)-u_{kz}(x)$. Its variance is therefore at most $B\theta_{kz}K_x(z)$. Bernstein's inequality and a union bound over $NM^2$ comparisons give error at most $\beta\max\{K_x(z),\theta_{kz}\}$ simultaneously, except with probability $\kappa/10$ for sufficiently large $C$. The probability that any of the $M N_{\rm walk}$ forward walks needs more than $\lceil\eta^{-1}\log(10M N_{\rm walk}/\kappa)\rceil$ steps is at most $\kappa/10$.

When preprocessing succeeds and all forward walks finish within the length cap, Algorithm~\ref{alg:partition} gives each vertex $x$ the label $\widehat\ell(x)$. If all estimates satisfy the error bound, Lemma~\ref{lem:partition-stability} bounds the probability of different labels across a fresh stationary step by $Z$, which depends only on the thresholds. Its unconditional mean is at most $Ns_\eta+e^{-N}+6N\beta$. In Algorithm~\ref{alg:partition}, $N$ gives $e^{-N}\le\lambda\kappa/12$, $\beta$ gives $6N\beta=\lambda\kappa/12$, and $\eta$ gives $Ns_\eta=N\sqrt{2\log M/(\eta^{-1}-1)}\le\lambda\kappa/12$. Thus $\E Z\le\lambda\kappa/4$. By Markov's inequality $Z$ is at most $\lambda$ except with probability $\kappa/4$. Outside these failure events, the probability of different labels at the ends of a stationary step is at most $\lambda$. Since this probability equals $2m_{\mathrm{cut}}/(\Delta_H M)$, the labels cut at most $\lambda\Delta_H M/2$ edges. The failure probabilities sum to less than $\kappa$. With $\eta^{-1}=O_{\lambda,\kappa}(\log(2M))$, the push and walk caps give the two query bounds.
\end{proof}

\bibliographystyle{plain}

\appendix
\section{Comparison with SLAC and condition (P3)}\label{sec:slac-comparison}
Our stopping criterion for an instance $J$ requires $F(J)$ to be satisfiable and vertices for distinct subsets of the same variable domain to lie in different components of $H(J)$. We give an instance satisfying both graph conditions of Theorem~\ref{thm:csp-round-structure} on which SLAC still removes a value and condition (P3) fails. SLAC requires each remaining value to admit a return to itself along every closed walk at its variable. Barto and Kozik formulate (P3) for binary instances with at most one relation on each ordered pair of distinct variables and its transpose on the reverse pair~\cite[Section~5 and Definition~5.3]{BartoKozikRobust}. In their directed graph on subsets, a relation gives an arc from $(u,S)$ to $(v,T)$ when $T$ consists of all values at $v$ reachable from $S$ through that relation. Condition (P3) forbids two distinct subsets at the same variable from lying in the same strongly connected component. With support for every value, an edge of $H(J)$ corresponds to two opposite arcs supplied by the same constraint.

\begin{example}[An instance accepted by the stopping rule]\label{ex:slac}
Let $J$ have three variables $x,y,w$ with domain $D=\{0,1,*\}$. Impose $R(x,y)$, $y=w$, and $w=x$, where $R=\{(0,1),(1,0)\}\cup(\{*\}\times D)$. Use the transpose of each relation in the reverse direction. Every constraint projects onto $D$ at both ends. These constraints admit a majority polymorphism that returns the repeated value whenever two of its three inputs agree and returns $*$ when all three are distinct.

On the closed walk $x,y,w,x$, the first step flips each bit and the two equality steps preserve it. Hence $0$ cannot return to itself on this walk, so SLAC removes $0$ at $x$. In Barto and Kozik's graph, one circuit takes $(x,\{0\})$ to $(x,\{1\})$ and a second circuit takes it back to $(x,\{0\})$. These two distinct subsets at $x$ therefore lie in the same strongly connected component, violating (P3).

The relation $R$ supplies no edge of $H(J)$ because $*$ at $x$ can reach every value at $y$. Both equality constraints join only copies of the same subset, so distinct subsets at any one variable lie in different components. To satisfy the guard formula, use the same order $*,0,1$ at all three variables. For each guard $(v,S,T)$, set it true exactly when the first value in $S\cup T$ belongs to $S$. These choices respect set inclusion and both equality constraints. Any clause from $R$ can be written as an implication $(x,S,T)\to(y,S',T')$, taking its contrapositive if needed. Every value that can reach $T'$ must lie in $T$. Since $T'$ is nonempty, $*\in T$, so the premise is false and the clause is satisfied.
\end{example}

\end{document}